# Path-conservative Riemann solvers for a unified artificial-compressibility method for incompressible flows based on the generalized pseudo-compressibility model

Jaeyoung Jung[1,*] & Marco Giometto[1]

[1]Department of Civil Engineering and Engineering Mechanics, Columbia University, New York, NY 10027

**Abstract.** The present work proposes an extended generalized pseudo-compressibility model formulated as an affine combination of the generalized pseudo-compressibility (GPC) and artificial-compressibility (AC) formulations. This construction retains the principal advantages of both approaches: the explicit simulation capability of the GPC model and the exact recovery of the incompressible steady solution provided by the AC model. Adjustable parameters connect the GPC and AC limits, thereby accommodating a range of pseudo-compressibility behaviors within a unified framework. We analyze the eigenstructure of the governing system to characterize its mathematical properties and identify four constraints on the pseudo-sound speed. Guided by this analysis, two approximate Riemann solvers of Osher and Lax–Friedrichs type are developed within a path-conservative framework for the treatment of the nonconservative products. In addition, the exact solution to the Riemann problem of the one-dimensional GPC model is derived to provide a reference solution for assessing the shock-capturing performance of the proposed approximate solvers. Extensive numerical experiments demonstrate that the method accurately captures the solution structure, achieves the designed order of accuracy, and, for steady flows, converges to the discrete AC steady solution. For unsteady incompressible flows, the explicit GPC formulation provides accurate solutions when a sufficiently large pseudo-sound speed is employed. Three findings are reported in detail: (i) a scheme that omits the interface contribution of the nonconservative product produces a mesh-refined intermediate-pressure bias of approximately 7.7% and exhibits error stagnation under mesh refinement, whereas the two path-conservative solvers agree to four significant figures; (ii) the steady-state error of the GPC model scales with the square of the pseudo-Mach number and is eliminated by switching to the AC limit once the flow becomes quasi-steady; and (iii) retaining the pressure-advection term substantially reduces the dependence of the solution on the frame of reference. The tunable pressure–density stiffness parameter further provides control over the effective pressure–density coupling, allowing the extended framework to accommodate both incompressible and weakly compressible flow regimes.

# 1. Introduction

Incompressible flows are widely studied in computational fluid dynamics since, in the low-Mach-number regime, they permit the use of relatively large time steps, enabling highly efficient simulations. The assumption of incompressibility implies that the pressure field adjusts instantaneously, propagating information at infinite speed. As a result, pressure loses locality and becomes elliptically coupled to the velocity field through the incompressibility constraint, necessitating the solution of a global Poisson equation at every time step [1,2]. This global coupling severely limits parallel scalability and complicates algorithmic design on modern high-performance computing architectures.

To circumvent these challenges, pseudo-compressibility methods have been developed (e.g., [3–13]), in which a pseudo-acoustic term is introduced into the continuity equation to restore the local nature of the pressure field. Of these methods, the simplest and the most widely used approach is the artificial compressibility (AC) model by Chorin [3], given by

$$\mathrm{Ma}^2 \frac{\partial p}{\partial \tau} + \frac{\partial u_j}{\partial x_j} = 0, \tag{1}$$

where $j \in \{1,2,3\}$ is the index in the tensor notation, $p$ is the pressure, $u_j$ is the velocity, $\mathrm{Ma}$ is the pseudo-Mach number, and $\tau$ denotes the pseudo time. Eq. (1) was originally designed for steady-flow computations. At a steady state of the AC equations, the divergence-free constraint is enforced exactly, such that convergence in pseudo time recovers the steady incompressible Navier–Stokes equations [3,12]. Its extension to unsteady flows is typically achieved through dual-time stepping by including a physical-time derivative term $\partial_t p$ in Eq. (1), in which a physical-time step is advanced only after sufficient convergence in the pseudo-time loop [14,15]. Consequently, each physical time step still requires an iterative procedure to enforce the incompressibility constraint, incurring substantial computational cost in large-scale simulations. Furthermore, because the AC framework treats the pressure equation as a purely hyperbolic relation [12], insufficient numerical dissipation often leads to spurious pressure oscillations—a well-known drawback of the AC method [4,8].

To address these limitations and obtain a pressure-evolution equation that permits direct use of explicit physical-time stepping, Clausen [4] proposed the entropically damped artificial compressibility (EDAC) model, derived from thermodynamic relations applied to the compressible Navier–Stokes equations, as follows:

$$\frac{\partial p}{\partial t} + u_j \frac{\partial p}{\partial x_j} + \frac{1}{\mathrm{Ma}^2} \frac{\partial u_j}{\partial x_j} = \frac{1}{\mathrm{Re}} \frac{\partial^2 p}{\partial x_j \partial x_j}, \tag{2}$$

where $\mathrm{Re}$ denotes the Reynolds number of a given flow. In the EDAC formulation, an additional pressure-dissipation term naturally arises as a consequence of the entropy-production mechanism [13]. This term not only provides a physically consistent formulation but also mitigates the spurious pressure oscillations commonly observed in the classical AC framework. Moreover, the EDAC model retains the explicit time-integration capability. Owing to these advantages, numerous studies have proposed incompressible or weakly compressible solvers based on the EDAC framework. Of these, Trojak et al. [11] reformulated the EDAC model in a conservative form by introducing a divergence-free assumption, and constructed an approximate Riemann solver, demonstrating strong performance across a range of test problems. Recently, Toutant revisited the EDAC formulation, and through an alternative scaling and asymptotic expansion, argued that the pressure-advection term is negligibly small and can be omitted [5,6]. Based on this observation, [5] neglected the pressure-advection term and proposed an isothermal form of the general pressure-evolution (GPE) equation as follows:

$$\frac{\partial p}{\partial t} + \frac{\gamma}{\mathrm{Ma}^2} \frac{\partial u_j}{\partial x_j} = \frac{\gamma}{\mathrm{RePr}} \frac{\partial^2 p}{\partial x_j \partial x_j}. \tag{3}$$

where Pr denotes the Prandtl number and $\gamma$ represents the heat capacity ratio of the fluid medium. Later, Dupuy et al. [9] pointed out that the pressure-advection term is in fact required to preserve Galilean invariance.

More recently, by comprehensively investigating the general pressure evolution equations, Jung and Giometto [13] showed that the pressure-dissipation term is physically inspired but should be treated by a conceptual model rather than pursuing a physical consistency in the formulation. Under this perspective, they derived the generalized pressure-evolution equation directly from the continuity equation and thermodynamic principles, without relying on the compressible Navier–Stokes equations. By further leveraging its physical equivalence to existing weakly compressible formulations, they introduced a generalized pseudo-compressibility (GPC) model. This formulation incorporates the effect of density variations that had been neglected in earlier EDAC or GPE models, with tuning parameters that can be specified to reduce the GPC model to classical formulations as special cases. In particular, the GPC formulation contains a parameter that controls the stiffness between pressure and density, allowing the model to reflect the physical characteristics of different fluid media (e.g., water or air), as in weakly compressible models. Meanwhile, to offset the respective drawbacks of the EDAC and AC formulations, Jung and Giometto [12] introduced a functional blending of the two methods. This blended model effectively combines the explicit time-integration capability of EDAC with the exact steady-state convergence property of AC, thereby inheriting the advantages of both approaches.

The present study extends these previous works by introducing a more general formulation that bridges the GPC and AC models within a unified framework. This extended GPC (EGPC) framework enables a systematic investigation of how the model parameters influence incompressible-flow behavior. To support this investigation, we develop two high-order path-conservative Riemann solvers for the EGPC model, of Osher and Lax–Friedrichs type, and derive an exact solver for the Riemann problem of the one-dimensional GPC model. The system is nonconservative (Sect. 3.1), and its jump conditions are defined only after a path is prescribed (Appendix A). The exact solver is derived for the linear path (21) adopted throughout this work and is therefore referred to as the exact linear-path Riemann solver. The exact solution serves two purposes: it provides a reference for assessing the shock-capturing performance of the approximate solvers and enables direct quantification of the convergence error exhibited by formally path-consistent schemes for nonconservative systems. The resulting numerical method is formulated as a unified computational scheme that, through appropriate parameter choices, consistently reduces to the numerical implementations of existing pseudo-compressibility models, including AC, EDAC, and GPE.

The remainder of this paper is organized as follows. Section 2 formulates the extended GPC (EGPC) model. Section 3 analyzes the eigen-structure and develops two approximate Riemann solvers using a path-conservative scheme. Section 4 presents numerical experiments that demonstrate the accuracy and robustness of the proposed method. Conclusions are provided in Section 5. In addition, Appendix A derives the exact solution of the Riemann problem for the one-dimensional GPC model, and Appendix B applies a Galilean transformation to the EGPC system and identifies the two terms that break its form invariance.

## 2. Generalized pseudo-compressibility model

In [13], the authors proposed the generalized pseudo-compressibility (GPC) model by incorporating a compressible, isentropic equation-of-state-based continuity equation with a conceptual model for entropy production process:

$$\frac{\partial p}{\partial t} + u_j \frac{\partial p}{\partial x_j} + \left(\rho_o c_o^2 + \gamma p\right) \frac{\partial u_j}{\partial x_j} = S_p \tag{4}$$

where $p$ denotes the pseudo-pressure, $u_i$ the velocity components, $\rho_o$ a reference fluid density, $c_o$ the artificial speed of sound, $\nu$ the kinematic viscosity of the fluid, and $S_p$ represents the entropy production terms, modeled as

$$S_p = \nu_p \frac{\partial^2 p}{\partial x_j \partial x_j} - \lambda_p p. \tag{5}$$

In Eq. (5), $\nu_p$ represents the user-defined pressure diffusivity and $\lambda_p$ represents the user-defined pressure drag coefficient. See [13] for more details on the generalized pseudo-compressibility model. Note that the left-hand side of Eq. (4) is equivalent to that of the weakly-compressible continuity (WCC) equation. Indeed, the pressure advection term originates from the density advection, while the term $\gamma p(\partial u_j/\partial x_j)$ arises from a more precise treatment of density variations compared to the EDAC model [4]. As discussed in [12], this equivalence between the GPC and WCC formulations enables the explicit simulation of incompressible flows, as in the weakly compressible model.

Although the GPC model asymptotically converges to the incompressible limit (as in WCC), it is not strictly incompressible, and a certain loss of accuracy in the continuity equation is inevitable. This error is the price paid for allowing the explicit simulation of incompressible flows. In [12], it was algebraically demonstrated that, due to this error, the EDAC model cannot converge to a steady solution of the incompressible Navier–Stokes equations. Considering that the original AC model guarantees a steady solution, [12] proposed an affine combination between the EDAC and AC formulations to ensure both explicit simulation capability and steady-state convergence. In the present study, this concept is extended to the GPC model, given by

$$\begin{cases} \dfrac{\partial p}{\partial t} + \dfrac{\partial (\delta p u_j)}{\partial x_j} + \left(\rho_o c_o^2 + \delta(\gamma - 1)p\right) \dfrac{\partial u_j}{\partial x_j} = \delta S_p, \\ \dfrac{\partial u_i}{\partial t} + \dfrac{\partial \left(u_i u_j\right)}{\partial x_j} + \dfrac{1}{\rho_o} \dfrac{\partial p}{\partial x_i} = \nu \dfrac{\partial^2 u_i}{\partial x_j \partial x_j}, \end{cases} \tag{6}$$

where $\delta \in [0,1]$. Through this functional blending, the continuity equation in Eq. (6) recovers the GPC model when $\delta = 1$, while it reduces to the original AC formulation when $\delta = 0$:

$$\begin{cases} \dfrac{\partial p}{\partial t} + \dfrac{\partial (p u_j)}{\partial x_j} + \left(\rho_o c_o^2 + (\gamma - 1)p\right) \dfrac{\partial u_j}{\partial x_j} = S_p, & \text{for } \delta = 1, \\ \dfrac{\partial p}{\partial t} + \rho_o c_o^2 \dfrac{\partial u_j}{\partial x_j} = 0, & \text{for } \delta = 0. \end{cases} \tag{7}$$

Furthermore, to ensure convergence toward the steady solution of incompressible flows, the transition from the GPC to the AC formulation should be applied within the quasi-steady-state regime. A natural candidate for such a rule is the following, whose practical behavior is examined in Sect. 4.3.1:

$$\delta = \begin{cases} 1, & \text{if } m > \epsilon, \\ 0, & \text{Otherwise}, \end{cases} \quad m = \frac{L_o}{U_o} \frac{L_k(\partial p / \partial t)}{\rho_o c_o^2} \tag{8}$$

where $L_k$ represents the $k$-th order norm operator and $\epsilon$ denotes the user-defined threshold. Here, $L_o$ and $U_o$ are the reference length and velocity of the problem, so that $m$ is dimensionless; for the cavity of Sect. 4.3 both are unity. For the remainder of this paper, we denote the governing system in Eq. (6) as the extended GPC (EGPC) model.

*Remark*. Adopting the following non-dimensionalization [12]:

$$\rho = \rho_o \hat{\rho}, \qquad u_i = U_o \hat{u}_i, \qquad x_i = L_o \hat{x}_i, \qquad p = \rho_o U_o^2 \hat{p}, \qquad t = \frac{L_o}{U_o} \hat{t}, \tag{9}$$

where $L_o$ and $U_o$ represent characteristic length and velocity scales, respectively, Eq. (6) can be expressed in a non-dimensional form as:

$$\begin{cases} \dfrac{\partial \hat{p}}{\partial \hat{t}} + \dfrac{\partial (\delta \hat{p} \hat{u}_j)}{\partial \hat{x}_j} + \left( \dfrac{1}{\text{Ma}^2} + \delta(\gamma - 1)\hat{p} \right) \dfrac{\partial \hat{u}_j}{\partial \hat{x}_j} = \delta \left( \dfrac{1}{\text{Re}} \dfrac{\nu_p}{\nu} \dfrac{\partial^2 \hat{p}}{\partial \hat{x}_j \partial \hat{x}_j} - \hat{\lambda}_p \hat{p} \right), \\ \dfrac{\partial \hat{u}_i}{\partial \hat{t}} + \dfrac{\partial (\hat{u}_i \hat{u}_j)}{\partial \hat{x}_j} + \dfrac{\partial \hat{p}}{\partial \hat{x}_i} = \dfrac{1}{\text{Re}} \dfrac{\partial^2 \hat{u}_i}{\partial \hat{x}_j \partial \hat{x}_j}, \end{cases} \tag{10}$$

where $\text{Re} = U_o L_o / \nu$ and $\text{Ma} = U_o / c_o$ denote the Reynolds and pseudo-Mach numbers, respectively, and the dimensionless pressure-damping coefficient is defined as $\hat{\lambda}_p = (L_o / U_o) \lambda_p$.

# 3. Numerical implementations

## 3.1. Eigenstructure of the hyperbolic subsystem

Eq. (6) consists of hyperbolic and parabolic components. To handle the hyperbolic part, an approximate Riemann solver is employed. For simplicity, we consider the $x$-split hyperbolic part of Eq. (6), given by:

$$
\begin{cases}
\dfrac{\partial p}{\partial t} + \dfrac{\partial (\delta p u + \rho_o c_o^2 u)}{\partial x} + \delta(\gamma - 1) p \dfrac{\partial u}{\partial x} = 0, \\
\dfrac{\partial u}{\partial t} + \dfrac{\partial (uu + p/\rho_o)}{\partial x} = 0, \\
\dfrac{\partial \theta}{\partial t} + \dfrac{\partial (\theta u)}{\partial x} = 0,
\end{cases}
\tag{11}
$$

whose flux-plus-nonconservative form reads

$$
\frac{\partial \mathbf{u}}{\partial t} + \frac{\partial \mathbf{f}}{\partial x} + \mathbf{h} \frac{\partial \mathbf{u}}{\partial x} = 0,
\tag{12}
$$

where

$$
\mathbf{u} = \begin{pmatrix} p \\ u \\ \theta \end{pmatrix}, \mathbf{f} = \begin{pmatrix} \delta p u + \rho_o c_o^2 u \\ uu + p/\rho_o \\ \theta u \end{pmatrix}, \mathbf{h} = \begin{pmatrix} 0 & \delta(\gamma - 1)p & 0 \\ 0 & 0 & 0 \\ 0 & 0 & 0 \end{pmatrix}
\tag{13}
$$

As the third term on the left-hand side of Eq. (12) is a non-conservative product, we can transform Eq. (12) into the quasi-linear form as follows:

$$
\frac{\partial \mathbf{u}}{\partial t} + \mathbf{A} \frac{\partial \mathbf{u}}{\partial x} = \mathbf{0}
\tag{14}
$$

where $\mathbf{A}$ is the Jacobian matrix, given by

$$\mathbf{A} = \begin{pmatrix} \delta u & \delta\gamma p + \rho_o c_o^2 & 0 \\ 1/\rho_o & 2u & 0 \\ 0 & \theta & u \end{pmatrix}. \tag{15}$$

This matrix can be diagonalized as $\mathbf{A} = \mathbf{R}\mathbf{\Lambda}\mathbf{R}^{-1}$, where $\mathbf{R} = (\mathbf{r}_1, \mathbf{r}_2, \mathbf{r}_3)$ and $\mathbf{\Lambda} = \text{diag}(\lambda_1, \lambda_2, \lambda_3)$. The right eigenvectors are given by

$$\mathbf{r}_1 = \begin{pmatrix} \dfrac{\rho_o}{4}(\delta u + a)((\delta - 2)u + a) \\ \dfrac{\delta u + a}{2} \\ \theta \end{pmatrix}, \mathbf{r}_2 = \begin{pmatrix} 0 \\ 0 \\ 1 \end{pmatrix}, \mathbf{r}_3 = \begin{pmatrix} \dfrac{\rho_o}{4}(\delta u - a)((\delta - 2)u - a) \\ \dfrac{\delta u - a}{2} \\ \theta \end{pmatrix}, \tag{16}$$

associated with eigenvalues

$$\lambda_1 = \frac{(2 + \delta)u + a}{2}, \lambda_2 = u, \lambda_3 = \frac{(2 + \delta)u - a}{2}, \tag{17}$$

respectively, where $a = \sqrt{(2 - \delta)^2 u^2 + 4(c_o^2 + \delta\gamma p/\rho_o)}$. It is worth noting that $p$ represents the fluctuating component of pressure and, therefore, is not required to satisfy the non-negativity condition (See [12]). As the EGPC model is formulated for incompressible flows, the flow regime should remain subcritical. Hence, the artificial sound speed should be chosen large enough to satisfy $\lambda_1 > 0$ and $\lambda_3 < 0$, ensuring the correct wave pattern and distinct eigenvalues characteristic of subcritical flows (Figure. 1). Under this condition, Eq. (11) becomes strictly hyperbolic. The characteristic fields associated with $\lambda_1$ and $\lambda_3$ are genuinely nonlinear, where shock and/or rarefaction waves may develop. In contrast, the field corresponding to $\lambda_2$ is linearly degenerate, along which a contact discontinuity can propagate. It is easily shown that the eigen-structure given by Eqs. (16) and (17) reduces to that of the AC model [3] when $\delta = 0$, to that of the original EDAC [4] when $\delta = 1$ and $\gamma = 0$, and to that of the modified EDAC [11] when $\delta = \gamma = 1$.

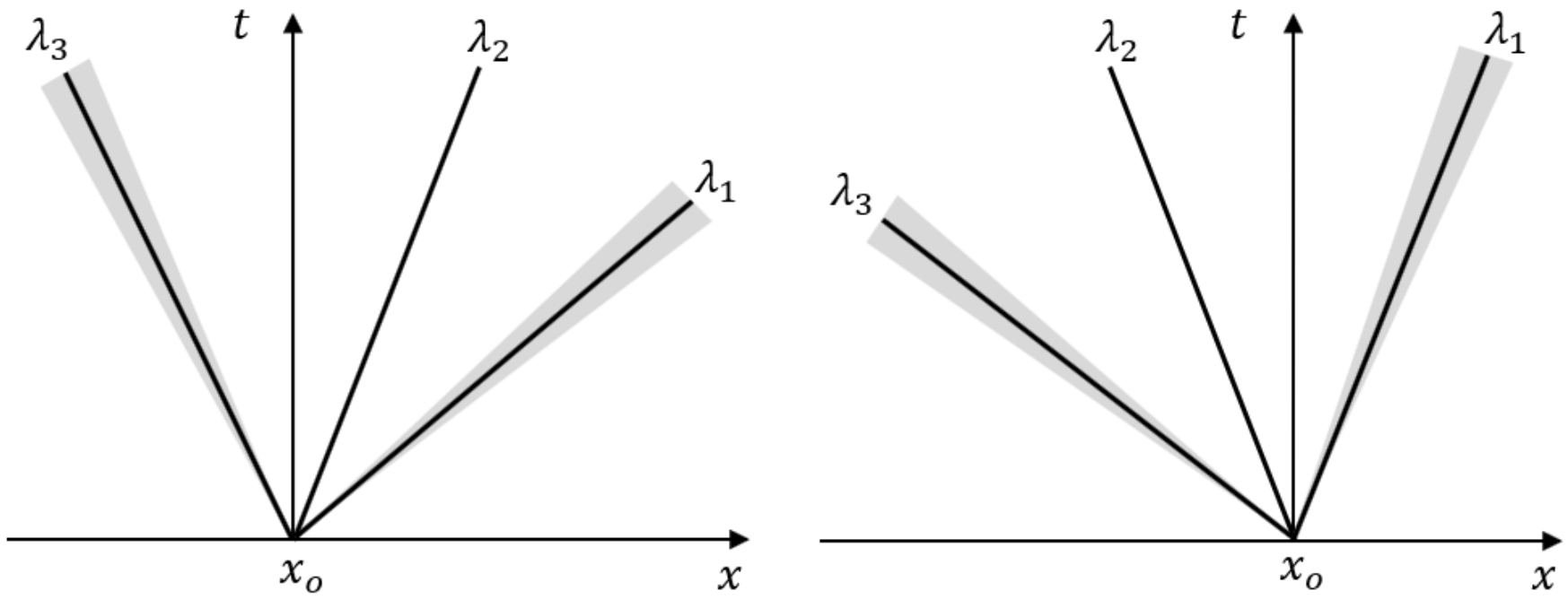

Figure 1. The wave configuration admissible in the subcritical regime in the $x$–$t$ plane.

## 3.2. Path-conservative high-order Riemann solvers for hyperbolic subsystem

In this section, two approximate Riemann solvers are developed for the hyperbolic subsystem in Eq. (11). The first solver is an Osher-type path-conservative scheme formulated for the quasi-linear form in Eq. (14), whereas the second is a simpler Lax–Friedrichs-type path-conservative scheme formulated directly for the flux-plus-nonconservative-product form in Eq. (12).

### *3.2.1. Path-conservative Osher-type scheme*

By integrating Eq. (14) over the control volume $[x_{i-1/2}, x_{i+1/2}]$, the semi-discrete form is obtained as follows:

$$\frac{d\overline{\mathbf{u}}_i}{dt} = -\frac{1}{\Delta x}\left[\int_{x_{i-1/2}^{R}}^{x_{i+1/2}^{L}} \left(\mathbf{A}\frac{\partial \mathbf{u}}{\partial x}\right) dx + \left(\mathbf{H}_{i+1/2}^{-} + \mathbf{H}_{i-1/2}^{+}\right)\right] \tag{18}$$

where the overbar represents a cell-averaged quantity, $\Delta x$ denotes the cell size, $x_{i+1/2}^{L} = x_{i+1/2} - \epsilon$ and $x_{i-1/2}^{R} = x_{i-1/2} + \epsilon$ denote the left- and right-sided limits approaching the cell interfaces, respectively, with $\varepsilon \rightarrow 0^{+}$ensuring that discontinuities at the interfaces are accounted for separately through the non-conservative contributions. $\mathbf{H}_{i+1/2}^{-}$ and $\mathbf{H}_{i-1/2}^{+}$ represent the contributions arising from the non-conservative products in Eq. (14) at the right and left interfaces of the $i$-th cell, respectively, and are given by:

$$\mathbf{H}_{i+1/2}^{-} = \int_{x_{i+1/2}^{L}}^{x_{i+1/2}} \left( \mathbf{A} \frac{\partial \mathbf{u}}{\partial x} \right) dx \text{ and } \mathbf{H}_{i-1/2}^{+} = \int_{x_{i-1/2}}^{x_{i-1/2}^{R}} \left( \mathbf{A} \frac{\partial \mathbf{u}}{\partial x} \right) dx. \tag{19}$$

Applying the path-conservative scheme for $\mathbf{H}_{i+1/2}^{\pm}$ yields [16–19]:

$$\mathbf{H}_{i+1/2}^{-} + \mathbf{H}_{i+1/2}^{+} = \int_{0}^{1} \mathbf{A}\left( \mathbf{\Phi}(\mathbf{u}_{i+1/2}^{L}, \mathbf{u}_{i+1/2}^{R}, s) \right) \frac{\partial \mathbf{\Phi}(\mathbf{u}_{i+1/2}^{L}, \mathbf{u}_{i+1/2}^{R}, s)}{\partial s} ds, \tag{20}$$

where, $s \in [0,1]$ represents the parameter, and $\mathbf{u}_{i+1/2}^{L}$ and $\mathbf{u}_{i+1/2}^{R}$ denote the reconstructed values on the left and right sides of the cell interface, respectively. In the present study, the weighted essentially non-oscillatory (WENO) method is employed to achieve high-order spatial accuracy: the cell-interface states are obtained by WENO reconstruction from the cell-averaged values [20]. $\mathbf{\Phi}(\mathbf{u}^{L}, \mathbf{u}^{R}, \mathrm{s}) = (\Phi_{p}(p^{L}, p^{R}, s), \Phi_{u}(u^{L}, u^{R}, s), \Phi_{\theta}(\theta^{L}, \theta^{R}, s))$ represents the monotonic and continuous paths connecting to the left and right states, i.e., $\mathbf{\Phi}(\mathrm{s} = 0) = \mathbf{u}^{L}$ and $\mathbf{\Phi}(\mathrm{s} = 1) = \mathbf{u}^{R}$. By choosing linear paths, i.e.,

$$\mathbf{\Phi}(\mathbf{u}^{L}, \mathbf{u}^{R}, \mathrm{s}) = \mathbf{u}^{L} + s(\mathbf{u}^{R} - \mathbf{u}^{L}), \tag{21}$$

which is the simplest choice, Eq. (20) becomes

$$\mathbf{H}_{i+1/2}^{-} + \mathbf{H}_{i+1/2}^{+} = \left[ \int_{0}^{1} \mathbf{A}\left( \mathbf{\Phi}(\mathbf{u}_{i+1/2}^{L}, \mathbf{u}_{i+1/2}^{R}, s) \right) ds \right] (\mathbf{u}_{i+1/2}^{R} - \mathbf{u}_{i+1/2}^{L}). \tag{22}$$

The Osher-type scheme for the path-integral term in Eq. (22) yields [21,22]:

$$\int_{0}^{1} \mathbf{A}\left( \mathbf{\Phi}(\mathbf{u}_{i+1/2}^{L}, \mathbf{u}_{i+1/2}^{R}, s) \right) ds = \frac{1}{2} (\mathbf{A}_{i+1/2}^{-} + \mathbf{A}_{i+1/2}^{+}), \tag{23}$$

with

$$\mathbf{A}^{\pm}_{i+1/2} = \frac{1}{2}\int_0^1 \left[\mathbf{A}\left(\mathbf{\Phi}(\mathbf{u}^L_{i+1/2}, \mathbf{u}^R_{i+1/2}, s)\right) \pm \left|\mathbf{A}\left(\mathbf{\Phi}(\mathbf{u}^L_{i+1/2}, \mathbf{u}^R_{i+1/2}, s)\right)\right|\right] ds, \tag{24}$$

where $|\mathbf{A}| = \mathbf{R}|\mathbf{\Lambda}|\mathbf{R}^{-1}$. $\mathbf{H}^{\pm}_{i+1/2}$ can be defined as follows:

$$\mathbf{H}^{\pm}_{i+1/2} = \mathbf{A}^{\pm}_{i+1/2}\left(\mathbf{u}^R_{i+1/2} - \mathbf{u}^L_{i+1/2}\right). \tag{25}$$

Moreover, since all entries of the Jacobian matrix $\mathbf{A}$ are linear functions of the primitive variable $\mathbf{u}$, commutativity between the integral and $\mathbf{A}(\mathbf{u})$ operator holds as follows:

$$\begin{cases} \displaystyle\int_0^1 \mathbf{A}(\mathbf{\Phi}(\mathbf{u}^L, \mathbf{u}^R, s))ds = \mathbf{A}\left(\int_0^1 \mathbf{\Phi}(\mathbf{u}^L, \mathbf{u}^R, s)ds\right) = \mathbf{A}(\tilde{\mathbf{u}}), \\ \displaystyle\int_0^1 |\mathbf{A}(\mathbf{\Phi}(\mathbf{u}^L, \mathbf{u}^R, s))|ds = \left|\mathbf{A}\left(\int_0^1 \mathbf{\Phi}(\mathbf{u}^L, \mathbf{u}^R, s)ds\right)\right| = |\mathbf{A}(\tilde{\mathbf{u}})|, \end{cases} \tag{26}$$

with

$$\tilde{\mathbf{u}} = \frac{\mathbf{u}^L + \mathbf{u}^R}{2}. \tag{27}$$

Therefore, substituting Eq. (26) to Eq. (25) yields:

$$\mathbf{H}^{\pm}_{i+1/2} = \frac{1}{2}\left(\mathbf{A}(\tilde{\mathbf{u}}_{i+1/2}) \pm \left|\mathbf{A}(\tilde{\mathbf{u}}_{i+1/2})\right|\right)\left(\mathbf{u}^R_{i+1/2} - \mathbf{u}^L_{i+1/2}\right). \tag{28}$$

The integral term in Eq. (18) can be approximated using numerical quadrature as:

$$\int_{x^R_{i-1/2}}^{x^L_{i+1/2}} \left(\mathbf{A}\frac{\partial \mathbf{u}}{\partial x}\right) dx \approx \sum_{k=1}^{N_p} \omega_j \mathbf{A}\left(\mathbf{u}_i^{(k)}\right)\frac{\partial \mathbf{u}}{\partial x}\left(\mathbf{u}_i^{(k)}\right), \tag{29}$$

where $\mathbf{u}_i^{(k)}$ denotes the interpolated solution at the $k$-th quadrature point (e.g., Gauss-Legendre points) within the $i$-th cell, $\omega_k$ is the corresponding quadrature weight, and $N_p$ is the number of quadrature point. Although this approach is straightforward, it incurs a substantial computational burden, as numerical quadrature must be constructed in every cell and the spatial derivative $\partial \mathbf{u}/\partial x$ need to be computed at each quadrature point. Alternatively, Eq. (18) can be numerically integrated by using uniformly spaced intercell points and a piecewise-linear approximation as follows:

$$\int_{x_{i-1/2}^{R}}^{x_{i+1/2}^{L}} \left( \mathbf{A} \frac{\partial \mathbf{u}}{\partial x} \right) dx \approx d\boldsymbol{F}_{(N_p)}^{\text{2nd}} = \sum_{k=1}^{N_p} \mathbf{A} \left( \frac{\mathbf{u}_i^{(k)} + \mathbf{u}_i^{(k+1)}}{2} \right) \left( \mathbf{u}_i^{(k+1)} - \mathbf{u}_i^{(k)} \right), \tag{30}$$

where $\mathbf{u}_i^{(1)} = \mathbf{u}_{i-1/2}^{R}$ and $\mathbf{u}_i^{(N_p+1)} = \mathbf{u}_{i+1/2}^{L}$. Eq. (30) is second-order accurate due to the piecewise linear approximation. Indeed, due to the linearity between $\mathbf{A}$ and $\mathbf{u}$, Eq. (30) reduces to the trapezoidal sum as follows:

$$d\boldsymbol{F}_{(N_p)}^{\text{2nd}} = \frac{1}{2} \sum_{k=1}^{N_p} \left[ \mathbf{A}_x \left( \mathbf{u}_i^{(k)} \right) + \mathbf{A}_x \left( \mathbf{u}_i^{(k+1)} \right) \right] \left( \mathbf{u}_i^{(k+1)} - \mathbf{u}_i^{(k)} \right). \tag{31}$$

Thus, using the asymptotic expansion of the trapezoidal sum [23,24], we can formulate the higher-order approximation via a linear combination of $d\boldsymbol{F}_{(N_p)}^{\text{2nd}}$. For instance, a fourth-order approximation can be formulated as:

$$\int_{x_{i-1/2}^{R}}^{x_{i+1/2}^{L}} \left( \mathbf{A} \frac{\partial \mathbf{u}}{\partial x} \right) dx \approx d\boldsymbol{F}^{\text{4th}} = \frac{4}{3} d\boldsymbol{F}_{(3)}^{\text{2nd}} - \frac{1}{3} d\boldsymbol{F}_{(2)}^{\text{2nd}}, \tag{32}$$

where

$$d\boldsymbol{F}_{(2)}^{\text{2nd}} = \mathbf{A} \left( \frac{\mathbf{u}_{i+1/2}^{L} + \mathbf{u}_{i-1/2}^{R}}{2} \right) \left( \mathbf{u}_{i+1/2}^{L} - \mathbf{u}_{i-1/2}^{R} \right) \tag{33}$$

and

$$d\boldsymbol{F}_{(3)}^{\text{2nd}} = \mathbf{A} \left( \frac{\mathbf{u}_{i+1/2}^{L} + \mathbf{u}_i^{n}}{2} \right) \left( \mathbf{u}_{i+1/2}^{L} - \mathbf{u}_i^{n} \right) + \mathbf{A} \left( \frac{\mathbf{u}_i^{n} + \mathbf{u}_{i-1/2}^{R}}{2} \right) \left( \mathbf{u}_i^{n} - \mathbf{u}_{i-1/2}^{R} \right). \tag{34}$$

This approach not only eliminates the need to evaluate the spatial derivative at each intercell point, thereby significantly reducing the computational cost, but also enables the construction of schemes up to fourth-order accuracy using only cell-centered values and cell-interface states, without explicitly computing additional intercell points.

It should be noted that $\mathbf{u}_i^n$ in Eq. (34) denotes the cell-centered point value rather than the cell-averaged value. The two are related by

$$\overline{\mathbf{u}}_i = \mathbf{u}(x_i) + \frac{\Delta x^2}{24}\frac{\partial^2 \mathbf{u}}{\partial x^2}(x_i) + O(\Delta x^4). \tag{35}$$

Direct substitution of the cell-averaged value for the cell-centered point value therefore introduces an $O(\Delta x^2)$ contribution into $d\overline{\mathbf{u}}_i/dt$ in Eq. (18). To retain the design order of accuracy of Eq. (32), the average-to-point transformation from $\overline{\mathbf{u}}_i^n$ and $\mathbf{u}_i^n$ must be performed with the corresponding order of accuracy. Although this transformation can be obtained by deconvolution, here we employ the following approximation. For fourth-order accuracy, the cell-centered point value is recovered as

$$\mathbf{u}_i = \mathbf{u}(x_i) = \overline{\mathbf{u}}_i - \frac{1}{24}(\overline{\mathbf{u}}_{i+1} - 2\overline{\mathbf{u}}_i + \overline{\mathbf{u}}_{i-1}) + O(\Delta x^4). \tag{36}$$

For accuracy higher than fourth order, a higher-order average-to-point transformation using a wider stencil must be employed consistently with the orders of the WENO method and non-conservative term approximation (32).

Finally, substituting Eqs. (28) and (32)–(34) into Eq. (18) yields:

$$\begin{aligned}
\frac{d\overline{\mathbf{u}}_i}{dt} = -\frac{1}{\Delta x}\Bigg[ & d\boldsymbol{F}^{(2m)\text{-th}} \\
& + \frac{1}{2}\Big\{\big(\mathbf{A}(\widetilde{\mathbf{u}}_{i+1/2}) - |\mathbf{A}(\widetilde{\mathbf{u}}_{i+1/2})|\big)\big(\mathbf{u}_{i+1/2}^R - \mathbf{u}_{i+1/2}^L\big) \\
& + \big(\mathbf{A}(\widetilde{\mathbf{u}}_{i-1/2}) + |\mathbf{A}(\widetilde{\mathbf{u}}_{i-1/2})|\big)\big(\mathbf{u}_{i-1/2}^R - \mathbf{u}_{i-1/2}^L\big)\Big\}\Bigg],
\end{aligned} \tag{37}$$

where $m \in \{1,2\}$.

### *3.3.2. Path-conservative Lax–Friedrichs-type scheme*

Integrating Eq. (12) over the control volume $[x_{i-1/2}, x_{i+1/2}]$ yields

$$\frac{d\overline{\mathbf{u}}_i}{dt} = -\frac{1}{\Delta x}\left[\mathbf{f}(\mathbf{u}_{i+1/2}) - \mathbf{f}(\mathbf{u}_{i-1/2}) + \int_{x_{i-1/2}^{R}}^{x_{i+1/2}^{L}} \left(\mathbf{h}\frac{\partial \mathbf{u}}{\partial x}\right) dx + \left(\mathbf{D}_{i+1/2}^{-} + \mathbf{D}_{i-1/2}^{+}\right)\right] \tag{38}$$

where $\mathbf{D}_{i+1/2}^{-}$ and $\mathbf{D}_{i-1/2}^{+}$ represent the contributions arising from the non-conservative term $\mathbf{h}\partial\mathbf{u}/\partial x$ in Eq. (12), given by

$$\mathbf{D}_{i+1/2}^{-} = \int_{x_{i+1/2}^{L}}^{x_{i+1/2}} \left(\mathbf{h}\frac{\partial \mathbf{u}}{\partial x}\right) dx \text{ and } \mathbf{D}_{i-1/2}^{+} = \int_{x_{i-1/2}}^{x_{i-1/2}^{R}} \left(\mathbf{h}\frac{\partial \mathbf{u}}{\partial x}\right) dx. \tag{39}$$

To capture discontinuous weak solutions, the reconstruction (or interpolation) provides two one-sided interface states $\mathbf{u}_{i+1/2}^{L}$ and $\mathbf{u}_{i+1/2}^{R}$, rather than the single interface value $\mathbf{u}_{i+1/2}$ required in Eq. (38). The non-conservative contributions $\mathbf{D}_{i+1/2}^{\mp}$ are likewise not directly available, since they depend on the solution to the local Riemann problem. The interface flux and the corresponding non-conservative contribution on each side are therefore represented jointly by a numerical interface function of the two interface states. In a conservative scheme, a single numerical flux is shared by the two cells adjacent to an interface, being subtracted from the cell on the left and added to the cell on the right. This is not possible for the present nonconservative system. The jump across the interface contains the path integral of the nonconservative product, whose contribution is distributed by the path-conservative formulation between the two adjacent cells. Consequently, the two neighboring cells generally receive different contributions from the same interface, and two numerical interface functions are required:

$$
\begin{aligned}
\mathbf{f}\left(\mathbf{u}_{i+1/2}^{L}\right) + \mathbf{D}_{i+1/2}^{-} &= \mathcal{D}^{-}\left(\mathbf{u}_{i+1/2}^{L}, \mathbf{u}_{i+1/2}^{R}\right), \\
\mathbf{f}\left(\mathbf{u}_{i+1/2}^{R}\right) - \mathbf{D}_{i+1/2}^{+} &= \mathcal{D}^{+}\left(\mathbf{u}_{i+1/2}^{L}, \mathbf{u}_{i+1/2}^{R}\right),
\end{aligned}
\tag{40}
$$

so that Eq. (38) becomes $d\overline{\mathbf{u}}_i/dt = -\Delta x^{-1}\left[\mathcal{D}_{i+1/2}^{-} - \mathcal{D}_{i-1/2}^{+} + \int_{x_{i-1/2}^{R}}^{x_{i+1/2}^{L}} (\mathbf{h}\partial_x \mathbf{u})dx\right]$. Subtracting the two relations in Eq. (40) eliminates the unknown interface flux and yields the path-conservative consistency condition

$$
\mathcal{D}^{-} - \mathcal{D}^{+} = \mathbf{D}_{i+1/2}^{-} + \mathbf{D}_{i+1/2}^{+} = \int_0^1 \mathbf{h}\left(\mathbf{\Phi}(s)\right)ds\left(\mathbf{u}_{i+1/2}^{R} - \mathbf{u}_{i+1/2}^{L}\right),
\tag{41}
$$

where the last equality holds for the linear path (21). Thus, the difference between the two numerical interface functions exactly represents the jump contribution of the nonconservative product across the interface, while both reduce to $\mathbf{f}(\mathbf{u})$ when the reconstructed states coincide. The numerical interface functions $\mathcal{D}^{\mp}$ can be evaluated using the path-conservative Lax–Friedrichs-type method [16,17,19] as

$$
\begin{aligned}
\mathcal{D}^{\mp}&\left(\mathbf{u}_{i+1/2}^{L}, \mathbf{u}_{i+1/2}^{R}\right) \\
&= \frac{1}{2}\left[\mathbf{f}\left(\mathbf{u}_{i+1/2}^{R}\right) + \mathbf{f}\left(\mathbf{u}_{i+1/2}^{L}\right)\right] \\
&+ \frac{1}{2}\left[\pm\int_0^1 \mathbf{h}\left(\mathbf{\Phi}(s)\right)ds - \Theta\mathbf{I}\right]\left(\mathbf{u}_{i+1/2}^{R} - \mathbf{u}_{i+1/2}^{L}\right)
\end{aligned}
\tag{42}
$$

where $\mathbf{\Phi}(s)$ abbreviates $\mathbf{\Phi}\left(\mathbf{u}_{i+1/2}^{L}, \mathbf{u}_{i+1/2}^{R}, s\right)$, $\mathbf{I}$ is the identity matrix, and $\Theta$ is the numerical-viscosity coefficient. Setting $\Theta = \Theta_{i+1/2} = \max\limits_{k}(|\lambda_k(\mathbf{u}_{i+1/2}^{R})|, |\lambda_k(\mathbf{u}_{i+1/2}^{L})|)$ yields the local Lax–Friedrichs (Rusanov) variant, whereas $\Theta = \max\limits_{i,k}|\lambda_k(\mathbf{u}_i^n)|$ yields the global Lax–Friedrichs variant. The former is used for the one-dimensional computations in Sects. 4.1 and 4.2, whereas the latter is used for all two-dimensional computations in Sects. 4.3–4.5. As with the Jacobian matrix $\mathbf{A}$ of the previous section, the non-conservative coefficient $\mathbf{h}$ depends linearly on the primitive variable $\mathbf{u}$ along the chosen straight-line path (21). Therefore, the path integral can be evaluated exactly as

$$\int_0^1 \mathbf{h}\left(\boldsymbol{\Phi}(\mathbf{u}_{i+1/2}^L, \mathbf{u}_{i+1/2}^R, s)\right) ds = \frac{1}{2}\left(\mathbf{h}(\mathbf{u}_{i+1/2}^L) + \mathbf{h}(\mathbf{u}_{i+1/2}^R)\right) = \mathbf{h}\left(\frac{\mathbf{u}_{i+1/2}^L + \mathbf{u}_{i+1/2}^R}{2}\right) = \mathbf{h}(\tilde{\mathbf{u}}). \tag{43}$$

Therefore, Eq. (42) reduces to

$$\mathcal{D}^{\mp}(\mathbf{u}_{i+1/2}^L, \mathbf{u}_{i+1/2}^R) = \frac{1}{2}\left[\mathbf{f}(\mathbf{u}_{i+1/2}^R) + \mathbf{f}(\mathbf{u}_{i+1/2}^{\mathrm{L}}) + (\pm\mathbf{h}(\tilde{\mathbf{u}}) - \Theta)\left(\mathbf{u}_{i+1/2}^R - \mathbf{u}_{i+1/2}^L\right)\right]. \tag{44}$$

Meanwhile, the integral term in Eq. (38) can be approximated via the same procedure as that employed for the integral term in Eq. (18). The resulting approximation is obtained from Eqs. (29)–(36) by replacing $\mathbf{A}$ with $\mathbf{h}$. For example, the fourth order high-order well-balanced approximation reads

$$\int_{x_{i-1/2}^R}^{x_{i+1/2}^L} \left(\mathbf{h}\frac{\partial \mathbf{u}}{\partial x}\right) dx \approx \mathbf{s}^{4\mathrm{th}} = \frac{4}{3}\mathbf{s}_{(3)}^{2\mathrm{nd}} - \frac{1}{3}\mathbf{s}_{(2)}^{2\mathrm{nd}}, \tag{45}$$

where

$$\mathbf{s}_{(2)}^{2\mathrm{nd}} = \mathbf{h}\left(\frac{\mathbf{u}_{i+1/2}^L + \mathbf{u}_{i-1/2}^R}{2}\right)\left(\mathbf{u}_{i+1/2}^L - \mathbf{u}_{i-1/2}^R\right) \tag{46}$$

and

$$\mathbf{s}_{(3)}^{2\mathrm{nd}} = \mathbf{h}\left(\frac{\mathbf{u}_{i+1/2}^L + \mathbf{u}_i^n}{2}\right)\left(\mathbf{u}_{i+1/2}^L - \mathbf{u}_i^n\right) + \mathbf{h}\left(\frac{\mathbf{u}_i^n + \mathbf{u}_{i-1/2}^R}{2}\right)\left(\mathbf{u}_i^n - \mathbf{u}_{i-1/2}^R\right). \tag{47}$$

Finally, substituting Eqs. (40), (44)–(47) into the semi-discrete form (38) yields

$$\frac{d\bar{\mathbf{u}}_i}{dt} = -\frac{1}{\Delta x}\left[\mathcal{D}(\mathbf{u}_{i+1/2}^L, \mathbf{u}_{i+1/2}^R) - \mathcal{D}(\mathbf{u}_{i-1/2}^L, \mathbf{u}_{i-1/2}^R) + \mathbf{s}^{(2m)\text{-th}}\right], \tag{48}$$

where $m \in \{1,2\}$.

*Remark* The second-order derivatives appearing in the pressure and viscous dissipation terms are approximated using the centered WENO (CWENO) method [24]. Time integration of Eq. (37) is conducted using the third order total-variation-diminishing (TVD) Runge–Kutta scheme [25], given by:

$$
\begin{cases}
\overline{\mathbf{u}}^{(1)} = \overline{\mathbf{u}}^{n} + \Delta t \mathcal{L}(\overline{\mathbf{u}}^{n}), \\
\overline{\mathbf{u}}^{(2)} = \dfrac{3}{4}\overline{\mathbf{u}}^{n} + \dfrac{1}{4}\left[\overline{\mathbf{u}}^{(1)} + \Delta t \mathcal{L}\left(\overline{\mathbf{u}}^{(1)}\right)\right], \\
\overline{\mathbf{u}}^{n+1} = \dfrac{1}{3}\overline{\mathbf{u}}^{n} + \dfrac{2}{3}[\overline{\mathbf{u}}^{(2)} + \Delta t \mathcal{L}(\overline{\mathbf{u}}^{(2)})],
\end{cases}
\tag{49}
$$

where $\Delta t$ denotes the time-step size, the superscript $n$ represents the discrete time level, and $\mathcal{L}$ denotes the spatial discretization operator.

The complete procedure is summarized in Algorithm 1. Steps 6–15 differ between the two solvers only in the construction of the interface and cell-interior contributions; all remaining steps are identical. This common structure allows a single implementation to recover any of the pseudo-compressibility models introduced in Sect. 2 through appropriate choices of $\delta$ and $\gamma$. The time step is determined at the beginning of each step from the characteristic and diffusive stability restrictions,

$$
\Delta t \leftarrow \frac{CFL}{\max\limits_{i}\left[\dfrac{\lambda_{max}(\mathbf{u}_i^n)}{\Delta x} + \dfrac{2\max(\nu, \nu_p)}{\Delta x^2}\right]}
\tag{50}
$$

where $CFL$ is the Courant number and $\lambda_{max}$ is the largest characteristic speed of Eq. (17), with the maximum taken over all cells. The second term accounts for the diffusive restriction associated with the larger of the kinematic viscosity $\nu$ and pressure diffusivity $\nu_p$. In two dimensions, the corresponding restriction is evaluated in each coordinate direction using the appropriate characteristic speed and mesh spacing, and the smaller time step is adopted.

**Algorithm 1** One time step of the EGPC solver, from $\overline{\mathbf{u}}^{n}$ to $\overline{\mathbf{u}}^{n+1}$, in the finite-volume formulation

Input: cell averages $\overline{\mathbf{u}}_i^n = (p, u, \theta)_i^n$; parameters $\delta$, $\gamma$, $\rho_o$, $c_o$, $\nu$, $\nu_p$; threshold $\epsilon$

Output: cell averages $\overline{\mathbf{u}}_i^{n+1}$

1: $\Delta t \leftarrow \mathrm{CFL}/\max_{i}\left(\lambda_{\max}(\mathbf{u}_i^n)/\Delta x + 2\max(\nu, \nu_p)/\Delta x^2\right)$ $\rhd$ eigenvalues from Eq.(17)

2: **For** Runge-Kutta stage $s = 1, 2, 3$ **do** $\rhd$ TVD-RK3, Eq. (49)

3: $\mathbf{u}_{i+1/2}^{L}, \mathbf{u}_{i+1/2}^{R} \leftarrow \mathrm{WENO}\left(\overline{\mathbf{u}}^{(s)}\right)$ $\rhd$ reconstruction [20]

4: $\mathbf{u}(x_i) \leftarrow \overline{\mathbf{u}}_i - \frac{1}{24}(\overline{\mathbf{u}}_{i+1} - 2\overline{\mathbf{u}}_i + \overline{\mathbf{u}}_{i-1})$ $\rhd$ cell average to point value, Eq. (35)

5: $\widetilde{\mathbf{u}}_{i+1/2} \leftarrow \frac{1}{2}\left(\mathbf{u}_{i+1/2}^{L} + \mathbf{u}_{i+1/2}^{R}\right)$ $\rhd$ exact path integral for the linear path Eq. (21)

6: **if** Osher-type solver (DOT) **then**

7: $\mathbf{H}_{i+1/2}^{\pm} \leftarrow \frac{1}{2}\left[\mathbf{A}(\widetilde{\mathbf{u}}_{i+1/2}) \pm |\mathbf{A}(\widetilde{\mathbf{u}}_{i+1/2})|\right]\left(\mathbf{u}_{i+1/2}^{R} - \mathbf{u}_{i+1/2}^{L}\right)$ $\rhd$ Eqs. (15), (28)

8: $d\mathbf{F}^{4\mathrm{th}} \leftarrow \frac{4}{3} d\mathbf{F}_{(3)}^{2\mathrm{nd}} - \frac{1}{3} d\mathbf{F}_{(2)}^{2\mathrm{nd}}$ $\rhd$ cell interior, Eqs. (32)–(34)

9: $\mathcal{L}_i \leftarrow -\frac{1}{\Delta x}\left[d\mathbf{F}^{4\mathrm{th}} + \mathbf{H}_{i+1/2}^{-} + \mathbf{H}_{i-1/2}^{+}\right]$ $\rhd$ Eq. (37)

10: **else** (Lax–Friedrichs-type solver, RsPC)

11: $\Theta_{i+1/2} \leftarrow \max_{k}(|\lambda_k(\mathbf{u}_{i+1/2}^{R})|, |\lambda_k(\mathbf{u}_{i+1/2}^{L})|)$ $\rhd$ global maximum for the LF variant

12: $\mathcal{D}^{\mp} \leftarrow \frac{1}{2}[\mathbf{f}(\mathbf{u}^R) + \mathbf{f}(\mathbf{u}^L) + (\pm\mathbf{h}(\widetilde{\mathbf{u}}) - \Theta\mathbf{I})(\mathbf{u}^R - \mathbf{u}^L)]$ $\rhd$ Eqs.(39), (44)

13: $\mathbf{s}^{4\mathrm{th}} \leftarrow \frac{4}{3}\mathbf{s}_{(3)}^{2\mathrm{nd}} - \frac{1}{3}\mathbf{s}_{(2)}^{2\mathrm{nd}}$ $\rhd$ cell interior, Eqs. (45)–(47)

14: $\mathcal{L}_i \leftarrow -\frac{1}{\Delta x}\left[\mathcal{D}_{i+1/2}^{-} - \mathcal{D}_{i-1/2}^{+} + \mathbf{s}^{4\mathrm{th}}\right]$ $\rhd$ Eq. (38)

15: **end if**

16: $\mathcal{L}_i \leftarrow \mathcal{L}_i + \delta\nu_p\partial_{xx}p\mathbf{e}_p + \nu\partial_{xx}u\mathbf{e}_u - \delta\lambda_p p\mathbf{e}_p$ $\rhd$ parabolic part by CWENO, [24]

17: advance the stage with $\mathcal{L}$ $\rhd$ Eq. (49)

18: apply boundary conditions

19: **end for**

20: **If** $m \leq \epsilon$ **then** $\delta \leftarrow 0$ $\rhd$ candidate rule, Eq. (8); see Sect. 4.3.1

21: **end if**

where, step 4 is required only for the cell-interior nonconservative term: the quadrature in steps 8 and 13 is evaluated at the cell center and therefore requires a point value rather than a cell average. Using $\overline{\mathbf{u}}_i$ directly would retain the $O(\Delta x^2)$ error identified in Eq. (35). In one dimension, no such conversion is required for the fluxes or numerical interface functions. In two dimensions (Sect. 3.4), step 4 additionally includes the transverse correction; the face-averaged states obtained in step 3 are converted to face-midpoint values using Eq. (65) before steps 5–14, and the complete contribution in each coordinate direction, assembled through step 16, is converted back to a cell average using Eq. (66).

## 3.3. Constraints on the artificial sound speed.

The eigenstructure derived above assumes a subcritical wave pattern, which imposes lower bounds on the artificial sound speed. The constraints derived in this section ensure that the characteristic speeds remain real and ordered consistently with this wave pattern. They are not intended to constitute sufficient conditions for convergence to the incompressible Navier–Stokes solution, which is a separate asymptotic issue examined empirically in Sect. 4. Following the analysis of [12], four constraints are introduced to enforce the assumed subcritical characteristic structure. First, the elementary waves associated with the characteristic fields of $\lambda_1$ and $\lambda_3$ must propagate in opposite directions. This requirement yields two constraints on $c_o$:

(i) For the rarefaction, the propagation speed is given by the eigenvalue. Hence the requirement becomes $\lambda_1 > 0$ and $\lambda_3 < 0$, which leads to the following constraint on the artificial sound speed:

$$c_o^2 > \delta \left( 2(u^m)^2 - \frac{\gamma p^m}{\rho_o} \right), \tag{51}$$

where $m \in \{L, R\}$ denotes the index indicating the left- and right-side states of the Riemann problem.

(ii) For the shock, the propagation speed is given by the Rankine–Hugoniot relation (see the Remark in this section). Accordingly, the conditions $\sigma_1 > 0$ and $\sigma_3 < 0$, where $\sigma$ denotes the shock speed, lead to

$$c_o^2 > \delta \left[ 2 \left( \frac{u^m + u^{m*}}{2} \right)^2 - \frac{\gamma}{\rho_o} \left( \frac{p^m + p^{m*}}{2} \right) \right]. \tag{52}$$

where the superscript star $(\cdot)^*$ represents the intermediate state in the Riemann solution (see Fig. 1).

Moreover, to preserve the correct solution structure during simulation (see Fig. 1), two additional constraints are introduced to ensure that the rarefaction and shock propagate faster than the contact discontinuity. The contact discontinuity propagates with the intermediate velocity, i.e., $\lambda_2(\mathbf{u}^{m*}) = u^{R*} = u^{L*}$. Hence the following conditions should hold:

(iii) For the rarefaction, the requirement becomes $\lambda_1(\mathbf{u}^{R*}) - u^{R*} > 0$ and $\lambda_3(\mathbf{u}^{L*}) - u^{L*} < 0$, which reduces to

$$c_o^2 > (\delta - 1)(u^{m*})^2 - \frac{\delta\gamma p^{m*}}{\rho_o}, \tag{53}$$

and (iv) for the shock, the requirement becomes $\sigma_1 - u^{R*} > 0$ and $\sigma_3 - u^{L*} < 0$, which reduces to

$$c_o^2 > \frac{\delta(u^m)^2 - (2 - \delta)u^m u^{m*}}{2} - \frac{\delta\gamma}{\rho_o}\left(\frac{p^m + p^{m*}}{2}\right). \tag{54}$$

By appropriately adjusting the parameters $\delta$ and $\gamma$, the EGPC model reduces to the conventional pseudo-compressibility method (e.g., AC, EDAC). In this case, the eigen-structure (15)–(17) and the four constraints (51)–(54) recover those of the conventional pseudo-compressibility formulation. Note that the constraints (52)–(54) require the intermediate state, which can be obtained by solving the Riemann problem. They are therefore not a priori operational bounds that can be evaluated before the computation, which constitutes a limitation of the present analysis. However, obtaining the exact Riemann solution at every time step and at every cell interface is computationally demanding. Therefore, the artificial sound speed $c_o$ should be conservatively chosen to be sufficiently large to satisfy the four constraints discussed above. These constraints are not merely formal: Sect. 4.4 presents a computation in which the first constraint is violated by a few percent, with the discrete solution consequently approaching the boundary of hyperbolicity.

In general, $c_o$ is set to approximately ten times the maximum flow speed [26–28], i.e.,

$$c_o = 10 \max_i(|u_i^n|), \tag{55}$$

a commonly used heuristic that generally provides the scale separation required to prevent pseudo-compressibility effects from interfering with the underlying incompressible dynamics [28]. However, because this criterion is based solely on the velocity scale, it does not by itself guarantee satisfaction of the four constraints above. In particular, a sufficiently large $\gamma$ combined with negative pressure can cause the right-hand sides of these constraints to dominate, as illustrated in Sect. 4.4. In practice, the intermediate velocity rarely exceeds ten times the local cell-centered flow speed. Eq. (55) can therefore be regarded as a reasonably conservative estimate with respect to the constraints in Eqs. (51)–(54).

*Remark.* (Derivation of the shock speed) As the Jacobian matrix includes the non-conservative product, the shock speed can be derived from the generalized Rankine-Hugoniot relation as follows:

$$\sigma[\mathbf{u}] = \int_0^1 \mathbf{A}\big(\mathbf{\Phi}(s)\big) \frac{\partial \mathbf{\Phi}(\mathrm{s})}{\partial s} ds. \tag{56}$$

where $[\cdot]$ denotes the jump operator. Adopting linear paths (see Eq. (21)) between the given state $\mathbf{u}^*$ and the other-side state $\mathbf{u}$, Eq. (56) becomes

$$\sigma[\mathbf{u}] = \int_0^1 \mathbf{A}(\mathbf{\Phi}(s)\, ds\, [\mathbf{u}] = \mathbf{A}\left(\int_0^1 \mathbf{\Phi}(s)\, ds\right) [\mathbf{u}] = \mathbf{A}(\tilde{\mathbf{u}})[\mathbf{u}], \tag{57}$$

where the Jacobian matrix of the EGPC model can be written as:

$$\mathbf{A}(\tilde{\mathbf{u}}) = \begin{pmatrix} \delta\tilde{u} & \delta\gamma\tilde{p} + \rho_o c^2 & 0 \\ 1/\rho_o & 2\tilde{u} & 0 \\ 0 & \tilde{\theta} & \tilde{u} \end{pmatrix}, \tag{58}$$

where $\tilde{p} = (p + p^*)/2$, $\tilde{u} = (u + u^*)/2$ and $\tilde{\theta} = (\theta + \theta^*)/2$. Accordingly, Eq. (56) becomes:

$$\begin{cases} \sigma[p] = \delta\tilde{u}[p] + (\delta\gamma\tilde{p} + \rho_o c^2)[u], \\ \sigma[u] = \dfrac{1}{\rho_o}[p] + 2\tilde{u}[u], \\ \sigma[\theta] = \tilde{\theta}[u] + \tilde{u}[\theta], \end{cases} \tag{59}$$

which forms an eigen-value problem of $\mathbf{A}(\hat{\mathbf{u}})$. Hence, $\sigma$ can be obtained by the eigenvalues of $\mathbf{A}(\hat{\mathbf{u}})$, i.e., $\sigma_k = \lambda_k(\hat{\mathbf{u}})$ with $k \in \{1,2,3\}$. As the shock belongs to the characteristic fields associated with $\lambda_1$ and $\lambda_3$, the speeds of the left and right shocks are given by

$$\sigma_1 = \frac{1}{2}\left[(2+\delta)\frac{u^{R*}+u^{R}}{2} + \sqrt{(2-\delta)^2\left(\frac{u^{R*}+u^{R}}{2}\right)^2 + 4c_o^2 + 4\frac{\delta\gamma}{\rho_o}\left(\frac{p^{R*}+p^{R}}{2}\right)}\right], \tag{60}$$

and

$$\sigma_3 = \frac{1}{2}\left[(2+\delta)\frac{u^{L}+u^{L*}}{2} - \sqrt{(2-\delta)^2\left(\frac{u^{L}+u^{L*}}{2}\right)^2 + 4c_o^2 + 4\frac{\delta\gamma}{\rho_o}\left(\frac{p^{L}+p^{L*}}{2}\right)}\right]. \tag{61}$$

## 3.4. Multi-dimensional extension

The extension of the proposed path-conservative schemes to multiple spatial dimensions is straightforward. For simplicity, we consider the two-dimensional system

$$\frac{\partial \mathbf{u}}{\partial t} + \frac{\partial \mathbf{f}^{(x)}}{\partial x} + \frac{\partial \mathbf{f}^{(y)}}{\partial y} + \mathbf{h}^{(x)}\frac{\partial \mathbf{u}}{\partial x} + \mathbf{h}^{(y)}\frac{\partial \mathbf{u}}{\partial y} = \mathbf{s}, \tag{62}$$

where

$$\mathbf{u} = \begin{pmatrix} p \\ u \\ v \end{pmatrix}, \mathbf{f}^{(x)} = \begin{pmatrix} \delta p u + \rho_o c_o^2 u \\ uu + p/\rho_o \\ vu \end{pmatrix}, \mathbf{f}^{(y)} = \begin{pmatrix} \delta p v + \rho_o c_o^2 v \\ uv \\ vv + p/\rho_o \end{pmatrix}, \tag{63}$$

$$\mathbf{h}^{(x)} = \begin{pmatrix} 0 & \delta(\gamma-1)p & 0 \\ 0 & 0 & 0 \\ 0 & 0 & 0 \end{pmatrix}, \mathbf{h}^{(y)} = \begin{pmatrix} 0 & 0 & \delta(\gamma-1)p \\ 0 & 0 & 0 \\ 0 & 0 & 0 \end{pmatrix}, \mathbf{s} = \begin{pmatrix} \nu_p \Delta p - \lambda_p p \\ \nu \Delta u \\ \nu \Delta v \end{pmatrix} \tag{64}$$

where $\Delta$ denotes the Laplace operator. Neglecting $\mathbf{s}$, the left-hand side constitutes the hyperbolic subsystem of the two-dimensional problem. In a finite-volume framework, integration over a control volume relates the evolution of the cell-averaged solution to the fluxes and nonconservative contributions across its faces, together with the cell-interior contribution of the nonconservative product. At a face normal to the $x$- direction, the interface contribution is obtained directly from the $x$-split one-dimensional Riemann problem introduced above. Similarly, the contribution across a face normal to the $y$-direction is obtained from the corresponding $y$-split Riemann problem.

The $x$- and $y$-split systems have identical characteristic structures under permutation of the velocity components, reflecting the rotational invariance of the hyperbolic subsystem. Consequently, the numerical interface functions at a face normal to the $y$-direction can be evaluated using Algorithm 1 simply by interchanging $u$ and $v$. More generally, for a face of arbitrary orientation, the velocity can be decomposed into its normal and tangential components, allowing the same one-dimensional Riemann solver to be applied in a local coordinate system aligned with the face normal. The resulting interface contribution is then transformed back to the global coordinate system. The nonhyperbolic terms contained in $\mathbf{s}$ can be discretized separately using numerical approximations appropriate to their differential operators. In the present computations, the Laplacian terms are discretized using the high-order CWENO approximation described in [24].

A direct dimension-by-dimension extension of the one-dimensional finite-volume formulation, however, does not generally retain high-order accuracy in multiple dimensions. The states reconstructed from cell-volume averages at a cell face represent face-averaged quantities. Applying the numerical interface function directly to these face-averaged states does not, in general, approximate the corresponding face-averaged numerical flux to the designed order of accuracy. Consequently, even when a higher-order reconstruction is employed, the resulting multidimensional discretization is limited to second-order accuracy. Following [29,30], we therefore employ average-to-point and point-to-average transformations to retain the design order of accuracy.

Consider, for example, a face normal to the $x$-direction. The reconstructed states $\overline{\mathbf{u}}_{i+1/2,j}^{L,R}$ represent averages over the face. For fourth-order accuracy, the corresponding face-midpoint values are recovered by

$$\mathbf{u}_{i+1/2,j}^{L,R} = \overline{\mathbf{u}}_{i+1/2,j}^{L,R} - \frac{1}{24}\left(\overline{\mathbf{u}}_{i+1/2,j+1}^{L,R} - 2\overline{\mathbf{u}}_{i+1/2,j}^{L,R} + \overline{\mathbf{u}}_{i+1/2,j-1}^{L,R}\right) + O(\Delta y^4). \tag{65}$$

The path-conservative numerical interface functions are then evaluated from these pointwise states using the one-dimensional procedure of Algorithm 1. Because the resulting interface functions are pointwise quantities, they are subsequently transformed back to face-averaged quantities. For a generic pointwise interface function $\mathcal{L}_{i+1/2,j}$, the fourth-order point-to-average transformation is

$$\bar{\mathcal{L}}_{i+1/2,j} = \mathcal{L}_{i+1/2,j} + \frac{1}{24}\left(\mathcal{L}_{i+1/2,j+1} - 2\mathcal{L}_{i+1/2,j} + \mathcal{L}_{i+1/2,j-1}\right) + O(\Delta y^4). \tag{66}$$

The same procedure applies to faces normal to the $y$-direction, with $x$ and $y$ interchanged.

A corresponding multidimensional correction is required for the cell-interior nonconservative contribution in Eqs. (32) and (45). In two dimensions, the cell-centered point value must be recovered from the cell-averaged value in both coordinate directions. For a uniform Cartesian grid with $\Delta x = \Delta y$, the fourth-order transformation is

$$\mathbf{u}(x_i, y_i) = \overline{\mathbf{u}}_{i,j} - \frac{1}{24}\left(\overline{\mathbf{u}}_{i+1,j} + \overline{\mathbf{u}}_{i-1,j} + \overline{\mathbf{u}}_{i,j+1} + \overline{\mathbf{u}}_{i,j-1} - 4\overline{\mathbf{u}}_{i,j}\right) + O(\Delta x^4 + \Delta x^2 \Delta y^2 + \Delta y^4), \tag{67}$$

For $\Delta x \neq \Delta y$, the corrections in the two coordinate directions are evaluated separately. Further details of dimension-by-dimension high-order finite-volume formulations based on these average-to-point and point-to-average transformations can be found in [29,30].

# 4. Numerical examples

In this section, numerical experiments are conducted to assess the performance of the proposed EGPC-based incompressible flow solver. Five solvers are considered and arranged to isolate the effects of the path-conservative treatment and numerical viscosity. The first two are the path-conservative schemes developed in Sect. 3.2: the Osher-type scheme of Sect. 3.2.1 (DOT) and the Lax–Friedrichs-type scheme of Sect. 3.2.2 (RsPC). The remaining three serve as non-path-conservative baselines. LFnC retains the scalar viscosity of RsPC but discretizes $\mathbf{h}\partial_x \mathbf{u}$ solely as a cell-interior contribution, omitting the interface contributions $\mathbf{D}^{\pm}_{i+1/2}$. RoenC employs the same treatment of the nonconservative product but replaces the scalar viscosity with a matrix viscosity, whereas Roe omits the nonconservative product entirely. The differences among the five solvers are summarized in Table 1.

One difference between the Roe-type baselines should be noted when interpreting the comparisons. RoenC constructs its viscosity matrix from the eigenstructure of the conservative part of the flux alone, corresponding to $\gamma = 1$, and therefore differs from Roe in both the numerical viscosity and the treatment of the nonconservative product. The cell-interior contribution in RoenC is evaluated using the same Richardson-extrapolated quadrature (32) as in RsPC, so the quadrature introduces no additional difference; in Roe, the nonconservative product is absent altogether, and hence no such quadrature arises. In contrast, RsPC and LFnC use the same flux, scalar viscosity, reconstruction, and cell-interior quadrature, differing only in the treatment of the interface contribution. Their comparison therefore directly isolates the effect of the path-conservative interface treatment.

The scalar viscosity $\Theta$ of the Lax–Friedrichs-type schemes can be evaluated either from the maximum wave speed at each interface, yielding the local Lax–Friedrichs (Rusanov) variant, or from the maximum wave speed over the entire computational domain, yielding the global Lax–Friedrichs variant. The one-dimensional computations employ the local variant. In two dimensions, the Roe-type baselines are omitted, and RsPC is evaluated using both variants, denoted RsPC-LLF and RsPC-GLF. Four discretizations are therefore compared: DOT, RsPC-LLF, RsPC-GLF, and LFnC, with the global viscosity used for LFnC. The comparison between RsPC-GLF and LFnC isolates the interface contribution, whereas that between RsPC-LLF and RsPC-GLF isolates the effect of the numerical viscosity.

The distinguishing nonconservative product is controlled directly by $\gamma$. Since $h = \delta(\gamma - 1)p$, it vanishes identically at $\gamma = 1$ and increases in magnitude with $|\gamma - 1|$. Varying $\gamma$ therefore provides a controlled means of varying the contribution of this term. Moreover, because all nonlinearities in the EGPC system are bilinear, the arithmetic mean constitutes an exact Roe average: $\mathbf{A}(\overline{\mathbf{u}})(\mathbf{u}^R - \mathbf{u}^L) = f(\mathbf{u}^R) - f(\mathbf{u}^L) + h(\overline{\mathbf{u}})(\mathbf{u}^R - \mathbf{u}^L)$, where $\overline{\mathbf{u}} = (\mathbf{u}^L + \mathbf{u}^R)/2$. A path-conservative Roe solver therefore coincides with the DOT scheme for the linear path considered here, and no separate implementation is required.

All computations employ the finite-volume formulation, applied dimension by dimension in two dimensions together with the average-to-point and point-to-average transformations (65) and (66) of Sect. 3.4. The interface states of the hyperbolic subsystem (6) are reconstructed from the cell-averaged values using third- or fifth-order WENO reconstruction [20], while the second derivatives in the pressure- and viscous-dissipation terms are approximated using the sixth-order CWENO method [24]. Because the finite-volume formulation evolves cell-averaged quantities, the two-dimensional initial conditions are prescribed as exact cell averages, and errors relative to analytical solutions are evaluated against their exact cell averages. Using point values instead would introduce the $O(\Delta x^2)$ discrepancy identified in Eq. (35).

Time integration is performed using the third-order TVD Runge–Kutta scheme [25], limiting the formal order of the fully discrete scheme to three. The CFL number is set to 0.1 except in the convergence study of Sect. 4.2, where it is reduced to 0.01 to minimize contamination of the spatial error by the temporal discretization. The switching measure in Eq. (8) is evaluated using the second-order norm, and the effect of the threshold $\epsilon$ is examined in Sect. 4.3.1.

Table 1: Five discretizations compared in Sect. 4.

| | numerical viscosity | $\mathbf{h}\partial_x\mathbf{u}$ | | path conservative |
| --- | --- | --- | --- | --- |
| | | inside the cell | at the interface | |
| DOT | $\lvert\mathbf{A}(\widetilde{\mathbf{u}})\rvert$ | carried by $\mathbf{A}$; Eqs. (32)–(34) | carried by $\mathbf{A}$; $\mathbf{H}^{\pm}$, Eq. (28) | yes |
| RsPC | $\Theta\mathbf{I}$ | $\mathrm{s}^{4\mathrm{th}}$, Eqs. (45)–(47) | $\pm\frac{1}{2}\mathbf{h}(\widetilde{\mathbf{u}})\Delta\mathbf{u}$ in $\mathcal{D}^{\pm}$, Eq. (44) | yes |
| LFnC | $\Theta\mathbf{I}$ | $\mathrm{s}^{4\mathrm{th}}$, as RsPC | omitted | no |
| RoenC | $\lvert\mathbf{A}\rvert$ built with $\gamma = 1$ | $\mathrm{s}^{4\mathrm{th}}$, as RsPC | omitted | no |
| Roe | $\lvert\mathbf{A}(\widetilde{\mathbf{u}})\rvert$ | omitted | omitted | no |

where, all use the same WENO reconstruction, TVD Runge–Kutta integration, and time-step rule, and differ in their numerical viscosity and treatment of the nonconservative product $\mathbf{h}\partial_x\mathbf{u}$. The Osher-type scheme discretizes the full quasilinear operator $\mathbf{A}\partial_x\mathbf{u}$, whereas the other four treat the conservative flux and nonconservative product separately. In one dimension, $\Theta$ denotes the local (Rusanov) wave-speed bound. In two dimensions, RsPC is used with both local and global bounds (RsPC-LLF and RsPC-GLF), LFnC with the global bound, and the two Roe-type baselines are omitted.

## 4.1. 1D Riemann problems for the hyperbolic subsystem

The first test assesses the shock-capturing performance of the proposed schemes for the hyperbolic subsystem (11) with $\delta = 1$, subject to the Riemann initial condition

$$\mathbf{u}(x, t = 0) = \begin{cases} \mathbf{u}^R & x \geq 0, \\ \mathbf{u}^L & x < 0. \end{cases} \tag{68}$$

Four sets of initial data are considered, corresponding to the four wave configurations admissible in the subcritical regime. The initial data are listed in Table 2, and the exact intermediate states in Table 3. The cases are labeled by their wave configurations; for example, SR denotes $S_3 \circ CD_2 \circ R_1$. Each case is computed for $\gamma = 0$, 1, 1.4, 2, and 7, varying the nonconservative product from $-p\partial_x u$ at $\gamma = 0$, through zero at $\gamma = 1$, to $6p\partial_x u$ at $\gamma = 7$. The computational domain is $x \in [-0.5, 0.5]$, with $N = 100$, $\rho_o = 1$, and $c_o = 25$, and the solutions are advanced to $t = 0.006$. The numerical results are compared with the exact GPC Riemann solution derived in Appendix A.

Figs. 2–6 compare the four wave configurations over the five values of $\gamma$. As $|\gamma - 1|$ increases, the nonconservative product becomes stronger and the differences between the path-conservative and non-path-conservative schemes become more pronounced. At $\gamma = 1$, the non-conservative product vanishes identically and the schemes differ only through their numerical viscosity: DOT, RoenC, and Roe give identical errors, as do RsPC and LFnC. Away from $\gamma = 1$, the schemes separate according to their treatment of the nonconservative product (Fig. 7), while the two path-conservative schemes remain in close agreement. For the most demanding case, $\gamma = 7$ (Fig. 6), DOT and RsPC accurately reproduce the intermediate states and wave locations. In contrast, LFnC, which differs from RsPC only by omission of the interface contribution $D_{i+1/2}^{\pm}$, underpredicts the intermediate pressure by approximately 8% and produces an overshoot across the contact discontinuity. This comparison demonstrates that a cell-interior discretization of the nonconservative product alone is insufficient to recover the appropriate discrete weak solution; the interface contribution is essential.

The mesh-refinement study in Fig. 8 further distinguishes these behaviors. The comparison is restricted to DOT, RsPC, and LFnC, with $N$ ranging from 100 to 3200. For the RR configuration, which contains no shock, all three schemes exhibit the expected convergence behavior and remain in close agreement. When a shock is present, however, the LFnC error stagnates under refinement, demonstrating convergence to an incorrect weak solution. For example, in the SS case at $\gamma = 1.4$, its observed convergence rate decreases from 0.85 to 0.11 as the mesh is refined, while at $\gamma = 7$ the error is essentially grid-independent. At $\gamma = 1$, RsPC and LFnC become mathematically identical because the nonconservative product vanishes, and their errors agree to every reported digit, providing a consistency check on the implementation.

A smaller but distinct residual error remains for the path-conservative schemes when the nonconservative product becomes strong. For the SS case at $\gamma = 7$, refinement yields $p^* = 150.428$ for DOT and $150.420$ for RsPC, compared with the exact linear-path value $152.200$. The two numerical limits therefore agree to within 0.006%, while they lie 1.16% (DOT) and 1.17% (RsPC) below the exact solution. The deviation from the exact linear-path solution, rather than the difference between the two schemes, increases with the strength of the nonconservative product, from 0.007% at $\gamma = 1.4$ (121.160 versus 121.168) to 1.16% at $\gamma = 7$. This residual discrepancy is consistent with the convergence error known to arise in formally path-consistent discretizations of nonconservative systems, for which the selected numerical weak limit can depend on the regularization induced by the numerical viscosity in addition to the prescribed path [31,32].

Table 2: Initial data for the one-dimensional Riemann problems of Sect. 4.1.

| Case | Structure | $\mathbf{u}^L$ | | | $\mathbf{u}^R$ | | |
| --- | --- | --- | --- | --- | --- | --- | --- |
| | | $p^L$ | $u^L$ | $\theta^L$ | $p^R$ | $u^R$ | $\theta^R$ |
| SS | $S_3 \circ CD_2 \circ S_1$ | 10 | 4 | 1.2 | 10 | -4 | 1 |
| SR | $S_3 \circ CD_2 \circ R_1$ | 10 | 3 | 1.2 | 200 | 3 | 1 |
| RS | $R_3 \circ CD_2 \circ S_1$ | 200 | -3 | 1.2 | 10 | -3 | 1 |
| RR | $R_3 \circ CD_2 \circ R_1$ | 10 | -4 | 1.2 | 10 | 4 | 1 |

where $\rho_o = 1$, $c_o = 25$, and $\delta = 1$. The wave configurations are listed from left to right in increasing $x$.

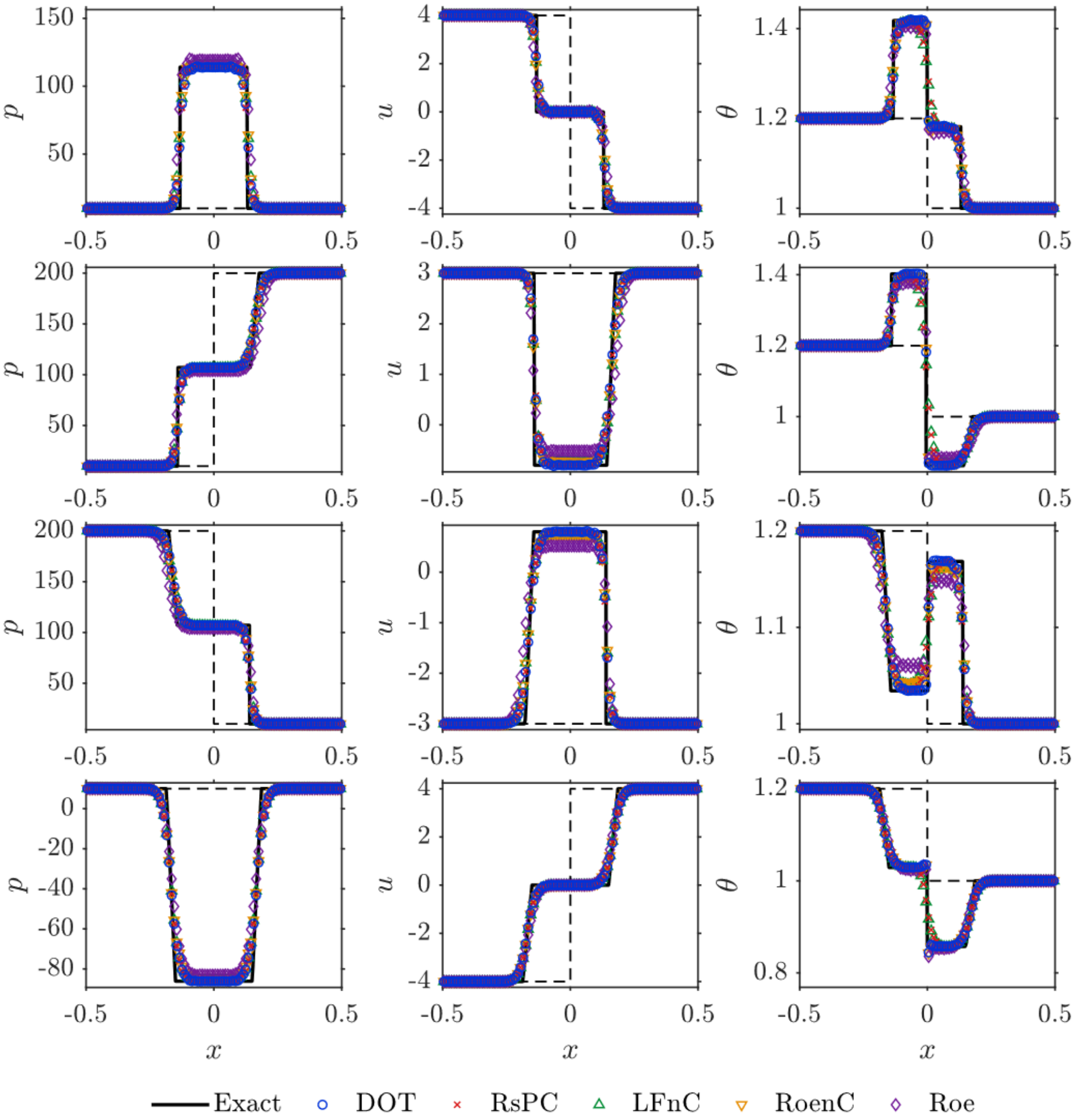

Figure 2. Riemann problems at $\gamma = 0$. Rows, from top to bottom, show SS, SR, RS, and RR; columns show pressure, velocity, and the passively advected scalar $\theta$. Results are shown at $t = 0.006$ using $N = 100$ cells, third-order WENO, and $c_o = 25$. The heavy solid lines denote the exact solution, dashed lines the initial data, and symbols the numerical solutions.

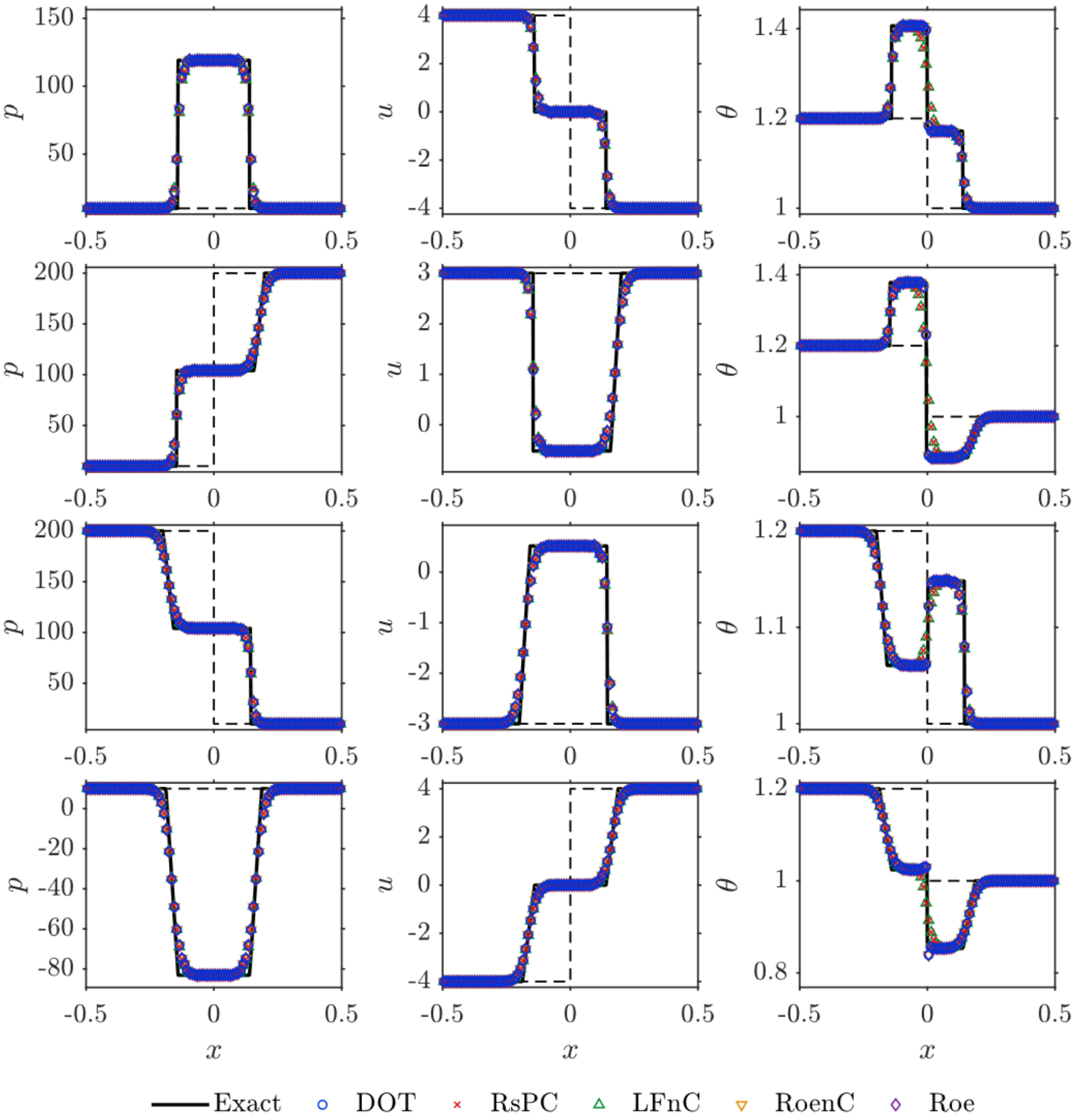

Figure 3. As in Fig. 2, but for $\gamma = 1$.

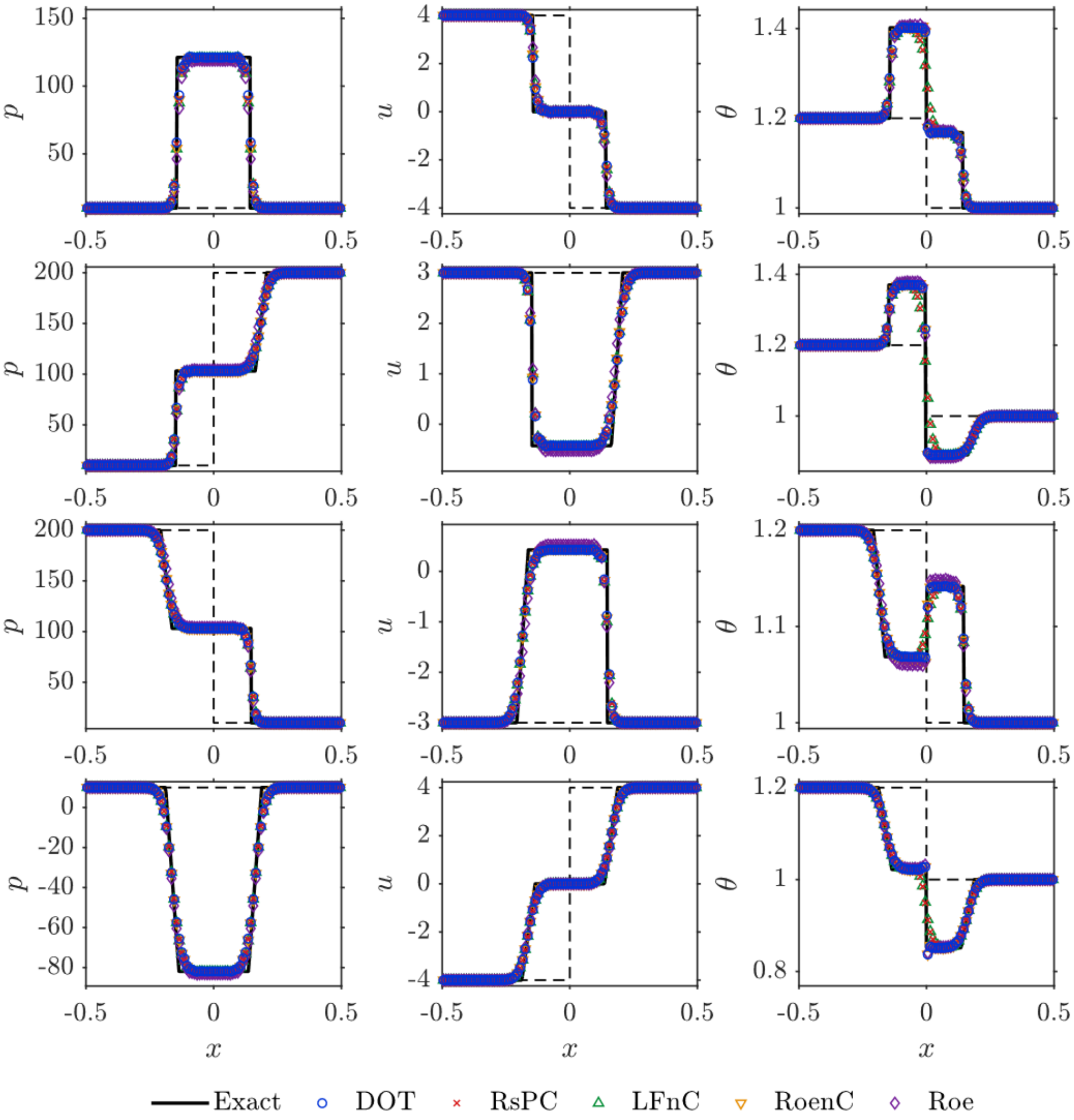

Figure 4. As in Fig. 2, but for $\gamma = 1.4$.

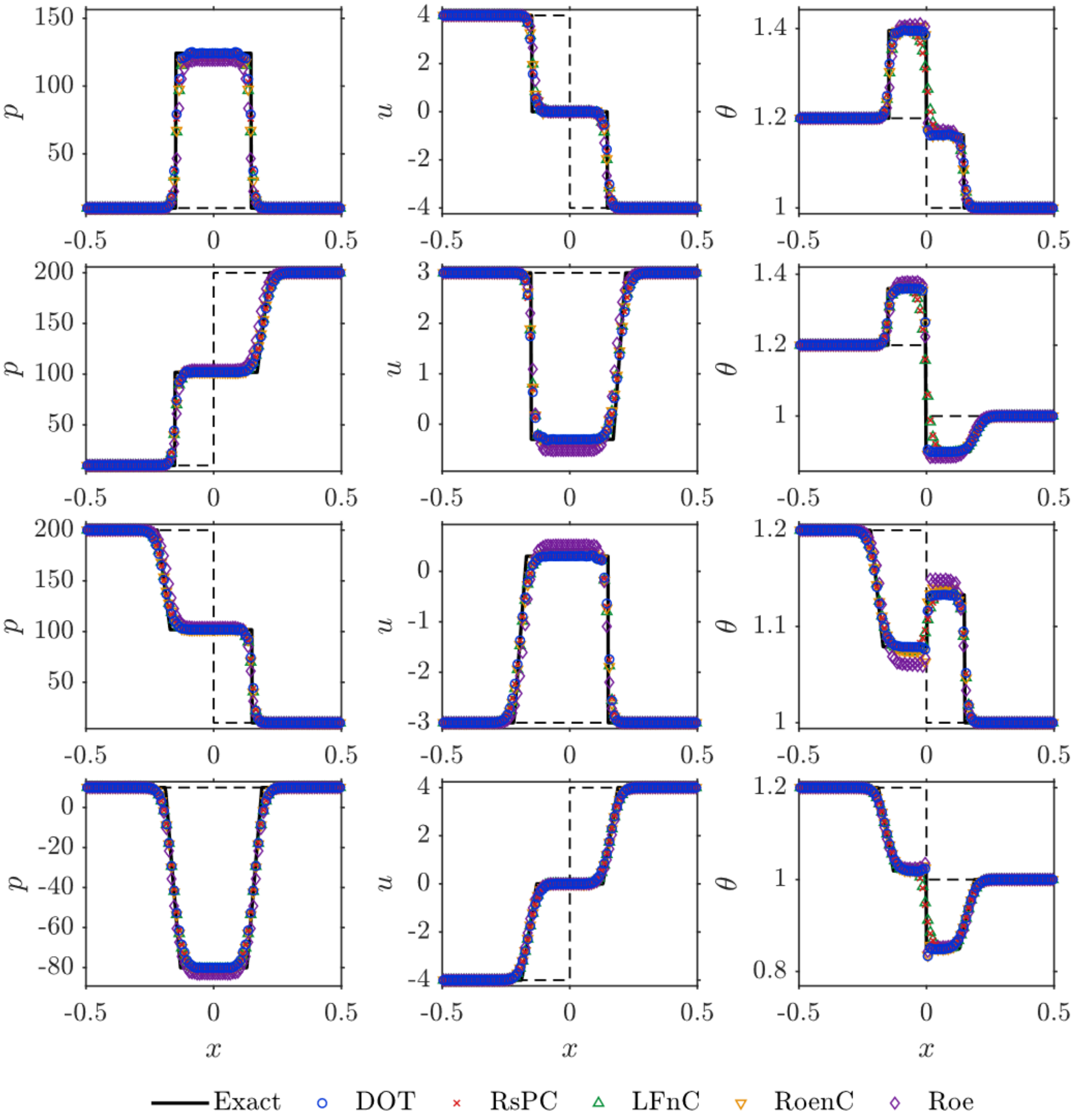

Figure 5. As in Fig. 2, but for $\gamma = 2$.

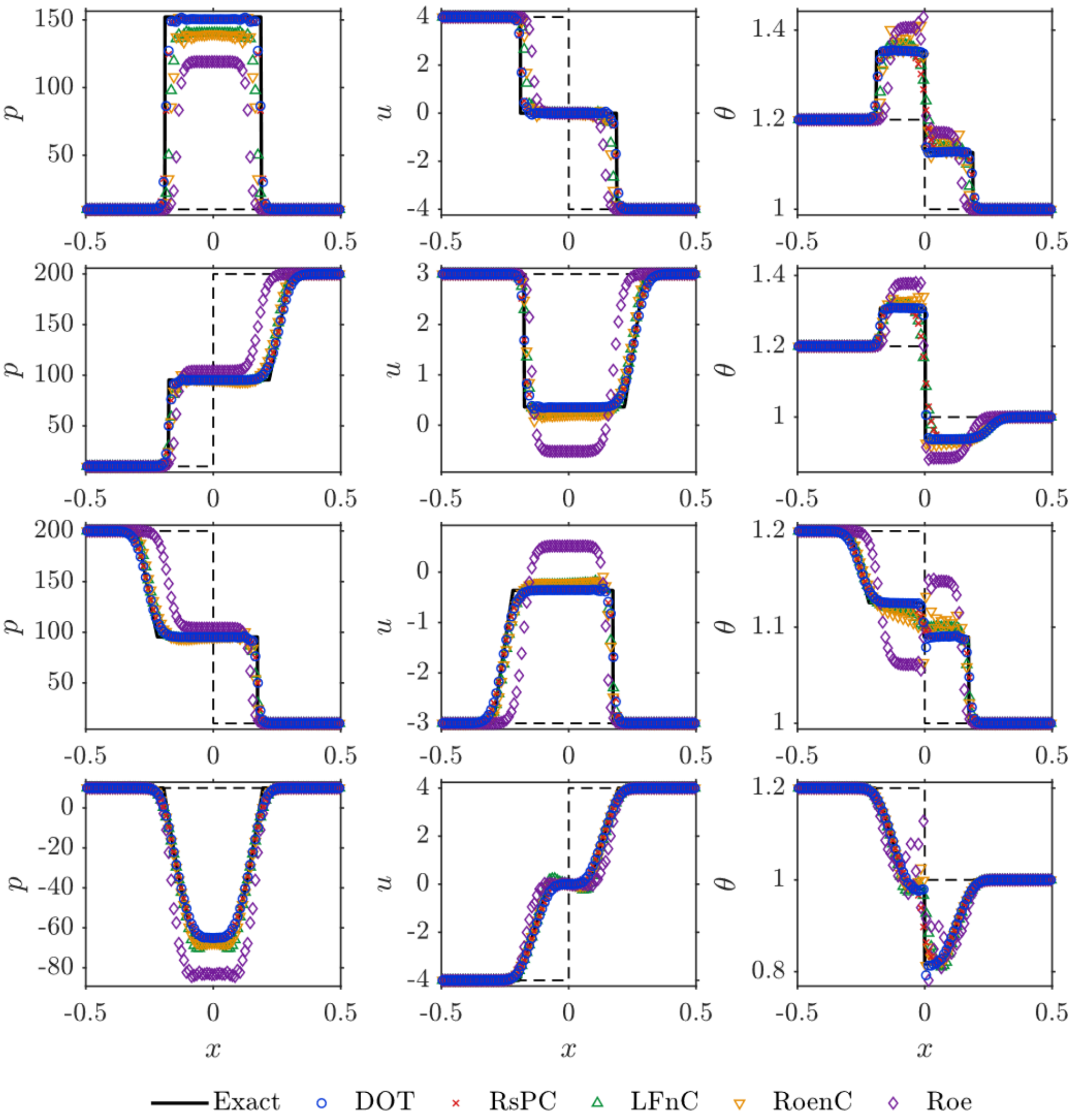

Figure 6. As in Fig. 2, but for $\gamma = 7$.

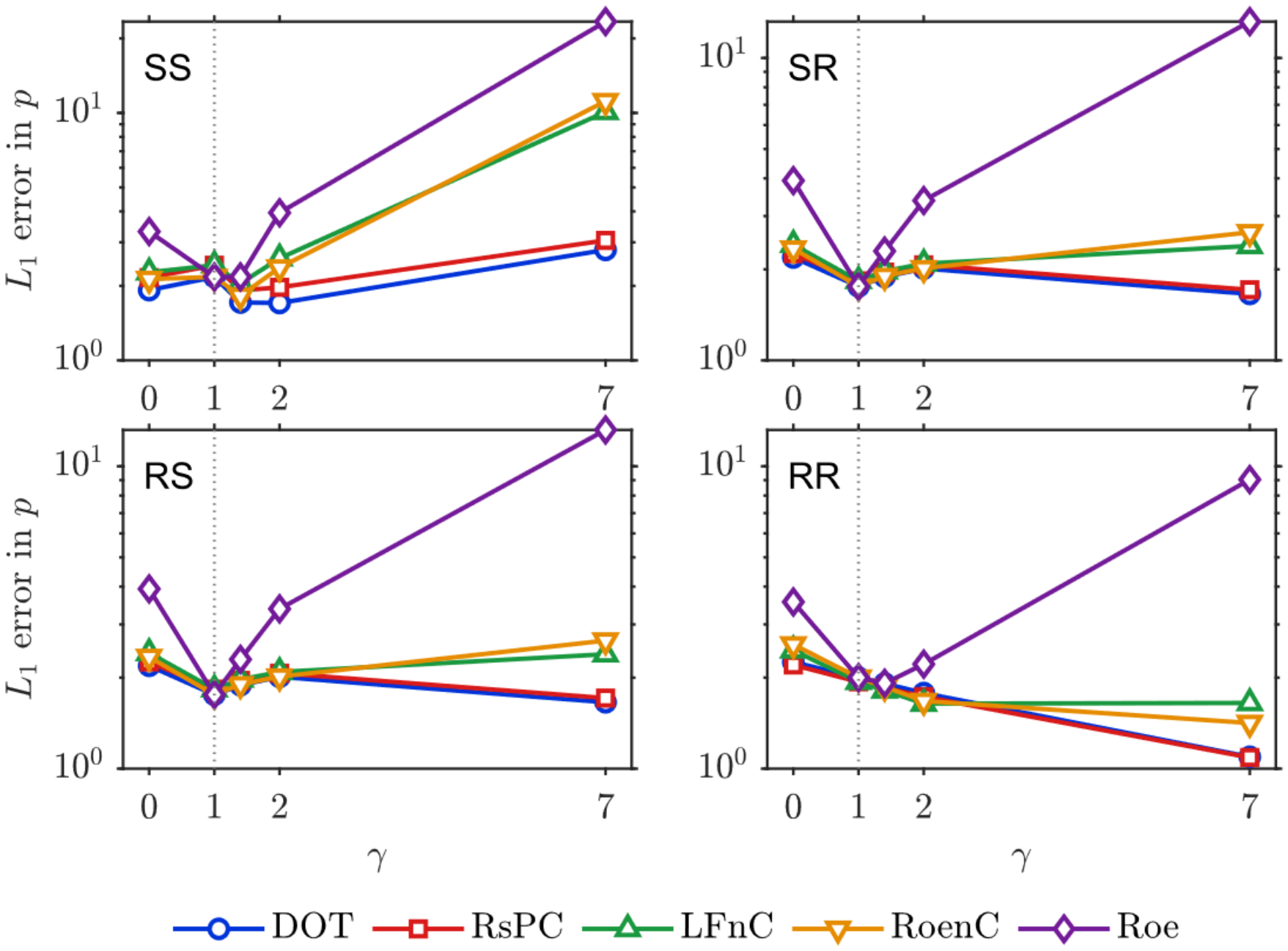

Figure 7. $L_1$ error in pressure at $t = 0.006$ on $N = 100$ cells against $\gamma$ for the four wave configurations. The nonconservative product $h = \delta(\gamma - 1)p$ vanishes at $\gamma = 1$ (dotted line), where the five solvers collapse onto two values distinguished only by their numerical viscosity.

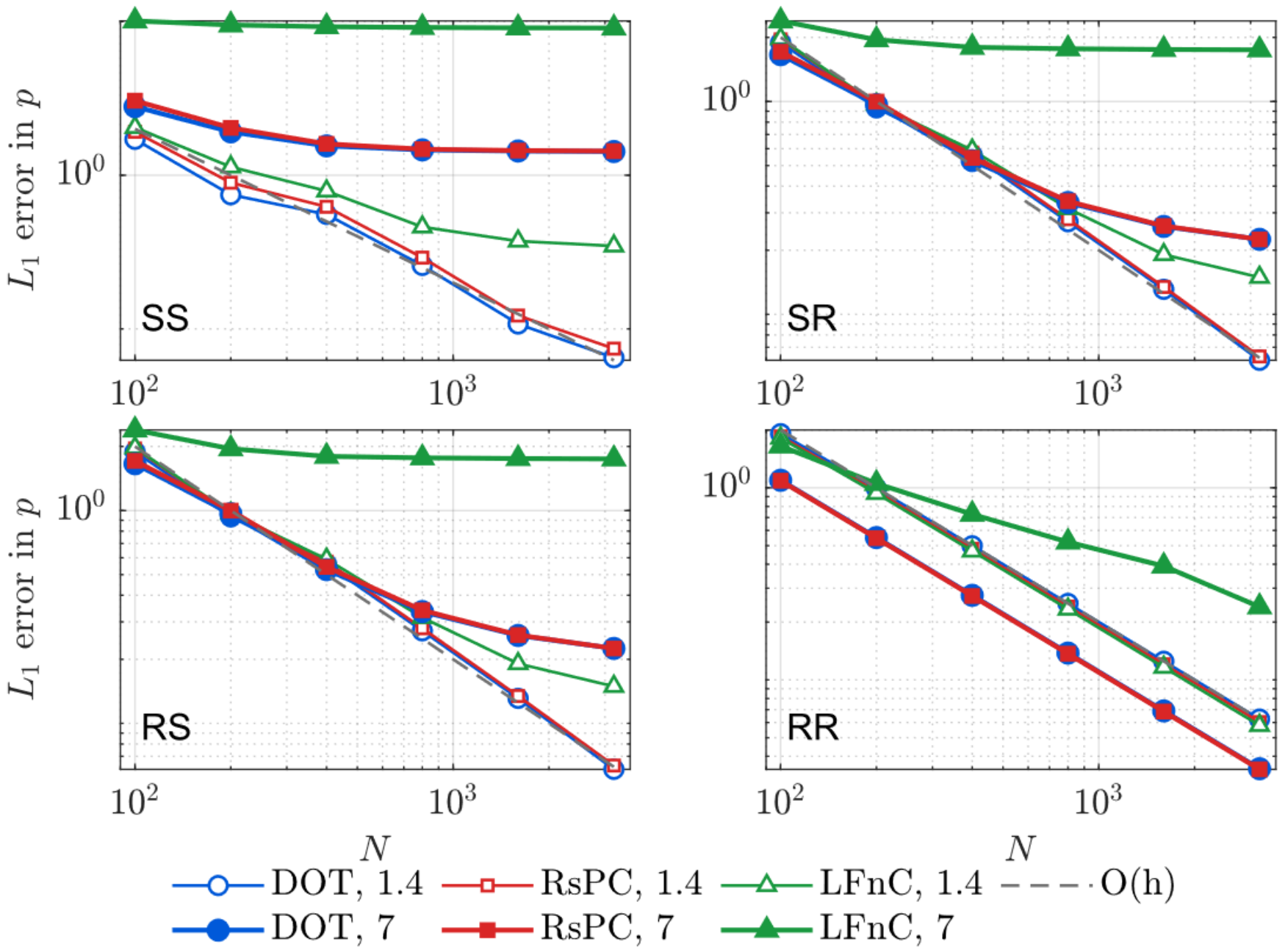

Figure 8: $L_1$ error in pressure relative to the exact GPC Riemann solution under mesh refinement for the four wave configurations. Thin lines with open symbols denote $\gamma = 1.4$, thick lines with filled symbols denote $\gamma = 7$, and the dashed line indicates the first-order reference slope. Legend numbers denote $\gamma$.

Table 3. Exact intermediate states of the GPC model for the Riemann problems of Table 2.

| Test | $\gamma$ | $p^*$ | $u^*$ | $\theta^{*L}$ | $\theta^{*R}$ |
|---|---|---|---|---|---|
| SS | 0 | 114.0800 | 0 | 1.4180 | 1.1817 |
| | 1 | 119.1138 | 0 | 1.4062 | 1.1718 |
| | 1.4 | 121.1685 | 0 | 1.4017 | 1.1681 |
| | 2 | 124.2937 | 0 | 1.3953 | 1.1628 |
| | 7 | 152.1998 | 0 | 1.3521 | 1.1268 |
| SR | 0 | 107.0791 | −0.7986 | 1.4021 | 0.8619 |
| | 1 | 104.0885 | −0.5181 | 1.3778 | 0.8837 |
| | 1.4 | 103.1148 | −0.4249 | 1.3699 | 0.8905 |
| | 2 | 101.8275 | −0.2998 | 1.3595 | 0.8991 |
| | 7 | 95.3868 | 0.3628 | 1.3077 | 0.9379 |
| RS | 0 | 107.0791 | 0.7986 | 1.0342 | 1.1684 |
| | 1 | 104.0885 | 0.5181 | 1.0605 | 1.1482 |
| | 1.4 | 103.1148 | 0.4249 | 1.0686 | 1.1416 |
| | 2 | 101.8275 | 0.2998 | 1.0790 | 1.1329 |
| | 7 | 95.3868 | −0.3628 | 1.1255 | 1.0898 |
| RR | 0 | −86.1066 | 0 | 1.0290 | 0.8575 |
| | 1 | −83.1138 | 0 | 1.0240 | 0.8534 |
| | 1.4 | −81.9163 | 0 | 1.0219 | 0.8516 |
| | 2 | −80.1197 | 0 | 1.0186 | 0.8489 |
| | 7 | −65.1571 | 0 | 0.9804 | 0.8170 |

where the pressure and velocity are continuous across the contact, whereas the advected scalar is discontinuous, with $\theta^{*L}$ and $\theta^{*R}$ denoting the values immediately to its left and right, respectively. Both differ from the initial values $\theta^{L,R}$ because the scalar is transported in conservative form and is therefore compressed by the acoustic waves.

## 4.2. 1D convergence test

The second test verifies the designed order of accuracy for smooth solutions. The one-dimensional system (11) is solved on the periodic domain $x \in [0, 1]$ with $\delta = 1$, $\gamma = 0$, 1, 1.4, 2, and 7, $\rho_o = 1$, and $\mathrm{Ma} = 0.5$, corresponding to $c_o = 2$. The viscous and pressure-dissipation terms are omitted to isolate the hyperbolic discretization. Smooth periodic initial data are prescribed as cell averages, and the solution is advanced to $t = 0.1$, before loss of smoothness. The grid is refined from $N = 10$ to $640$ with $\mathrm{CFL} = 0.01$, and errors are evaluated against a fifth-order reference solution computed on $N = 10240$ cells.

Tables 4 and 5 report the errors and observed convergence rates. For DOT and RsPC, the fifth-order discretization attains its design order for every value of $\gamma$, demonstrating that the path-conservative treatment does not degrade accuracy for smooth solutions. For DOT and RsPC, the third-order runs exhibit a different pre-asymptotic behavior, with the measured rate increasing from approximately two on the coarsest grids to 3.49–3.74 on the finest grids reported in the table. This behavior originates from the nonlinear WENO reconstruction rather than from the path-conservative treatment. At $\gamma = 1$, the nonconservative product vanishes identically, yet the same sequence of rates is observed. Extending this case to finer meshes shows the rate turning toward its formal third-order value: for DOT, the observed rates are 3.88, 3.85, and 3.38 at $N = 1280, 2560$, and $5120$, respectively, while RsPC gives 3.83, 3.82, and 3.46. The same behavior is reproduced for linear advection using the identical reconstruction and numerical flux, whereas the corresponding optimal-weight reconstruction yields a rate of approximately 3.00 throughout. The rates above three are therefore a pre-asymptotic feature of the nonlinear WENO reconstruction and do not alter the formal third-order accuracy of the scheme. The results of both tests are summarized in Appendix C.

On the finest grid reported in Table 5, $N = 640$, the fifth-order $L_1$ velocity errors range from $8.46 \times 10^{-11}$ to $2.12 \times 10^{-9}$. LFnC exhibits a moderate loss of accuracy as $|\gamma - 1|$ increases, consistent with its cell-interior-only treatment of the nonconservative product.

The cell-average-to-point transformation (35) is essential for retaining high-order accuracy. Repeating the $\gamma = 1.4$ computation without this transformation reduces the asymptotic convergence rate of the fifth-order scheme to approximately two. This confirms the $O(\Delta x^2)$ error introduced when a cell-averaged value is used directly in the cell-interior contribution (Table 9).

The multidimensional formulation of Sect. 3.4 is verified separately on the periodic unit square using smooth data varying in both coordinate directions, so that the transverse average-to-point and point-to-average transformations are exercised. With $\delta = 1$, $\gamma = 1.4$, $\mathrm{Ma} = 0.5$, and fifth-order WENO reconstruction, the observed rates based on $40^2$, $80^2$, and $160^2$ cells range from 4.74 to 4.87 for DOT, RsPC-LLF, RsPC-GLF, and LFnC. The transverse transformations in Eqs. (65) and (66) are fourth-order accurate. For data uniform in the transverse direction, these corrections vanish and the fifth-order accuracy of the underlying one-dimensional discretization is recovered (Table 10).

Finally, the point-to-average transformation must be applied to the complete interface and cell-interior operator. This is verified using a divergence-free velocity field for which the exact pressure tendency vanishes despite nonzero nonconservative contributions. Applying Eq. (66) to the complete directional operator yields the designed high-order convergence for all four schemes, whereas omitting the cell-interior contribution from the transformation reduces the asymptotic rate to approximately second order. This confirms that the transverse correction must be applied consistently to the complete operator rather than to the interface contribution alone (Table 11).

Table 4: Order of accuracy for the smooth periodic problem using third-order reconstruction.

| | | DOT | | RsPC | | LFnC | |
|---|---|---|---|---|---|---|---|
| $\gamma$ | $N$ | $L_1$ error | order | $L_1$ error | order | $L_1$ error | order |
| 0 | 20 | 1.19E−02 | 1.71 | 1.37E−02 | 1.59 | 1.31E−02 | 1.63 |
| | 40 | 3.01E−03 | 1.98 | 3.27E−03 | 2.07 | 3.28E−03 | 2.00 |
| | 80 | 7.63E−04 | 1.98 | 8.13E−04 | 2.01 | 8.15E−04 | 2.01 |
| | 160 | 1.03E−04 | 2.89 | 1.12E−04 | 2.86 | 1.15E−04 | 2.83 |
| | 320 | 8.94E−06 | 3.52 | 9.85E−06 | 3.51 | 1.14E−05 | 3.34 |
| | 640 | 6.74E−07 | 3.73 | 7.43E−07 | 3.73 | 1.09E−06 | 3.38 |
| 1 | 20 | 1.23E−02 | 1.70 | 1.45E−02 | 1.57 | 1.45E−02 | 1.57 |
| | 40 | 3.05E−03 | 2.02 | 3.36E−03 | 2.11 | 3.36E−03 | 2.11 |
| | 80 | 7.60E−04 | 2.00 | 8.10E−04 | 2.05 | 8.10E−04 | 2.05 |
| | 160 | 1.05E−04 | 2.86 | 1.14E−04 | 2.83 | 1.14E−04 | 2.83 |
| | 320 | 9.29E−06 | 3.49 | 1.02E−05 | 3.48 | 1.02E−05 | 3.48 |
| | 640 | 6.96E−07 | 3.74 | 7.63E−07 | 3.74 | 7.63E−07 | 3.74 |
| 1.4 | 20 | 1.26E−02 | 1.70 | 1.48E−02 | 1.57 | 1.50E−02 | 1.56 |
| | 40 | 3.11E−03 | 2.02 | 3.43E−03 | 2.11 | 3.46E−03 | 2.11 |
| | 80 | 7.55E−04 | 2.04 | 8.08E−04 | 2.09 | 8.07E−04 | 2.10 |
| | 160 | 1.06E−04 | 2.84 | 1.14E−04 | 2.82 | 1.14E−04 | 2.82 |
| | 320 | 9.44E−06 | 3.48 | 1.03E−05 | 3.48 | 1.04E−05 | 3.46 |
| | 640 | 7.07E−07 | 3.74 | 7.73E−07 | 3.73 | 9.05E−07 | 3.52 |
| 2 | 20 | 1.29E−02 | 1.68 | 1.52E−02 | 1.56 | 1.56E−02 | 1.54 |
| | 40 | 3.15E−03 | 2.04 | 3.49E−03 | 2.12 | 3.54E−03 | 2.14 |
| | 80 | 7.52E−04 | 2.07 | 7.98E−04 | 2.13 | 8.10E−04 | 2.13 |
| | 160 | 1.07E−04 | 2.81 | 1.15E−04 | 2.80 | 1.16E−04 | 2.81 |
| | 320 | 9.67E−06 | 3.47 | 1.04E−05 | 3.46 | 1.14E−05 | 3.34 |
| | 640 | 7.28E−07 | 3.73 | 7.93E−07 | 3.72 | 1.27E−06 | 3.18 |
| 7 | 20 | 1.54E−02 | 1.49 | 1.78E−02 | 1.43 | 1.89E−02 | 1.40 |
| | 40 | 3.78E−03 | 2.03 | 4.24E−03 | 2.07 | 4.81E−03 | 1.97 |
| | 80 | 7.84E−04 | 2.27 | 8.38E−04 | 2.34 | 9.72E−04 | 2.31 |
| | 160 | 1.23E−04 | 2.67 | 1.27E−04 | 2.73 | 1.82E−04 | 2.42 |
| | 320 | 1.35E−05 | 3.19 | 1.40E−05 | 3.18 | 3.17E−05 | 2.52 |
| | 640 | 1.17E−06 | 3.53 | 1.25E−06 | 3.49 | 4.84E−06 | 2.71 |

where the $L_1$ error in velocity and the observed order are evaluated at $t = 0.1$ with $\mathrm{Ma} = 0.5$, $\mathrm{CFL} = 0.01$, and no viscous terms. The reference solution is computed using the fifth-order DOT scheme on $N = 10240$ cells.

Table 5: Order of accuracy for the smooth periodic problem using fifth-order reconstruction.

| | | DOT | | RsPC | | LFnC | |
|---|---|---|---|---|---|---|---|
| $\gamma$ | $N$ | $L_1$ error | order | $L_1$ error | order | $L_1$ error | order |
| 0 | 20 | 1.47E−03 | 3.60 | 1.56E−03 | 3.68 | 1.52E−03 | 3.68 |
| | 40 | 8.32E−05 | 4.15 | 8.80E−05 | 4.14 | 8.39E−05 | 4.18 |
| | 80 | 3.23E−06 | 4.69 | 3.37E−06 | 4.71 | 3.22E−06 | 4.70 |
| | 160 | 1.05E−07 | 4.94 | 1.10E−07 | 4.93 | 1.09E−07 | 4.88 |
| | 320 | 3.11E−09 | 5.08 | 3.26E−09 | 5.08 | 3.81E−09 | 4.84 |
| | 640 | 8.46E−11 | 5.20 | 9.00E−11 | 5.18 | 1.47E−10 | 4.69 |
| 1 | 20 | 1.54E−03 | 3.60 | 1.65E−03 | 3.66 | 1.65E−03 | 3.66 |
| | 40 | 9.52E−05 | 4.02 | 1.02E−04 | 4.02 | 1.02E−04 | 4.02 |
| | 80 | 3.78E−06 | 4.65 | 3.97E−06 | 4.68 | 3.97E−06 | 4.68 |
| | 160 | 1.23E−07 | 4.95 | 1.28E−07 | 4.95 | 1.28E−07 | 4.95 |
| | 320 | 3.64E−09 | 5.07 | 3.80E−09 | 5.08 | 3.80E−09 | 5.08 |
| | 640 | 1.00E−10 | 5.18 | 1.05E−10 | 5.17 | 1.05E−10 | 5.17 |
| 1.4 | 20 | 1.58E−03 | 3.59 | 1.71E−03 | 3.63 | 1.73E−03 | 3.63 |
| | 40 | 1.00E−04 | 3.97 | 1.07E−04 | 4.00 | 1.09E−04 | 3.99 |
| | 80 | 4.00E−06 | 4.65 | 4.23E−06 | 4.66 | 4.35E−06 | 4.65 |
| | 160 | 1.32E−07 | 4.92 | 1.38E−07 | 4.93 | 1.46E−07 | 4.90 |
| | 320 | 3.93E−09 | 5.07 | 4.11E−09 | 5.07 | 4.59E−09 | 4.99 |
| | 640 | 1.09E−10 | 5.17 | 1.14E−10 | 5.17 | 1.41E−10 | 5.02 |
| 2 | 20 | 1.65E−03 | 3.56 | 1.79E−03 | 3.60 | 1.82E−03 | 3.59 |
| | 40 | 1.07E−04 | 3.94 | 1.14E−04 | 3.97 | 1.18E−04 | 3.95 |
| | 80 | 4.63E−06 | 4.54 | 4.87E−06 | 4.54 | 5.22E−06 | 4.50 |
| | 160 | 1.51E−07 | 4.93 | 1.59E−07 | 4.94 | 1.83E−07 | 4.83 |
| | 320 | 4.52E−09 | 5.07 | 4.73E−09 | 5.07 | 6.13E−09 | 4.90 |
| | 640 | 1.26E−10 | 5.16 | 1.32E−10 | 5.16 | 2.12E−10 | 4.85 |
| 7 | 20 | 2.66E−03 | 2.95 | 2.91E−03 | 3.00 | 3.15E−03 | 2.96 |
| | 40 | 2.68E−04 | 3.31 | 2.73E−04 | 3.41 | 3.05E−04 | 3.37 |
| | 80 | 2.36E−05 | 3.51 | 2.38E−05 | 3.52 | 2.71E−05 | 3.49 |
| | 160 | 1.32E−06 | 4.16 | 1.33E−06 | 4.16 | 1.49E−06 | 4.19 |
| | 320 | 4.47E−08 | 4.88 | 4.50E−08 | 4.89 | 5.75E−08 | 4.69 |
| | 640 | 1.33E−09 | 5.07 | 1.34E−09 | 5.07 | 2.12E−09 | 4.76 |

where the $L_1$ error in velocity and the observed order are evaluated at $t = 0.1$ with $\mathrm{Ma} = 0.5$, $\mathrm{CFL} = 0.01$, and no viscous terms. The reference solution is computed using the fifth-order DOT scheme on $N = 10240$ cells.

## 4.3. 2D lid-driven cavity flows

The third example considers a steady two-dimensional flow to verify that transitioning from the GPC to the AC model recovers the incompressible steady state. The two-dimensional counterpart of Eq. (6) is solved,

$$
\begin{cases}
\dfrac{\partial p}{\partial t} + \dfrac{\partial (\delta p u + \rho_o c_o^2 u)}{\partial x} + \dfrac{\partial (\delta p v + \rho_o c_o^2 v)}{\partial y} + \delta(\gamma - 1) p \left( \dfrac{\partial u}{\partial x} + \dfrac{\partial v}{\partial y} \right) = \delta \nu_p \Delta p, \\
\dfrac{\partial u}{\partial t} + \dfrac{\partial (uu + p/\rho_o)}{\partial x} + \dfrac{\partial (vu)}{\partial y} = \nu \Delta u, \\
\dfrac{\partial v}{\partial t} + \dfrac{\partial (vu)}{\partial x} + \dfrac{\partial (vv + p/\rho_o)}{\partial y} = \nu \Delta v,
\end{cases}
\tag{69}
$$

on the unit square with $\rho_o = 1$, $\nu_p = \nu = 1/\mathrm{Re}$, $\lambda_p = 0$, and $\mathrm{Re} = 1000$, using a $129 \times 129$ mesh. The lid at $y = 1$ moves with unit horizontal velocity, the remaining walls are no-slip, and homogeneous Neumann conditions are imposed on the pressure. The convective terms are discretized using fifth-order reconstruction within the dimension-by-dimension finite-volume formulation of Sect. 3.4, and the Laplacian terms using the sixth-order CWENO method.

Three pseudo-Mach numbers, $\mathrm{Ma} = 0.1$, 0.3, and 0.9, are considered. The GPC runs retain $\delta = 1$ with $\gamma = 1.4$, the AC runs use $\delta = 0$, and the GPC $\rightarrow$ AC runs switch from $\delta = 1$ to $\delta = 0$ at $t = 120$, when the flow is quasi-steady. All four solvers are tested in each configuration up to $t = 500$, except for the switched runs at $\mathrm{Ma} = 0.9$, which are continued to $t = 600$ because their errors are still decreasing. The switch is imposed at a fixed time rather than by the criterion (8), so these computations isolate the consequence of switching to the AC limit; the criterion itself is examined separately in Sect. 4.3.1.

Fig. 10 shows the relative $L_2$ velocity error with respect to the steady state of the corresponding pure-AC computation obtained using the same numerical flux and mesh. The error therefore measures the distance from the discrete AC steady state, rather than from the continuous incompressible solution. During the initial transient, all solutions exhibit similar decay. The GPC solutions subsequently approach finite plateaus, whereas the pure-AC solutions continue to converge. For DOT, the plateau increases from $8.65 \times 10^{-4}$ at $\mathrm{Ma} = 0.1$ to $5.78 \times 10^{-2}$ at $\mathrm{Ma} = 0.9$, with an observed scaling of approximately $\mathrm{Ma}^{1.91}$, consistent with the expected $O(\mathrm{Ma}^2)$ departure from incompressibility. The plateau also depends on the numerical dissipation: the four solvers differ most at $\mathrm{Ma} = 0.1$, where the model error itself is smallest, while their differences decrease relative to the plateau at larger $\mathrm{Ma}$. Thus, increasing $c_o$ reduces the GPC steady-state error but does not eliminate it and simultaneously decreases the allowable explicit time step.

The GPC $\rightarrow$ AC computations remove this steady-state discrepancy. They coincide with the corresponding GPC solutions before the switch and leave the plateau immediately after $\delta$ is set to zero, thereafter converging toward the corresponding pure-AC steady states. Across all pseudo-Mach numbers and solvers, the errors reach plateaus between $6.2 \times 10^{-14}$ and $3.5 \times 10^{-11}$ before the end of the computations, seven to twelve orders of magnitude below the corresponding GPC plateaus. The convergence rate decreases as $c_o$ decreases, but every computation reaches a stationary discrete state. Once $\delta = 0$, the nonconservative product vanishes; in particular, RsPC-GLF and LFnC then become identical because they differ only in its treatment. These results demonstrate that switching to the AC limit in the quasi-steady regime recovers the corresponding discrete AC steady state for all numerical fluxes considered, while retaining explicit GPC time integration during the transient.

Fig. 9 further compares the centerline velocities with the benchmark of Ghia et al. [33]. All computations agree closely with the benchmark, including the GPC solution with its finite error plateau. The centerline profiles alone are therefore insufficiently sensitive to reveal the small steady-state discrepancy quantified in Fig. 10.

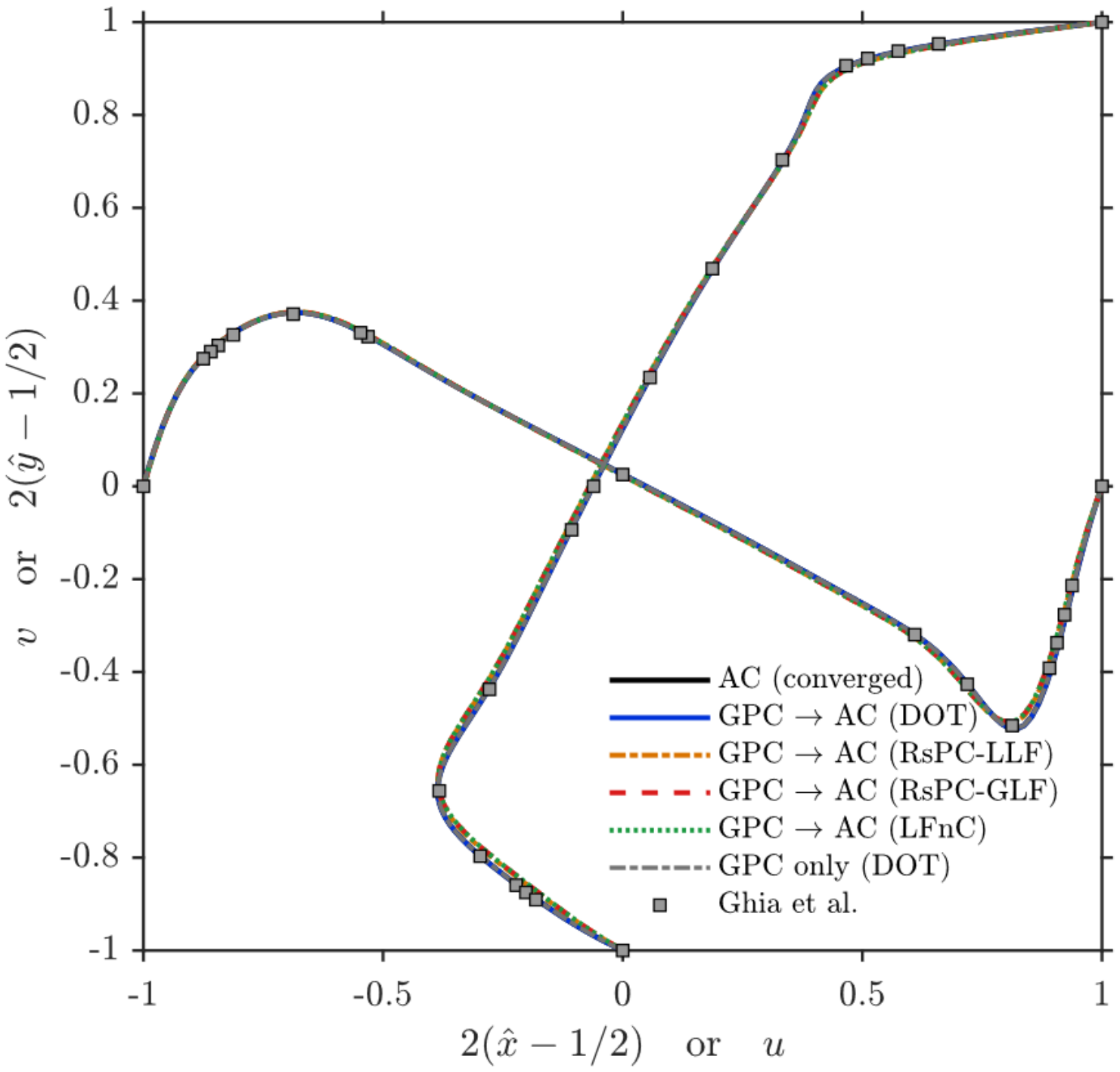

Figure 9. Lid-driven cavity at $\mathrm{Re} = 1000$ and $\mathrm{Ma} = 0.1$ on a $129 \times 129$ mesh. The horizontal velocity $u$ along the vertical centerline is read on the vertical axis, and the vertical velocity $v$ along the horizontal centerline on the horizontal axis. Squares denote the benchmark data of Ghia et al. [33], the black line the converged pure-AC DOT solution, colored lines the GPC→AC solutions for the four solvers using the line styles of Fig. 10, and the gray dash-dotted line the DOT solution with $\delta = 1$ throughout. The six curves are indistinguishable at this scale.

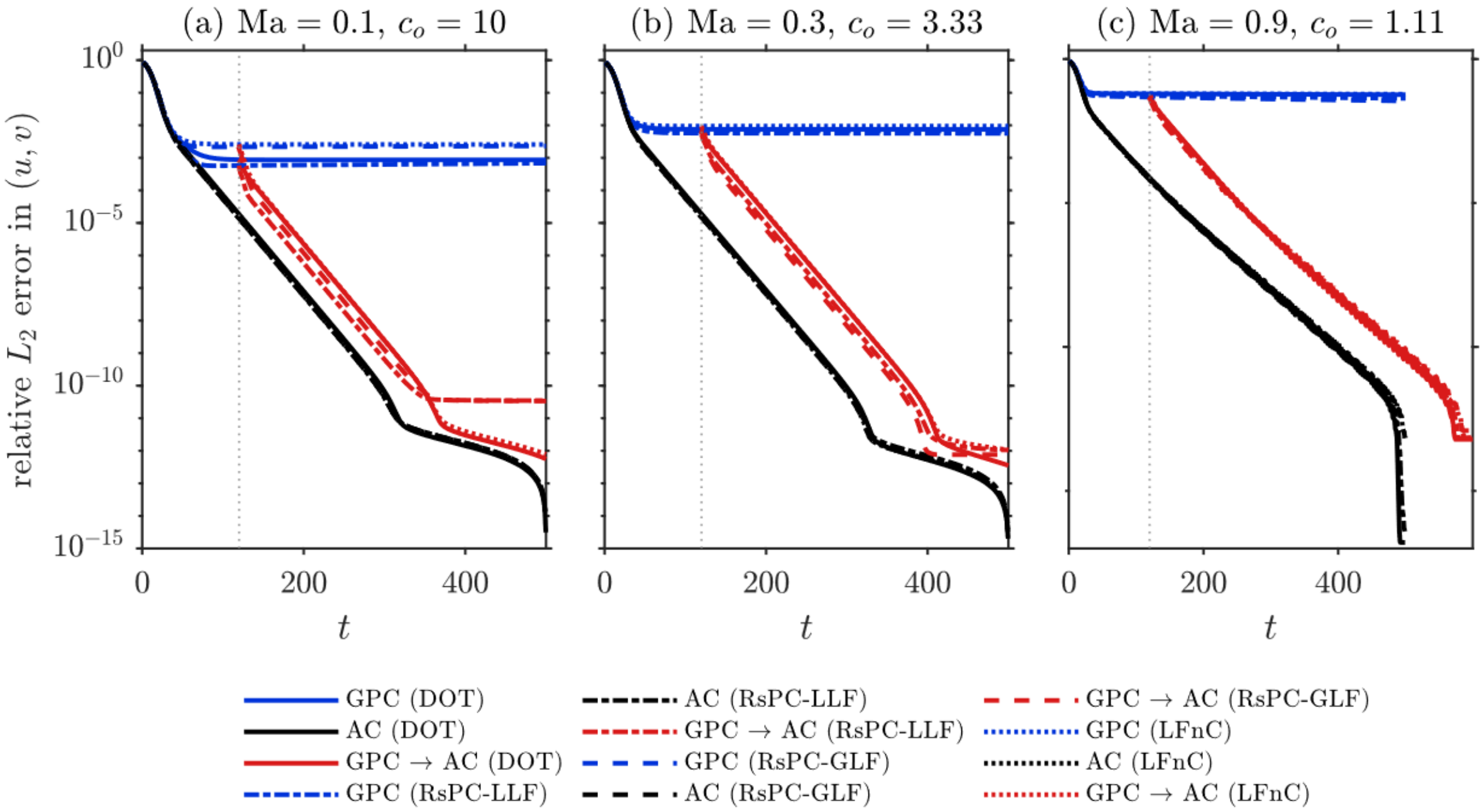

Figure 10. Lid-driven cavity at $\mathrm{Re} = 1000$ on a $129 \times 129$ mesh: relative $L_2$ error of the velocity field with respect to the steady pure-AC solution obtained using the same numerical flux for (a) $\mathrm{Ma} = 0.1$, (b) $\mathrm{Ma} = 0.3$, and (c) $\mathrm{Ma} = 0.9$. Colors distinguish the models (blue, GPC; black, AC; red, GPC→AC), and line styles distinguish the solvers (solid, DOT; dash-dotted, RsPC-LLF; dashed, RsPC-GLF; dotted, LFnC). Each curve is evaluated relative to the pure-AC solution of the corresponding solver. The GPC solutions approach finite plateaus that increase with $Ma$, whereas the AC solutions continue to decay. The GPC→AC solutions leave the plateaus after switching to $\delta = 0$ at $t = 120$ (vertical line) and converge to the corresponding discrete AC steady states. At $\delta = 0$, RsPC-GLF and LFnC are identical, and their AC curves therefore coincide.

### *4.3.1. Behavior of the switching criterion*

The preceding computations switch to $\delta = 0$ at a prescribed time. We now examine whether the criterion (8) provides a consistent basis for identifying this transition. For the GPC runs of Sect. 4.3, the measure $m$ is evaluated by dividing the stored moving average of the normalized pressure increments by the time step associated with each sampled snapshot [12]. Table 6 shows that $m$ decreases substantially during the transient but does not approach zero. Instead, it reaches a finite floor $m_\infty$, ranging from $3.9 \times 10^{-7}$ to $7.2 \times 10^{-4}$ across the twelve computations. This behavior is consistent with Fig. 10: the GPC model itself retains a finite discrepancy from the discrete incompressible steady state, causing the pressure-based measure to saturate rather than vanish.

This finite floor limits the use of the absolute threshold $\epsilon$ in Eq. (8). A threshold below $m_\infty$ is never reached, while $m_\infty$ varies substantially with both pseudo-Mach number and numerical solver. For example, the mean floor increases by a factor of 22 from $\mathrm{Ma} = 0.1$ to 0.9, and at $\mathrm{Ma} = 0.1$ the four solvers span nearly two orders of magnitude. Consequently, a single absolute value of $\epsilon$ cannot provide a robust switching criterion over the range of parameters and discretizations considered here.

The results instead suggest that the transition should be associated with saturation of $m$ rather than with its absolute magnitude. As a retrospective diagnostic, we define $t_{sat}$ as the first sampled time at which $m$ falls within a factor of two of its eventual minimum. This gives $t_{sat} = 48.2 \sim 108.9$ across the twelve runs, confirming that the prescribed switching time $t = 120$ used in Sect. 4.3 occurs after $m$ has approached its lowest observed level in every case. This diagnostic is not itself a causal switching rule because it requires knowledge of the subsequent evolution. Developing a robust online criterion based, for example, on the sustained rate of decrease of $m$ over a finite time window is left for future work.

Table 6: Behavior of the switching measure $m(t)$ of Eq. (8) for the lid-driven cavity.

| Solver | Ma | $\overline{m}(t = 20)$ | $\overline{m}_\infty$ | $t_{sat}$ | fires at | | | $\rho_o c_o^2 \overline{m}_\infty$ |
| --- | --- | --- | --- | --- | --- | --- | --- | --- |
| | | | | | $\epsilon = 10^{-4}$ | $10^{-6}$ | $10^{-10}$ | |
| DOT | 0.1 | 5.78E−04 | 3.95E−07 | 67 | 32.2 | 64.5 | – | 3.95E−05 |
| RsPC-LLF | 0.1 | 1.45E−03 | 2.81E−05 | 48.2 | 43.3 | – | – | 2.81E−03 |
| RsPC-GLF | 0.1 | 1.48E−03 | 3.17E−05 | 48.4 | 43.4 | – | – | 3.17E−03 |
| LFnC | 0.1 | 1.48E−03 | 5.39E−06 | 63.3 | 43.4 | – | – | 5.39E−04 |
| DOT | 0.3 | 3.67E−03 | 6.70E−06 | 93.7 | 65.4 | – | – | 7.44E−05 |
| RsPC-LLF | 0.3 | 4.82E−03 | 9.76E−05 | 65.2 | 92.9 | – | – | 1.08E−03 |
| RsPC-GLF | 0.3 | 5.01E−03 | 1.27E−04 | 62.7 | – | – | – | 1.41E−03 |
| LFnC | 0.3 | 4.99E−03 | 1.59E−05 | 92.3 | 73.8 | – | – | 1.77E−04 |
| DOT | 0.9 | 1.14E−02 | 1.47E−04 | 96.7 | – | – | – | 1.81E−04 |
| RsPC-LLF | 0.9 | 1.20E−02 | 4.83E−04 | 73.7 | – | – | – | 5.96E−04 |
| RsPC-GLF | 0.9 | 1.24E−02 | 7.23E−04 | 64.6 | – | – | – | 8.93E−04 |
| LFnC | 0.9 | 1.23E−02 | 9.56E−05 | 108.9 | 315.2 | – | – | 1.18E−04 |

where $\mathrm{Re} = 1000$, $\gamma = 1.4$, and a $129 \times 129$ mesh are used. $m_\infty$ denotes the floor reached by the measure, and $t_{\mathrm{sat}}$ the first sampled time at which $m$ comes within a factor of two of this floor. The next three columns give the first sampled times below three thresholds, with a dash indicating that the threshold is not reached at any sampled time. The final column reports the floor of the dimensional residual $L_2(\partial p/\partial t)$ without normalization. All runs are carried to $t = 500$.

## 4.4. 2D doubly periodic shear layers

The fourth example considers the unsteady double shear-layer benchmark of Minion and Brown [34] to assess the ability of the EGPC formulation to reproduce incompressible vortex dynamics without relying on a steady limit. The governing equations and numerical discretization are those of Sect. 4.3, on the doubly periodic unit square with $\rho_o = 1$, $\mathrm{Re} = 10^4$, $\gamma = 1.4$, $\nu_p = \nu$, and $\lambda_p = 0$. The initial condition is

$$u(x, y, 0) = \begin{cases} \tanh[r(y - 1/4)], & y \leq 1/2, \\ \tanh[r(3/4 - y)], & y > 1/2, \end{cases} \; v(x, y, 0) = \varsigma \sin[2\pi(x + 1/4)], \tag{70}$$

with $r = 80$ and $\varsigma = 0.05$, and the solution is advanced to $t = 1$. Meshes from $32^2$ to $1024^2$ and pseudo-Mach numbers $\mathrm{Ma} = 0.1$, 0.3, 0.5, 0.7, and 0.9 are considered. Unless otherwise stated, third-order reconstruction is employed.

Fig. 11 shows the vorticity at $t = 1$ for $\mathrm{Ma} = 0.3$. The shear layers develop the expected pair of counter-rotating vortices, with the four schemes approaching the same solution under mesh refinement. On under-resolved meshes, DOT exhibits a localized vorticity concentration in the braid region, whereas the more dissipative Lax–Friedrichs-type schemes suppress this feature. The difference disappears upon refinement, and the four solutions are visually indistinguishable on the finest meshes. This behavior contrasts with the discontinuous problems of Sect. 4.1: for a smooth resolved flow, differences in numerical viscosity dominate, while the path-conservative interface contribution becomes small with the jump between reconstructed states.

Fig. 12 shows the corresponding velocity divergence. The divergence is concentrated around the braid regions and vortex cores and approaches a mesh-converged distribution, indicating that it primarily reflects the finite pseudo-sound speed rather than spatial discretization error. On the $1024^2$ mesh, the four solvers agree within $0.4\%$ in $\|\nabla \cdot \boldsymbol{u}\|_2$, and third- and fifth-order results agree within $0.51\%$. The remaining differences among the Riemann solvers are therefore negligible once the flow is sufficiently resolved.

The dependence on pseudo-Mach number is more significant (Figs. 13–14). As $\mathrm{Ma}$ increases from 0.1, the divergence initially increases, reaching $\|\nabla \cdot \boldsymbol{u}\|_2 = 6.84 \times 10^{-1}$ at $\mathrm{Ma} = 0.7$, but decreases again at $\mathrm{Ma} = 0.9$. This nonmonotonicity does not indicate improved incompressibility at large $\mathrm{Ma}$. Rather, the reduced pseudo-sound speed alters the flow itself, progressively suppressing the roll-up of the shear layers and thereby reducing the straining that generates divergence. In contrast, the vorticity norm increases as $\mathrm{Ma}$ increases from $0.7$ to $0.9$. The time histories in Fig. 15 further show that the divergence grows as the shear layers roll up, while differences among the four Riemann solvers remain negligible for the resolved computations. Thus, an insufficient pseudo-sound speed does not simply introduce a divergence error into an otherwise unchanged incompressible solution; it can alter the underlying vortex dynamics. On the $512^2$ and $1024^2$ meshes, among the values considered here, $\mathrm{Ma} = 0.1$ and $0.3$ maintain $\|\nabla \cdot \boldsymbol{u}\|_2 / \|\omega\|_2 < 2\%$ while reproducing the expected vortex pair.

The influence of the nonconservative product is examined separately by varying $\gamma$ at fixed $\mathrm{Ma} = 0.3$ on the $512^2$ mesh (Table 7 and Fig. 16). At $\gamma = 1$, the product vanishes and RsPC-GLF and LFnC coincide. At $\gamma = 2$, the four schemes remain in close agreement despite the active nonconservative product, confirming that the interface contribution has little influence on a smooth, well-resolved solution. The behavior changes at $\gamma = 7$, where the first constraint of Sect. 3.3 is violated and the computation approaches the boundary of hyperbolicity. For DOT at $t = 1$, the minimum value of the $x$-direction discriminant $a^2$ is approximately $0.245$, while the pressure approaches the limiting value $p = -c_o^2/\gamma = -1.5873$. Three schemes remain marginally above this limit, whereas LFnC crosses it at $t = 0.845$, causing the eigenvalues to become complex and terminating the computation. Because all four solutions remain extremely close before reaching this boundary, this result should not be interpreted as a general robustness distinction among the schemes; rather, it demonstrates the sensitivity of the EGPC system when operated outside the subcritical regime assumed in Sect. 3.3.

Increasing the pseudo-sound speed restores the admissible regime. Repeating the $\gamma = 7$ case at $\mathrm{Ma} = 0.1$ restores a large positive margin in the first constraint, and all four schemes complete the simulation without difficulty. The double shear-layer problem therefore demonstrates that, for unsteady incompressible flows, the pseudo-sound speed must be sufficiently large not only to reduce the divergence error but also to preserve the intended incompressible dynamics and satisfy the characteristic constraints of Sect. 3.3.

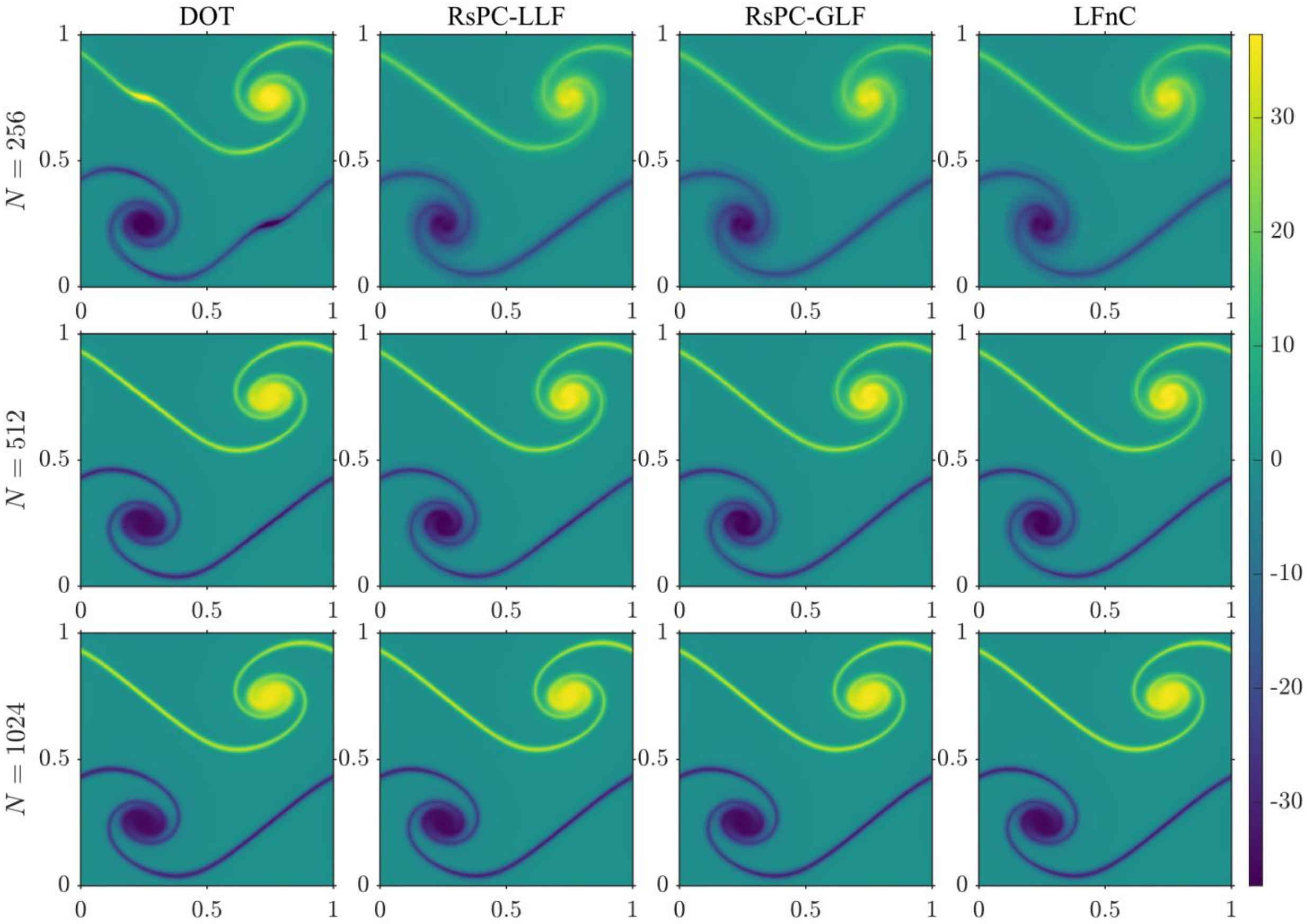

Figure 11. Vorticity at $t = 1$ for the doubly periodic shear layers at $\mathrm{Re} = 10^4$, $\mathrm{Ma} = 0.3$, and $\gamma = 1.4$. Columns, from left to right, show DOT, RsPC-LLF, RsPC-GLF, and LFnC; rows correspond to $256 \times 256$, $512 \times 512$, and $1024 \times 1024$ meshes. On the $256 \times 256$ mesh, DOT exhibits localized vorticity concentrations near the braid midpoints, where spurious braid vortices would form; these are absent for the other three solvers and disappear for DOT on the $512 \times 512$ mesh.

Table 7: Effect of the strength of the nonconservative product for the doubly periodic shear layers.

| $\gamma$ | Solver | $\|\nabla \cdot \boldsymbol{u}\|_2$ | $\|\omega\|_2$ | min$p$ | margin (i) |
| --- | --- | --- | --- | --- | --- |
| 1 | DOT | 0.1740 | 9.265 | -2.3065 | +6.3703 |
| | RsPC-LLF | 0.1699 | 8.912 | -2.2782 | +6.6941 |
| | RsPC-GLF | 0.1713 | 8.848 | -2.2800 | +6.7160 |
| | LFnC | 0.1713 | 8.848 | -2.2800 | +6.7160 |
| 2 | DOT | 0.1733 | 9.210 | -2.2371 | +5.1948 |
| | RsPC-LLF | 0.1687 | 8.863 | -2.2114 | +5.5075 |
| | RsPC-GLF | 0.1701 | 8.804 | -2.2128 | +5.5106 |
| | LFnC | 0.1703 | 8.801 | -2.2099 | +5.5158 |
| 7 | DOT | 0.4584 | 8.930 | -1.5793 | -0.0734 |
| | RsPC-LLF | 0.3912 | 8.593 | -1.5806 | -0.0368 |
| | RsPC-GLF | 0.3392 | 8.548 | -1.5801 | -0.0229 |
| | LFnC† | 0.4213 | 9.262 | -1.5877 | -0.0569 |

where $\mathrm{Ma} = 0.3$, a $512 \times 512$ mesh, and $t = 1$ are used. The final column gives the margin in constraint (i) of Sect. 3.3, $c_o^2 - \max[\delta(2u^2 - \gamma p/\rho_o)]$, which must remain positive for the flow to remain subcritical. † The solution left the hyperbolic regime at $t = 0.845$, and the computation was terminated; the reported values correspond to the last state with real eigenvalues.

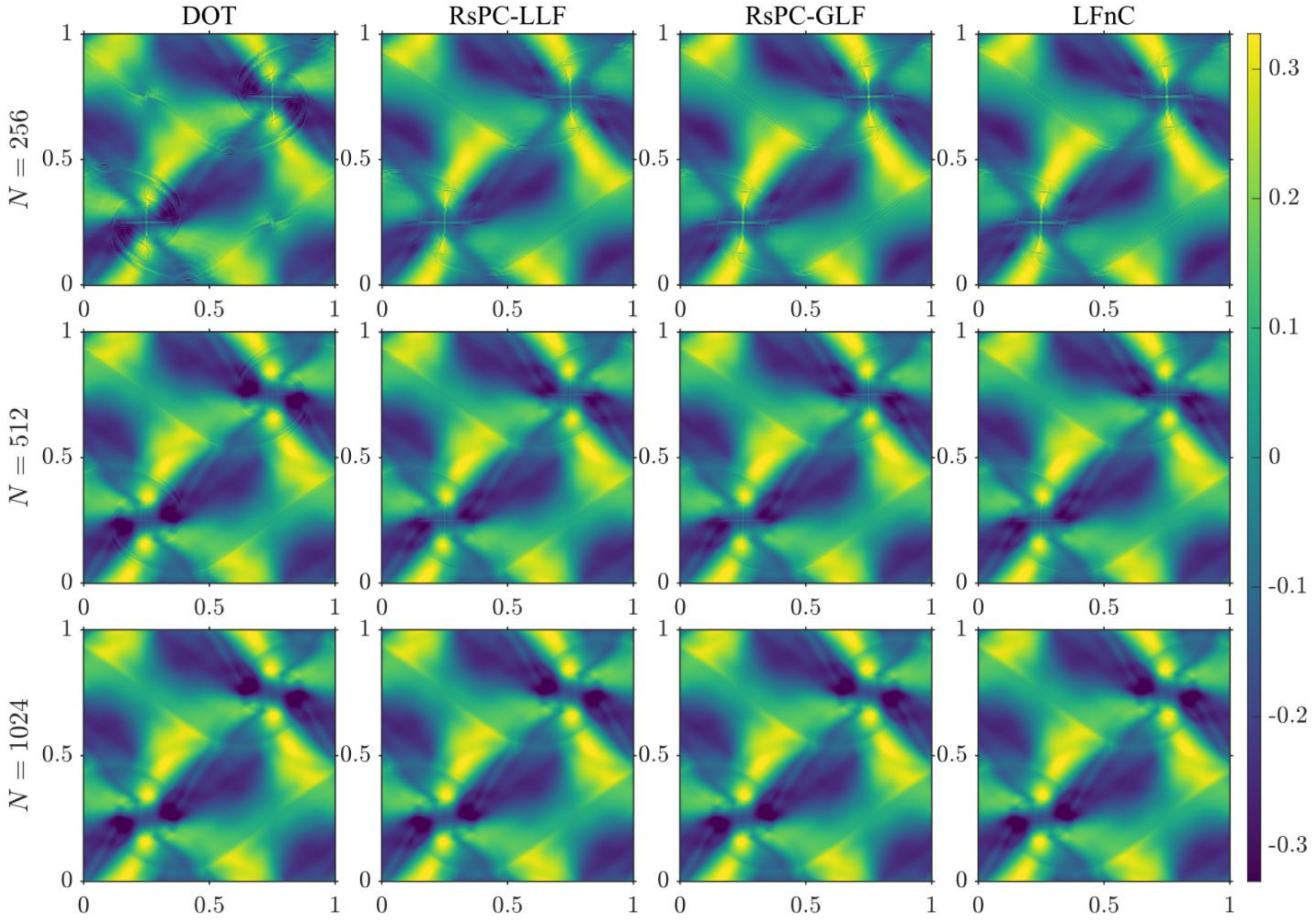

Figure 12. Same as Fig. 11 but for the velocity divergence $\nabla \cdot \boldsymbol{u}$ at $t = 1$.

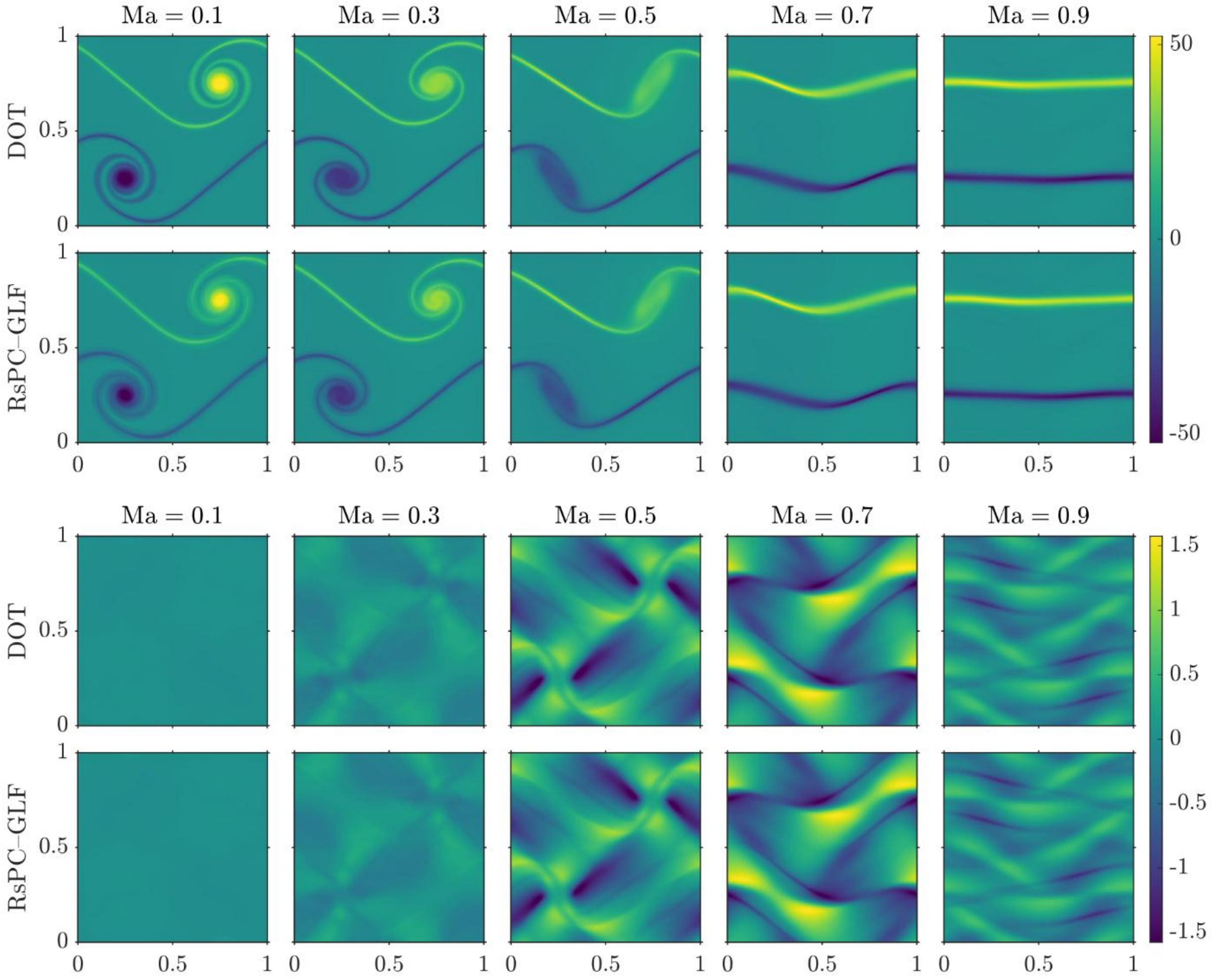

Figure 13. Doubly periodic shear layers on a $512 \times 512$ mesh at $t = 1$ for $\mathrm{Ma} = 0.1$–$0.9$, with a common color scale within each block. Each block compares two path-conservative solvers, DOT (upper row) and RsPC-GLF (lower row). Upper block: vorticity, showing progressive suppression of the roll-up as the pseudo-sound speed decreases. Lower block: velocity divergence.

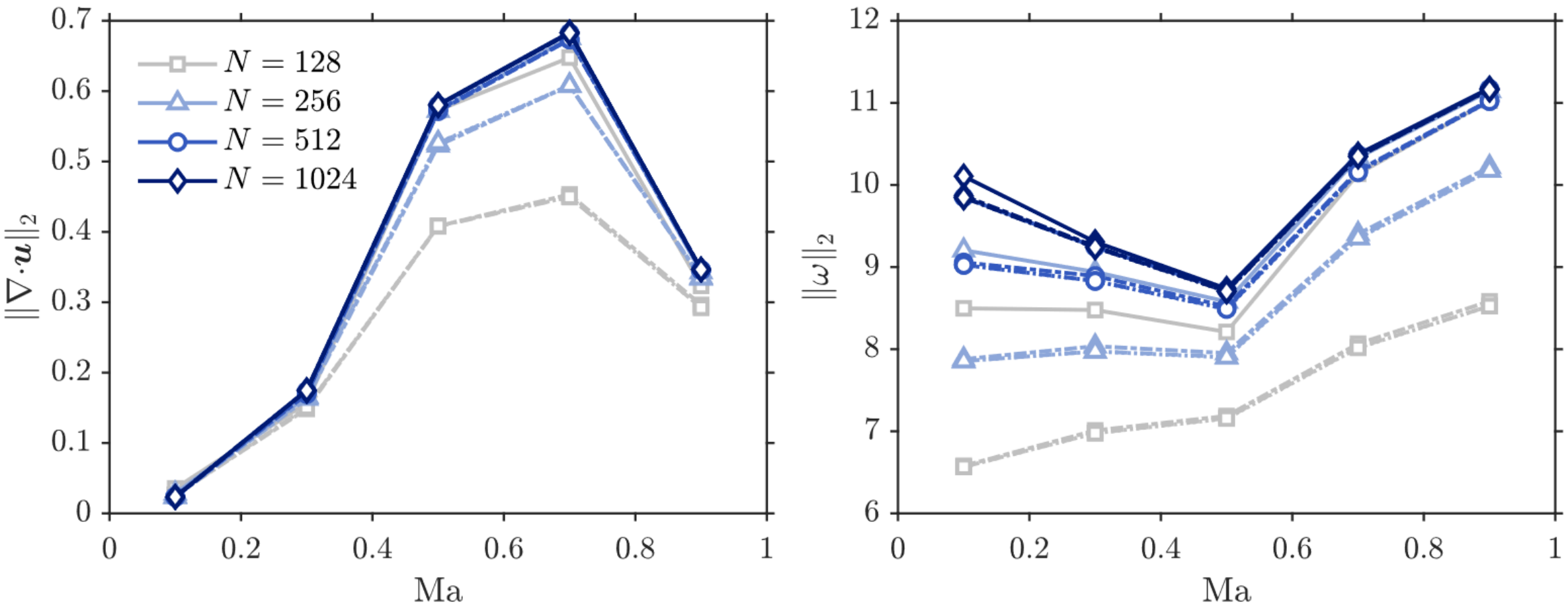

Figure 14. $L_2$ norms of (left) velocity divergence and (right) vorticity at $t = 1$ against of pseudo-Mach number for the doubly periodic shear layers on four meshes. Line styles distinguish the four solvers: solid for DOT, dash-dotted for RsPC-LLF, dashed for RsPC-GLF, and dotted for LFnC. The three Lax–Friedrichs-type curves nearly overlap on every mesh. The DOT results converge to them for the velocity divergence from $512 \times 512$ onward, whereas its vorticity remains $2.6\%$ larger than the RsPC-GLF value at $\mathrm{Ma} = 0.1$ even on the $1024 \times 1024$ mesh, where the thinner shear layers retain sensitivity to its lower numerical dissipation. The velocity divergence peaks at $\mathrm{Ma} = 0.7$ and decreases at $\mathrm{Ma} = 0.9$. The corresponding changes in vortex roll-up are illustrated in Fig. 13.

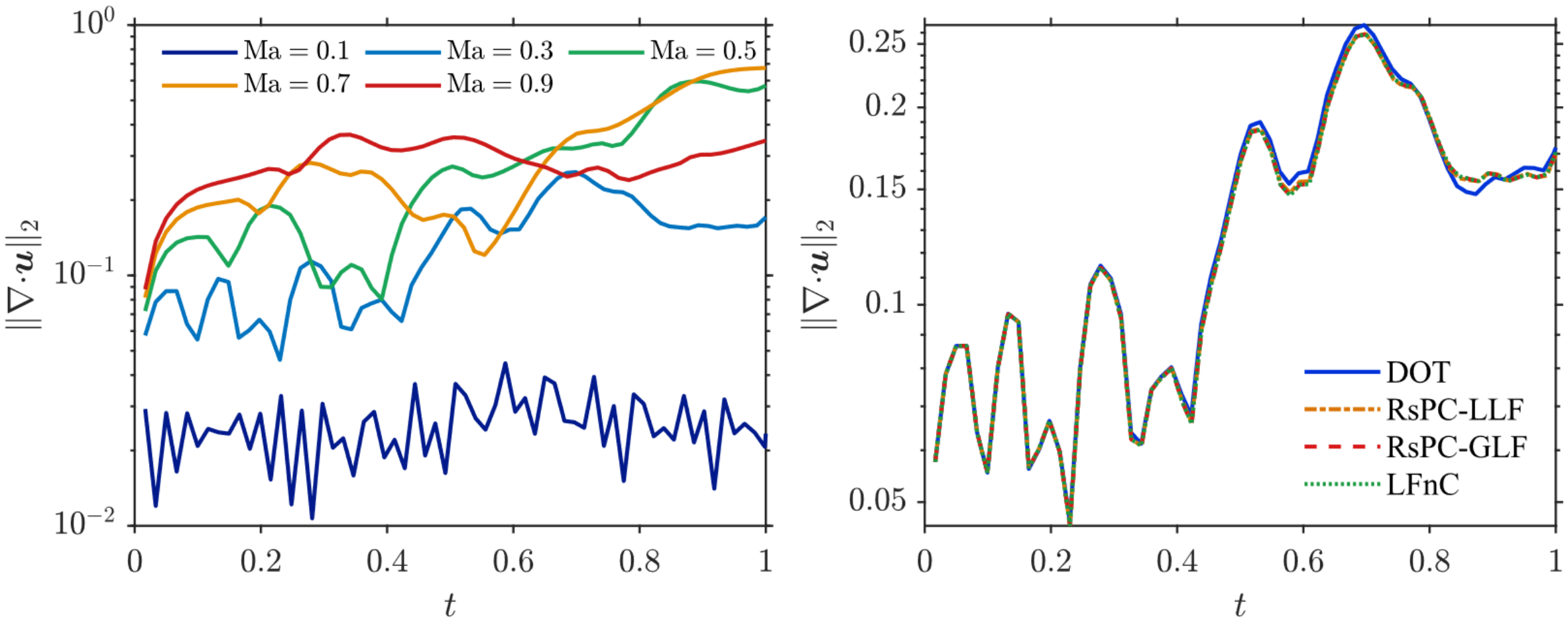

Figure 15. Velocity-divergence history for the doubly periodic shear layers on a $512 \times 512$ mesh. (left) RsPC-GLF at five pseudo-Mach numbers; (right) the four solvers at $\mathrm{Ma} = 0.3$: solid, DOT; dash-dotted, RsPC-LLF; dashed, RsPC-GLF; and dotted, LFnC.

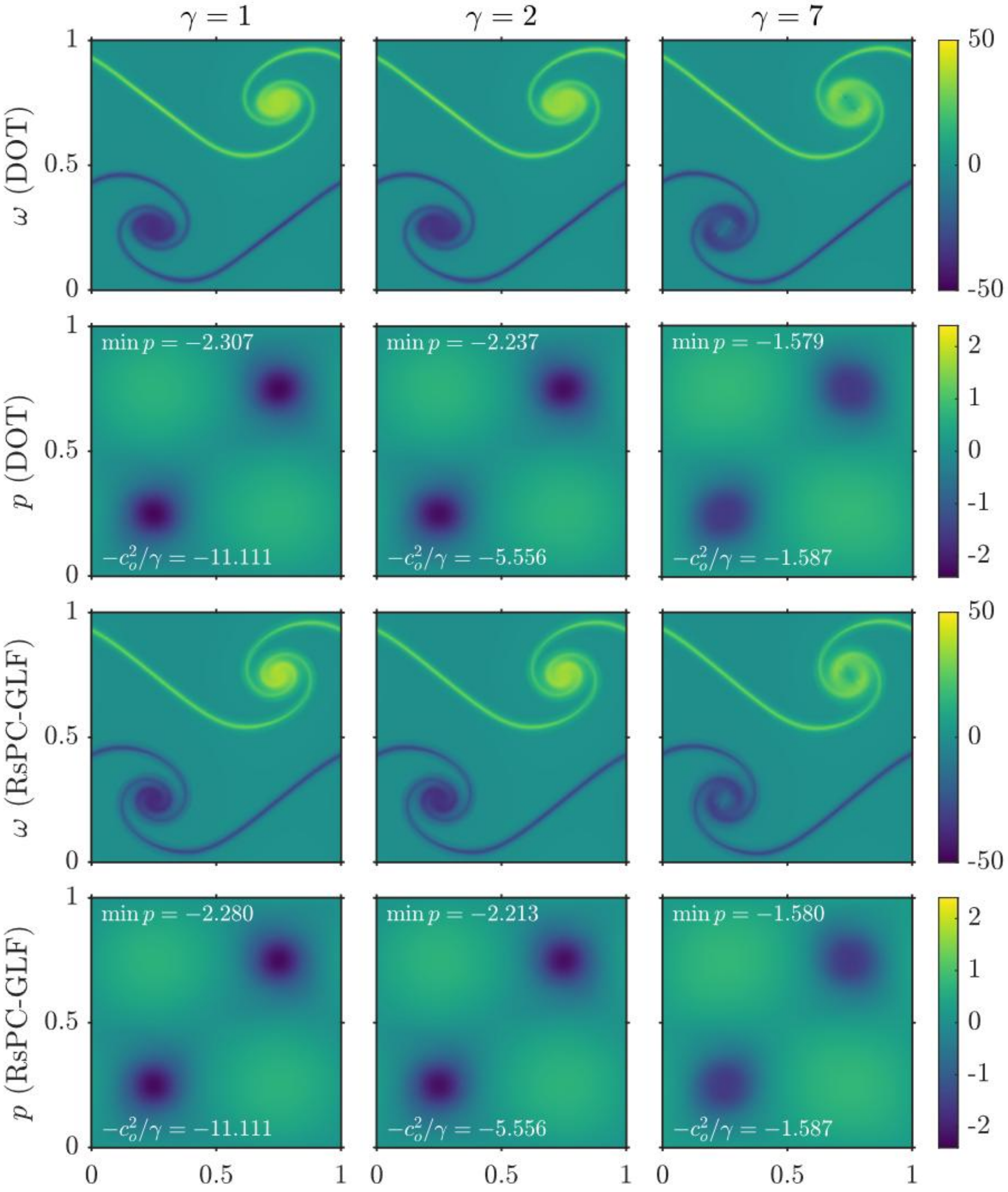

Figure 16. Doubly periodic shear layers at $\mathrm{Ma} = 0.3$ on a $512 \times 512$ mesh at $t = 1$ for two path-conservative solvers. Rows 1–2 show DOT and rows 3–4 RsPC-GLF; odd rows show vorticity and even rows pressure. The pressure panels are annotated with the minimum pressure at $t = 1$ and the bound $-c_o^2/\gamma$, below which the eigenvalues cease to be real. The minimum pressure approaches this bound as $\gamma$ increases. DOT and RsPC-GLF are indistinguishable at this scale; RsPC-LLF, not shown, is also indistinguishable from RsPC-GLF. The LFnC computation at $\gamma = 7$, which terminates upon loss of hyperbolicity, is shown in Fig. 17.

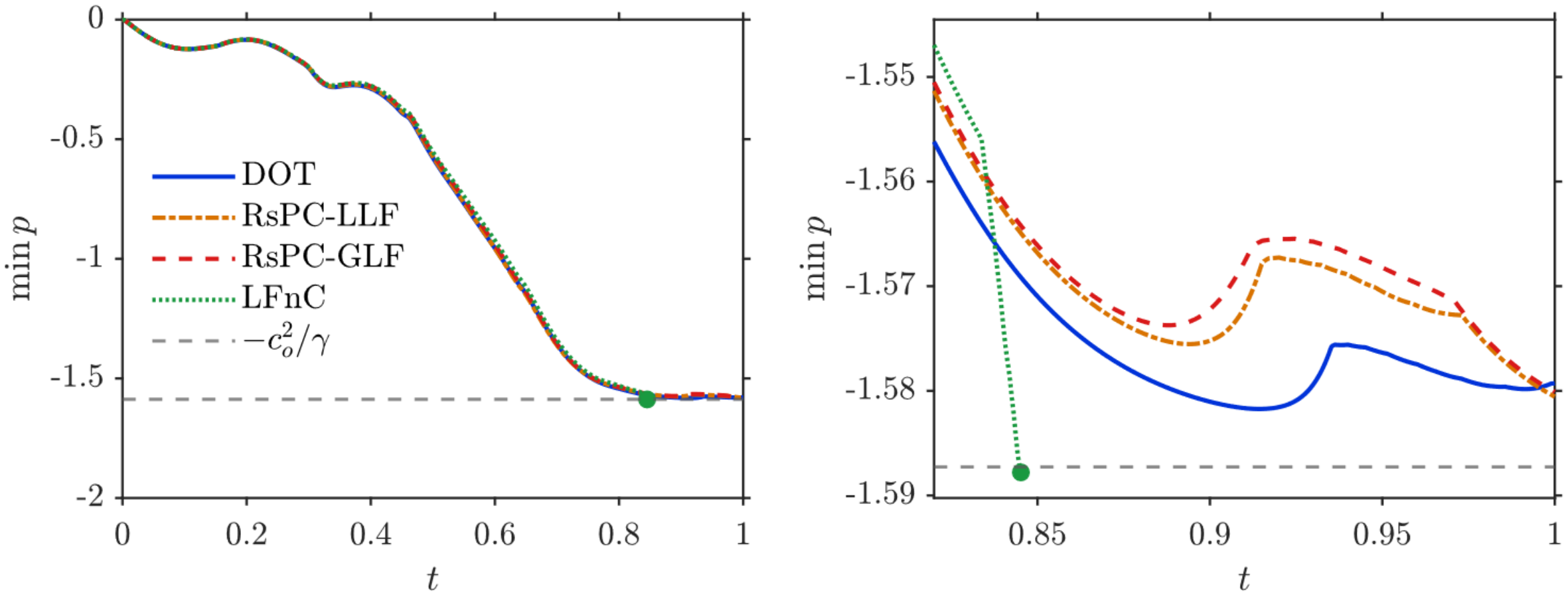

Figure 17. Minimum pressure against time at $\gamma = 7$ and $\mathrm{Ma} = 0.3$ for the four solvers: (left) complete time history and (right) detail near the bound $-c_o^2/\gamma = -1.5873$ (dashed line). The filled circle marks the last state saved by LFnC before the eigenvalues became complex.

## 4.5. 2D Taylor–Green vortex and frame dependence

The preceding two-dimensional examples rely on reference computations because no closed-form solution is available. The Taylor–Green vortex provides an exact benchmark for separating discretization and pseudo-compressibility errors. On the periodic unit square, the incompressible Navier–Stokes equations admit the solution

$$\begin{cases} u = \cos(2\pi x)\, sin(2\pi y) F(t), \\ v = -\sin(2\pi x)\, cos(2\pi y) F(t), \\ p = -\dfrac{1}{4}[\cos(4\pi x) + \cos(4\pi y)] F^2(t), \end{cases} \quad \text{with } F(t) = e^{-8\pi^2 t/\mathrm{Re}} \tag{71}$$

which is used here at $\mathrm{Re} = 100$, $\gamma = 1.4$, and $t = 0.1$, on grids from $32^2$ to $256^2$ and at $\mathrm{Ma} =$0.4, 0.2, 0.1, and 0.05, with $\rho_o = 1$, $\nu_p = \nu$, and $\lambda_p = 0$.

Fig. 18(left) clearly separates the discretization and modeling errors. On coarse grids, the error decreases under refinement as the spatial discretization is resolved. Beyond a $\mathrm{Ma}$-dependent resolution, however, each curve reaches a mesh-independent error floor. Reducing $\mathrm{Ma}$ by a factor of eight decreases this floor by a factor of 64.6, corresponding to a slope of 2.004 and confirming the $O(\mathrm{Ma}^2)$ departure of the GPC model from the incompressible solution. All four solvers approach essentially the same error floor, and the fifth-order discretization reaches it at substantially coarser resolutions. Thus, once the discretization error falls below the pseudo-compressibility error, further mesh refinement or higher-order reconstruction provides little improvement unless $\mathrm{Ma}$ is also reduced.

The error floor can be explained analytically, which also clarifies the role of the pressure diffusivity. Because the velocity field in Eq. (71) is divergence free, evaluating the pressure equation of (6) on the incompressible solution gives $\partial_t p + \delta u_j \partial_j p = \delta(\nu_p \Delta p - \lambda_p p)$. For the Taylor–Green solution, $\Delta p = -16\pi^2 p$ and $\partial_t p = -(16\pi^2/\mathrm{Re})p$. Thus, for $\delta = 1$, $\nu_p = \nu = 1/\mathrm{Re}$, and $\lambda_p = 0$, the pressure time derivative is exactly balanced by pressure diffusion, leaving only the pressure-advection residual,

$$u_j \frac{\partial p}{\partial x_j} = \pi F^3(t) \sin(2\pi x) \sin(2\pi y) \left[\cos(4\pi x) - \cos(4\pi y)\right], \tag{72}$$

which is generally nonzero. The incompressible Taylor–Green vortex is therefore not an exact solution of the GPC model, even with $\nu_p = \nu$. Balancing this residual against the dilatation term gives $\partial_j u_j = -u_j \partial_j p/(\rho_o c_o^2 + \gamma p)$ since $c_o = 1/\mathrm{Ma}$. This provides an analytical explanation for the measured slope of 2.004 and for the common error floor approached by the four solvers: the asymptotic error originates from the pseudo-compressibility model rather than the numerical discretization. In the AC limit $\delta = 0$, evaluating the same incompressible solution instead leaves the residual $\partial_t p = -(16\pi^2/\mathrm{Re})p$, because the pressure-diffusion term is also removed. Thus, neither the GPC nor AC limit reproduces the unsteady incompressible Taylor–Green solution exactly; the exact recovery of the incompressible solution by the AC formulation discussed in Sect. 4.3 applies specifically to steady states.

The Taylor–Green vortex also provides a direct test of frame dependence. As shown in Appendix B, a Galilean transformation of the EGPC system leaves two residual terms. With $U_i$ denoting the constant boost velocity, the pressure-equation residual, $(1 - \delta)U_j \partial_j p$, vanishes for $\delta = 1$ because the pressure-advection term is retained, whereas the momentum residual $-U_i \partial_j u_j$ remains because the momentum equation is written in conservative form. The formulation is therefore not exactly Galilean invariant even at $\delta = 1$.

To quantify this effect, the vortex is computed both at rest and under a uniform velocity $(1/3, 1/3)$, with all other parameters unchanged. Fig. 18(right) reports the ratio between the errors in the moving and stationary frames. For DOT, once the flow is sufficiently resolved, the ratio remains approximately 1.07–1.11 for $\delta = 1$, whereas it increases to approximately 2.5–3.7 for $\delta = 0$. The near-unity ratios observed on under-resolved meshes do not indicate frame invariance, since the discretization error dominates there and masks the model dependence. The same qualitative behavior is obtained with all four solvers, with the more dissipative Lax–Friedrichs-type schemes requiring finer meshes before the asymptotic separation becomes apparent.

Retaining the pressure-advection term therefore substantially reduces the frame dependence of the EGPC formulation. The remaining 7–11% difference at $\delta = 1$ does not vanish systematically under mesh refinement and may contain contributions from both the momentum residual identified in Appendix B and differences in the discrete advection and numerical viscosity between the stationary and moving-frame computations. The present test does not separate these effects and therefore demonstrates a reduction in frame dependence rather than exact Galilean invariance.

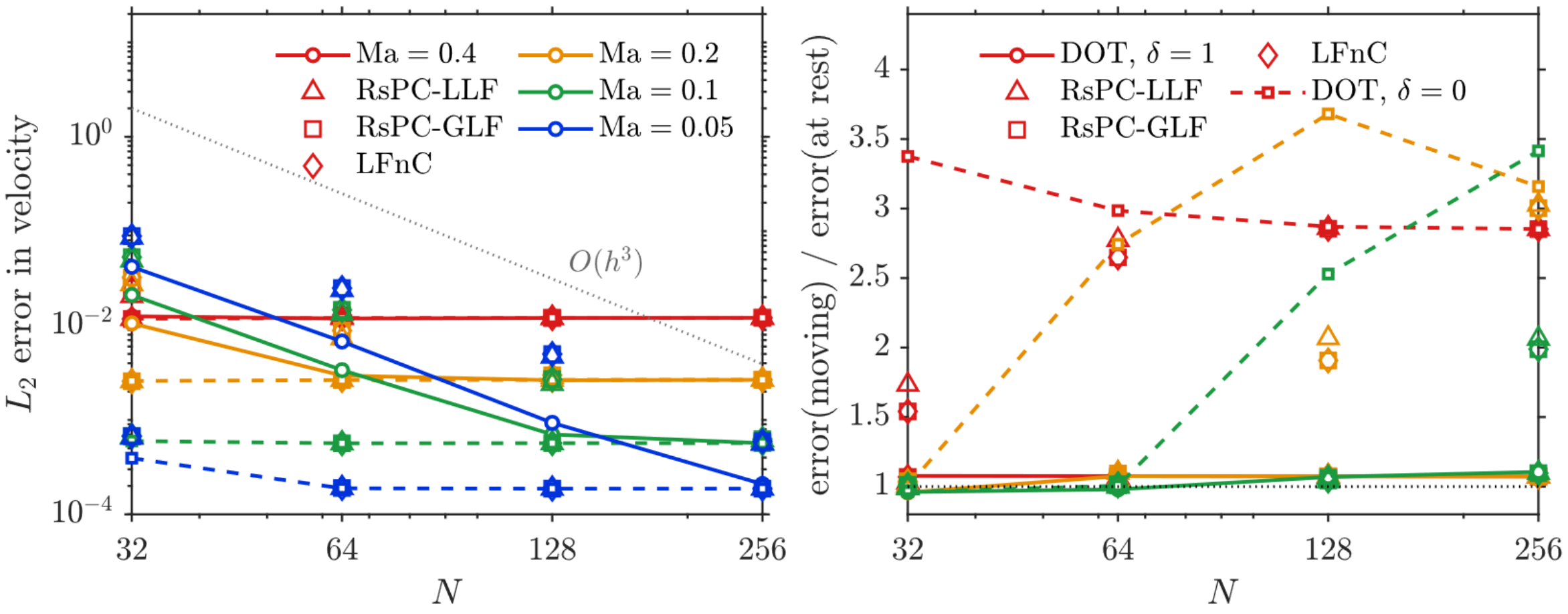

Figure 18. Taylor–Green vortex at $\mathrm{Re} = 100$, $\gamma = 1.4$, and $t = 0.1$. (left) $L_2$ error in velocity relative to the exact cell averages of the analytical incompressible solution (72) on $N \times N$ meshes. Colors denote $\mathrm{Ma} = 0.4$ (red), 0.2 (orange), 0.1 (green), and 0.05 (blue). Solid lines with circles and dashed lines with squares represent DOT with third- and fifth-order reconstruction, respectively. Unconnected triangles, squares, and diamonds represent RsPC-LLF, RsPC-GLF, and LFnC, respectively, for both reconstruction orders. The fifth-order results approach a common error floor for each $\mathrm{Ma}$, whereas the third-order results require finer meshes, particularly at smaller $\mathrm{Ma}$. The gray dotted line

indicates the third-order reference slope, $O(h^3)$, with $h = 1/N$. (right) Ratio of the velocity error for the vortex advected by a uniform stream $(1/3, 1/3)$ to that for the stationary vortex, using third-order reconstruction at $\mathrm{Ma} = 0.4$, $0.2$, and $0.1$, with the same color scheme as in the left panel. Solid lines with circles represent DOT for GPC ($\delta = 1$), and dashed lines with squares represent DOT for AC ($\delta = 0$). Unconnected markers represent the other three solvers for both values of $\delta$, using the same symbols as in the left panel. The horizontal dotted line indicates an error ratio of unity.

# 5. Conclusions

In this study, we proposed an extended form of the generalized pseudo-compressibility (EGPC) model, constructed as an affine combination of the generalized pseudo-compressibility and artificial-compressibility formulations. We analyzed the eigen-structure of the resulting governing system to understand the fundamental properties of its solutions. Based on this analysis, we developed a path-conservative high-order Riemann solver that combined the path-conservative scheme with the finite-volume WENO method, enabling a consistent and accurate treatment of the nonconservative products. Extensive numerical tests were performed to assess the performance of the proposed numerical method. Firstly, the proposed solver demonstrated excellent shock-capturing capability, as confirmed by the one-dimensional Riemann problems in which the numerical solutions showed very good agreement with the exact solutions. Convergence tests further verified that the designed order of accuracy was fully achieved. Moreover, the lid-driven cavity flow revealed that the transition from the GPC to the AC limit facilitated smooth convergence toward the incompressible steady solution. For unsteady incompressible flows, the explicit EGPC formulation successfully reproduced accurate solutions when a sufficiently large $c_o$ was employed, confirming its effectiveness as a weakly-compressible explicit solver. Finally, the proposed framework incorporated a variable pseudo-density effect through the parameter $\gamma$, enabling adjustment of the effective stiffness of the fluid medium; this indicates that the model can be adapted to more realistic flow configurations depending on the physical properties of the underlying medium. Future research will focus on a detailed parameter-sensitivity analysis to further clarify the role of the model parameters in incompressible flow simulations within the proposed pseudo-compressibility framework.

# Acknowledgement

This work is supported by the Office of Naval Research, Young Investigator Program (YIP), Grant No. N000142412604, and the National Science Foundation, Grant No. 2404369.

# Appendix

## A. Exact solution to the Riemann problem of the GPC model

To provide the exact solution of the Riemann problem in Sect. 4.1, we construct the exact solver for Eq. (11) with the initial condition

$$\mathbf{u}(x, t = 0) = \begin{cases} \mathbf{u}^R & x \geq 0, \\ \mathbf{u}^L & x < 0. \end{cases} \tag{73}$$

Eq. (11) consists of two pseudo-compressibility models: when $\delta = 0$, it reduces to the AC model of Chorin [3]; whereas for $\delta = 1$, it becomes the original GPC model introduced in [13]. The exact solver for the Riemann problem of the AC model is available in the literature (see, e.g., [35,36]). Hence, in the present section, we formulate the exact solver for the original GPC model, i.e. Eq. (11) with $\delta = 1$.

For $\delta = 1$, the governing equation (the original GPC model) can be written as Eq. (12) with

$$\mathbf{u} = \begin{pmatrix} p \\ u \\ \theta \end{pmatrix}, \mathbf{f} = \begin{pmatrix} pu + \rho_o c_o^2 u \\ uu + p/\rho_o \\ \theta u \end{pmatrix}, \mathbf{h} = \begin{pmatrix} 0 & (\gamma - 1)p & 0 \\ 0 & 0 & 0 \\ 0 & 0 & 0 \end{pmatrix}. \tag{74}$$

The corresponding eigenvectors (16) and eigenvalues (17) reduce to

$$\mathbf{r}_1 = \begin{pmatrix} \dfrac{\rho_o}{4}(u + a)(-u + a) \\ \dfrac{u + a}{2} \\ \theta \end{pmatrix}, \mathbf{r}_2 = \begin{pmatrix} 0 \\ 0 \\ 1 \end{pmatrix}, \mathbf{r}_3 = \begin{pmatrix} \dfrac{\rho_o}{4}(u - a)(-u - a) \\ \dfrac{u - a}{2} \\ \theta \end{pmatrix}, \tag{75}$$

and

$$\lambda_1 = \frac{3u + a}{2}, \lambda_2 = u, \lambda_3 = \frac{3u - a}{2}, \tag{76}$$

respectively, where $a = \sqrt{u^2 + 4(c_o^2 + \gamma p/\rho_o)}$. When the constraints (51)–(54) are satisfied, the Riemann solution admits the following admissible wave configurations (see Fig. 1):

$$\begin{cases} R_3 \circ CD_2 \circ R_1, \\ S_3 \circ CD_2 \circ R_1, \\ R_3 \circ CD_2 \circ S_1, \\ S_3 \circ CD_2 \circ S_1, \end{cases} \tag{77}$$

where $S_k$ and $R_k$ denote the shock and rarefaction, respectively, associated to the $k$-th eigenvalue $\lambda_k$, and $CD_2$ represents the contact discontinuity associated to $\lambda_2$. Hence, to obtain the exact Riemann solution, we derive the relations for the elementary waves.

## *A.1. Rarefaction*

From the general Riemann invariant relation [16], we obtain

$$\frac{dp}{\frac{\rho_o}{4}(u \pm a)(-u \pm a)} = \frac{du}{\frac{1}{2}(u \pm a)} = \frac{d\theta}{\theta}, \tag{78}$$

where the + and – signs correspond to the rarefactions associated to $\lambda_1$ and $\lambda_3$, respectively. From the first equality in Eq. (78), we have

$$\frac{dp}{du} = \frac{\rho_o}{2}(-u \pm a). \tag{79}$$

Moreover, from the definition of $a$, we obtain

$$a\frac{da}{du} = (1 - \gamma)u \pm \gamma a. \tag{80}$$

For the 1-rarefaction $R_1$ (i.e., rarefaction associated to $\lambda_1$), we introduce the change of variables such that

$$\psi = \frac{a - u}{u}. \tag{81}$$

Under this transformation, Eq. (80) becomes

$$\frac{(1+\psi)d\psi}{\psi(\gamma-2-\psi)} = \frac{du}{u}, \tag{82}$$

which can be re-written in the form

$$\begin{cases} \dfrac{1}{(\gamma-2)}\dfrac{d\psi}{\psi} + \dfrac{(\gamma-1)}{(\gamma-2)}\dfrac{d\psi}{(\gamma-2-\psi)} = \dfrac{du}{u} & \text{for } \gamma \neq 2 \text{ or } 0, \\ -\dfrac{d\psi}{\psi} - \dfrac{d\psi}{\psi^2} = \dfrac{du}{u} & \text{for } \gamma = 2. \end{cases} \tag{83}$$

Integrating Eq. (83) yields the Riemann invariant (RI) relation, i.e., $\mathrm{RI}_1^u(\psi, u) = const.$, where

$$\mathrm{RI}_1^u(\psi, u) = \begin{cases} \dfrac{1}{(\gamma-2)}\log|\psi| - \dfrac{(\gamma-1)}{(\gamma-2)}\log|\gamma-2-\psi| - \log|u| & \text{for } \gamma \neq 2 \text{ or } 0, \\ \log|\psi| - \dfrac{1}{\psi} + \log|u| & \text{for } \gamma = 2. \end{cases} \tag{84}$$

From Eq. (84), we obtain the following implicit relation,

$$f_1(\psi, u, \psi^R, u^R) = \mathrm{RI}_1^u(\psi, u) - \mathrm{RI}_1^u(\psi^R, u^R) = 0. \tag{85}$$

Since $a = (\psi + 1)u$, the pressure can be expressed as

$$p = \frac{\rho_o}{\gamma}\left(\frac{a^2-u^2}{4} - c_o^2\right) = \frac{\rho_o}{\gamma}\left(\frac{\psi(\psi+2)}{4}u^2 - c_o^2\right). \tag{86}$$

It should be noted that Eqs. (81)–(86) are valid only for the case of nonzero $\gamma$, since the pressure is eliminated in $a$ and $\psi$ when $\gamma = 0$. In this case, the Riemann invariant can be obtained directly from Eq. (79) as follows:

$$p - \frac{\rho_o}{4}\left[u\hat{a} - u^2 + 4c_o^2 \log|u + \hat{a}|\right] = const. \text{ for } \gamma = 0. \tag{87}$$

Then, we have

$$p = p^R + \frac{\rho_o}{4}\left[u\hat{a} - u^R\hat{a}^R - u^2 + (u^R)^2 + 4c_o^2 \log\left(\frac{u + \hat{a}}{u^R + \hat{a}^R}\right)\right] \text{ for } \gamma = 0, \tag{88}$$

where $\hat{a}(u) = \sqrt{u^2 + 4c_o^2}$ and $\hat{a}^R = \hat{a}(u^R) = \sqrt{(u^R)^2 + 4c_o^2}$. Meanwhile, the solution for $\theta$ along the 1-rarefaction can be obtained from the second equality in Eq. (78), which reads

$$\frac{d\theta}{\theta} = \frac{2du}{u + a}. \tag{89}$$

From Eq. (81), Eq. (89) becomes:

$$\frac{d\theta}{\theta} = \frac{2du}{(2 + \psi)u}. \tag{90}$$

By applying Eq. (81) into Eq. (80), we have

$$\frac{du}{u} = \frac{(1 + \psi)}{\psi(\gamma - 2 - \psi)}d\psi. \tag{91}$$

The derivation of Eq. (91) can be found in the *remark* of this section. From Eqs. (90) and (91), Eq. (89) becomes

$$\frac{d\theta}{\theta} = \frac{2(1 + \psi)}{\psi(2 + \psi)(\gamma - 2 - \psi)}d\psi, \tag{92}$$

which can be re-written as

$$\frac{d\theta}{\theta} = \begin{cases} \dfrac{d\psi}{(\gamma-2)\psi} + \dfrac{d\psi}{\gamma(\psi+2)} + \dfrac{2(\gamma-1)d\psi}{\gamma(\gamma-2)(\gamma-2-\psi)} & \text{for } \gamma \neq 2 \text{ or } 0, \\ \dfrac{d\psi}{2(\psi+2)} - \dfrac{d\psi}{2\psi} - \dfrac{d\psi}{\psi^2} & \text{for } \gamma = 2, \\ \dfrac{2du}{u+\hat{a}} & \text{for } \gamma = 0, \end{cases} \tag{93}$$

By integrating Eq. (93), we have Riemann invariant relations for $\theta$:

$$\mathrm{RI}_1^{\theta}(\psi,\theta) = \begin{cases} \dfrac{1}{(\gamma-2)}\log|\psi| + \dfrac{1}{\gamma}\log|\psi+2| - \dfrac{2(\gamma-1)}{\gamma(\gamma-2)}\log|\gamma-2-\psi| - \log|\theta| & \text{for } \gamma \neq 2 \text{ or } 0, \\ \dfrac{1}{2}\log|\psi+2| - \dfrac{1}{2}\log|\psi| + \dfrac{1}{\psi} - \log|\theta| & \text{for } \gamma = 2, \\ \log|\theta| - \log|\hat{a}+u| - \dfrac{u}{\hat{a}+u} & \text{for } \gamma = 0. \end{cases} \tag{94}$$

From Eq. (94), we have $\mathrm{RI}_1^{\theta}(\psi,u) = \mathrm{RI}_1^{\theta}(\psi^R,u^R)$, which reduces to

$$\theta = \begin{cases} \theta^R \left|\dfrac{\psi}{\psi^R}\right|^{\frac{1}{\gamma-2}} \left|\dfrac{\psi+2}{\psi^R+2}\right|^{\frac{1}{\gamma}} \left|\dfrac{\gamma-2-\psi}{\gamma-2-\psi^R}\right|^{-\frac{2(\gamma-1)}{\gamma(\gamma-2)}} & \text{for } \gamma \neq 2 \text{ or } 0, \\ \theta^R \left|\dfrac{\psi}{\psi^R}\right|^{-\frac{1}{2}} \left|\dfrac{\psi+2}{\psi^R+2}\right|^{\frac{1}{2}} \exp\left(\dfrac{1}{\psi} - \dfrac{1}{\psi^R}\right) & \text{for } \gamma = 2, \\ \theta^R \dfrac{u+\hat{a}}{u^R+\hat{a}^R} \exp\left(\dfrac{u}{u+\hat{a}} - \dfrac{u^R}{u^R+\hat{a}^R}\right) & \text{for } \gamma = 0, \end{cases} \tag{95}$$

where $\psi^R = \psi(u^R, p^R)$. Therefore, for the given $u$, the corresponding value of $\psi$ can be obtained by solving Eq. (85) using an iterative scheme (e.g., Newton’s method). Substituting the resulting $\psi$ into Eqs. (86) and (94) then provides $p$ and $\theta$ associated with the given $u$.

Similarly, for the 3-rarefaction $R_3$, we introduce the change of variables

$$\hat{\psi} = \frac{a+u}{u}. \tag{96}$$

Following the same procedure as for the 1-rarefaction, we obtain the implicit relation

$$f_3\left(\hat{\psi}, u, \hat{\psi}^R, u^R\right) = \mathrm{RI}_3^u\left(\hat{\psi}, u\right) - \mathrm{RI}_3^u(\hat{\psi}^L, u^L) = 0 \tag{97}$$

with

$$\mathrm{RI}_3^u(\psi, u) = \begin{cases} \dfrac{1}{(\gamma - 2)} \log\left|\hat{\psi}\right| - \dfrac{(\gamma - 1)}{(\gamma - 2)} \log\left|\gamma - 2 + \hat{\psi}\right| - \log|u| & \text{for } \gamma \neq 2 \text{ or } 0, \\ \log\left|\hat{\psi}\right| + \dfrac{1}{\hat{\psi}} + \log|u| & \text{for } \gamma = 2. \end{cases} \tag{98}$$

Since $a = (\hat{\psi} - 1)u$, the pressure can be expressed as

$$p = \frac{\rho_o}{\gamma} \left( \frac{a^2 - u^2}{4} - c_o^2 \right) = \frac{\rho_o}{\gamma} \left( \frac{\hat{\psi}(\hat{\psi} - 2)}{4} u^2 - c_o^2 \right) \text{ for } \gamma \neq 0. \tag{99}$$

For $\gamma = 0$, the Riemann invariant can be obtained from Eq. (79) as follows:

$$p + \frac{\rho_o}{4} \left[ u\hat{a} + u^2 + 4c_o^2 \log|u + \hat{a}| \right] = const. \text{ for } \gamma = 0, \tag{100}$$

from which, we have

$$p = p^L - \frac{\rho_o}{4} \left[ u\hat{a} - u^L \hat{a}^L + u^2 - (u^L)^2 + 4c_o^2 \log\left( \frac{u + \hat{a}}{u^L + \hat{a}^L} \right) \right] \text{ for } \gamma = 0, \tag{101}$$

where $\hat{a}(u) = \sqrt{u^2 + 4c_o^2}$ and $\hat{a}^L = \hat{a}(u^L) = \sqrt{(u^L)^2 + 4c_o^2}$. Moreover, the solution for $\theta$ along the 3-rarefaction can be obtained by

$$\theta = \begin{cases} \theta^L \left( \dfrac{\hat{\psi}}{\hat{\psi}^L} \right)^{\frac{1}{\gamma - 2}} \left( \dfrac{\hat{\psi} - 2}{\hat{\psi}^L - 2} \right)^{\frac{1}{\gamma}} \left( \dfrac{\gamma - 2 + \hat{\psi}}{\gamma - 2 + \hat{\psi}^L} \right)^{-\frac{2(\gamma - 1)}{\gamma(\gamma - 2)}} & \text{for } \gamma \neq 2 \text{ or } 0, \\ \theta^L \left( \dfrac{\hat{\psi}}{\hat{\psi}^L} \right)^{-\frac{1}{2}} \left( \dfrac{\hat{\psi} - 2}{\hat{\psi}^L - 2} \right)^{\frac{1}{2}} \exp\left( \dfrac{1}{\hat{\psi}^L} - \dfrac{1}{\hat{\psi}} \right) & \text{for } \gamma = 2, \\ \theta^L \dfrac{u - \hat{a}}{u^L - \hat{a}^L} \exp\left( \dfrac{u}{u - \hat{a}} - \dfrac{u^L}{u^L - \hat{a}^L} \right) & \text{for } \gamma = 0, \end{cases} \tag{102}$$

where $\hat{\psi}^L = \hat{\psi}(u^L, p^L)$.

*Remark*. (Derivation of Eq. (91)) From the definition of $\psi$, we have $a = u(1 + \psi)$ and $\frac{da}{du} = (1 + \psi) + u\frac{d\psi}{du}$. Hence, we have

$$a\frac{da}{du} = u(1 + \psi)\left(1 + \psi + u\frac{d\psi}{du}\right), \tag{103}$$

and

$$(1 - \gamma)u + \gamma a = u(1 + \gamma\psi). \tag{104}$$

Substituting Eqs. (103) and (104) into Eq. (80) yields

$$(1 + \psi)\left(1 + \psi + u\frac{d\psi}{du}\right) = 1 + \gamma\psi. \tag{105}$$

Algebraically manipulating Eq. (105), we can obtain Eq. (91).

*Remark*. (Verification) For the special case $\gamma = 1$, Eqs. (85) and (97) reduce to $\psi = 1/uC$ and $\hat{\psi} = 1/u\hat{C}$, respectively. Substituting these expressions into Eqs. (86) and (99) yields

$$p = \frac{\rho_o}{\gamma}\left(\pm\frac{1}{2}\frac{u}{C_k} + \frac{1}{4}\frac{1}{C_k^2} - c_o^2\right). \tag{106}$$

where $k \in \{1,3\}$, and $C_1 = C$ and $C_3 = \hat{C}$. This result is identical to Eq. (38) of Trojak et al. [11].

## *A.2. Shock*

The generalized Rankine-Hugoniot relation for Eq. (12) can be written as:

$$
\begin{cases}
\sigma[p] = [pu + \rho_o c^2 u] + (\gamma - 1) \int_0^1 \Phi_p(s) \dfrac{\partial \Phi_u(s)}{\partial s} ds, \\
\sigma[u] = [uu + p/\rho_o] \\
\sigma[\theta] = [\theta u],
\end{cases}
\tag{107}
$$

Introducing linear paths (21) into Eq. (107) gives:

$$
\begin{cases}
\sigma[p] = [pu + \rho_o c^2 u] - \tilde{p}[u] + \gamma \tilde{p}[u], \\
\sigma[u] = [uu + p/\rho_o] \\
\sigma[\theta] = [\theta u].
\end{cases}
\tag{108}
$$

It is worth noting that Eq. (108), obtained by applying the linear path (21) only to the non-conservative term, is identical to the jump condition (59) derived from the full-quasilinear operator. This equivalence follows from the algebraic structure of the EGPC system: all nonlinear terms are bilinear in the components of $\mathbf{u}$, such that midpoint evaluation along the linear path is exact,

$$
[pu] = \tilde{u}[p] + \tilde{p}[u], \qquad [uu] = 2\tilde{u}[u], \qquad [\theta u] = \tilde{u}[\theta] + \tilde{\theta}[u].
\tag{109}
$$

Substitution of Eq. (109) into Eq. (108) recovers Eq. (59) term by term. The generalized Rankine–Hugoniot condition of the EGPC model is therefore identical whether the linear path is applied to the nonconservative term alone or to the full quasilinear operator. From the first two equations in Eq. (108), we have

$$
[uu][p] + \frac{[p][p]}{\rho_o} = [pu][u] + \rho_o c^2 [u][u] + (\gamma - 1)\tilde{p}[u][u].
\tag{110}
$$

For 1-shock $S_1$, we can define

$$
\begin{cases}
[p] = \Delta p = p^R - p^{R*}, \\
[u] = \Delta u = u^R - u^{R*}, \\
[uu] = u^{R2} - u^{R*2} = u^{R2} - (u^R - \Delta u)^2 = 2u^R \Delta u - (\Delta u)^2, \\
[pu] = p^R u^R - p^{R*} u^{R*} = p^R u^R - (p^R - \Delta p)(u^R - \Delta u) = p^R \Delta u + u^R \Delta p - \Delta p \Delta u, \\
\tilde{p} = \dfrac{p^R + p^{R*}}{2} = p^R - \dfrac{\Delta p}{2}.
\end{cases}
\tag{111}
$$

Substituting Eq. (111) into Eq. (110) yields

$$
\Delta p^2 + \rho_o \Delta u \left( u^R + \frac{\gamma - 1}{2} \Delta u \right) \Delta p - \rho_o \Delta u^2 (\rho_o c^2 + \gamma p^R) = 0. \tag{112}
$$

Solving the quadratic equation (112) gives

$$
\Delta p^{\pm} = -\frac{\rho_0 \Delta u}{2} (u^R + \frac{\gamma - 1}{2} \Delta u) \pm \sqrt{\frac{\rho_0^2 \Delta u^2}{4} \left( u^R + \frac{\gamma - 1}{2} \Delta u \right)^2 + \rho_0 (\rho_0 c^2 + \gamma p^R)(\Delta u)^2}. \tag{113}
$$

From the Lax entropy criterion, we know $p^R < p^{R*}$, and thus

$$
p^{R*} = p^R - \Delta p^-. \tag{114}
$$

Then, the shock speed can be computed by

$$
\sigma = \frac{[uu + p/\rho_o]}{[u]}. \tag{115}
$$

Moreover, from the third equation in Eq. (108), we can compute the intermediate state of $\theta$ as follows:

$$
\theta^{R*} = \frac{u^R - \sigma_1}{u^{R*} - \sigma_1} \theta^R. \tag{116}
$$

For 3-shock $S_3$, we can define

$$\begin{cases}
[p] = \Delta p = p^{L*} - p^{L}, \\
[u] = \Delta u = u^{L*} - u^{L}, \\
[uu] = u^{L*2} - u^{L2} = (u^{L} + \Delta u)^2 - u^{L2} = 2u^{L}\Delta u + (\Delta u)^2, \\
[pu] = p^{L*}u^{L*} - p^{L}u^{L} = (p^{L} + \Delta p)(u^{L} + \Delta u) - p^{L}u^{L} = p^{L}\Delta u + u^{L}\Delta p + \Delta p\Delta u, \\
\tilde{p} = \dfrac{p^{L*} + p^{L}}{2} = p^{L} + \dfrac{\Delta p}{2}.
\end{cases} \tag{117}$$

Substituting Eq. (117) into Eq. (110) yields

$$\Delta p^2 + \rho_o \Delta u \left( u^{L} - \frac{\gamma - 1}{2} \Delta u \right) \Delta p - \rho_o \Delta u^2 (\rho_o c^2 + \gamma p^{L}) = 0. \tag{118}$$

Solving the quadratic equation (118), we have

$$\Delta p^{\pm} = -\frac{\rho_0 \Delta u}{2} (u^{L} - \frac{\gamma - 1}{2} \Delta u) \pm \sqrt{\frac{\rho_0^2 \Delta u^2}{4} \left( u^{L} - \frac{\gamma - 1}{2} \Delta u \right)^2 + \rho_0 (\rho_0 c^2 + \gamma p^{L})(\Delta u)^2}. \tag{119}$$

From the Lax entropy criterion, we know $p^{L} < p^{L*}$, and thus

$$p^{L*} = p^{L} - \Delta p^{+}. \tag{120}$$

Then, the shock speed can be computed by Eq. (115); and then, from the third equation in Eq. (108), we can compute the intermediate state of $\theta$ as follows:

$$\theta^{L*} = \frac{u^{L} - \sigma_3}{u^{L*} - \sigma_3} \theta^{R}. \tag{121}$$

## *A.3. Contact discontinuity*

From the general Riemann invariant relation [16], we have

$$\frac{dp}{0} = \frac{du}{0} = \frac{d\theta}{1}, \tag{122}$$

which reduces to $p^{L*} = p^{R*}$, $u^{L*} = u^{R*}$, and $\theta^{L*} \neq \theta^{R*}$. As the propagation speed of contact discontinuity is $\lambda_2 = u^{L*} = u^{R*}$, we have

$$\theta = \begin{cases} \theta^{R*} & \text{for } x > \lambda_2 t, \\ \theta^{L*} & \text{for } x < \lambda_2 t. \end{cases} \tag{123}$$

## B. Galilean transformation of the EGPC system

Section 4.5 quantifies the frame dependence of the EGPC model. Here, a uniform Galilean transformation is applied to Eq. (6) to identify its origin. Let $U_i$ be a constant velocity and define

$$x_i' = x_i - U_i t, \qquad t' = t, \qquad u_i' = u_i - U_i, \qquad p' = p. \tag{124}$$

The corresponding derivatives are

$$\frac{\partial}{\partial x_j} = \frac{\partial}{\partial x_j'}, \qquad \frac{\partial}{\partial t} = \frac{\partial}{\partial t'} - U_j \frac{\partial}{\partial x_j'}. \tag{125}$$

Since the transformation is a uniform boost, the viscous and pressure-dissipation terms are unchanged. Substitution into the pressure equation of (6), using $\partial_j(\delta p u_j) = \partial_j'(\delta p' u_j') + \delta U_j \partial_j' p'$, gives

$$\frac{\partial p'}{\partial t'} + \frac{\partial (\delta p' u_j')}{\partial x_j'} + [\rho_o c_o^2 + \delta(\gamma - 1)p'] \frac{\partial u_j'}{\partial x_j'} - \delta S_p' = (1 - \delta) U_j \frac{\partial p'}{\partial x_j'}. \tag{126}$$

Similarly, using $\partial_j(u_i u_j) = \partial_j'(u_i' u_j') + U_j \partial_j' u_i' + U_i \partial_j' u_j'$, the momentum equation becomes

$$\frac{\partial u_i'}{\partial t'} + \frac{\partial (u_i' u_j')}{\partial x_j'} + \frac{1}{\rho_o} \frac{\partial p'}{\partial x_i'} - \nu \frac{\partial^2 u_i'}{\partial x_j' \partial x_j'} = -U_i \frac{\partial u_j'}{\partial x_j'}. \tag{127}$$

Eqs. (126) and (127) identify the two terms responsible for the loss of form invariance. The pressure-equation residual is proportional to $1 - \delta$ and therefore vanishes at $\delta = 1$. The pressure-advection term $\partial_j(\delta p u_j)$ is precisely what cancels the pressure advection introduced by the Galilean transformation. This is consistent with the observation of Dupuy et al. [9] that retaining pressure advection improves the Galilean invariance of pseudo-compressibility formulations.

The momentum residual, $-U_i \partial'_j u'_j$, is independent of $\delta$ and vanishes only in the divergence-free limit. It arises from the divergence form of the momentum equation. If the convective term is instead written in advective form,

$$\frac{\partial u_i}{\partial t} + u_j \frac{\partial u_i}{\partial x_j} + \frac{1}{\rho_o} \frac{\partial p}{\partial x_i} = \nu \frac{\partial^2 u_i}{\partial x_j \partial x_j}, \tag{128}$$

the momentum equation is form invariant under a uniform boost. Thus, with $\delta = 1$ and the advective momentum form, the continuous EGPC system is Galilean invariant. The divergence form retained here introduces the residual (127), which vanishes as the incompressible limit is approached.

Both residuals are $O(\mathrm{Ma}^2)$ relative to the incompressible limit. Since the pressure equation gives $\partial_j u_j = O(\mathrm{Ma}^2)$, the momentum residual is directly $O(\mathrm{Ma}^2)$, while the additional pressure residual introduced for $\delta \neq 1$ produces a perturbation of the same order. This explains why the frame dependence observed in Sect. 4.5 remains comparable to the underlying pseudo-compressibility error rather than disappearing independently under mesh refinement.

The analysis identifies the sources of frame dependence in the continuous equations, whereas the measurements in Fig. 18(right) also contain contributions from the numerical discretization. A uniform boost also changes the characteristic speeds, time step, numerical viscosity, and advection of the solution relative to the mesh. The numerical results should therefore be interpreted as demonstrating that pressure advection substantially reduces frame dependence, rather than as a direct measurement of the individual residual terms in Eqs. (126) and (127).

# C. Observed order of the third-order discretization

The convergence results of Sect. 4.2 show observed rates above three for the third-order discretization. Table 8 demonstrates that this behavior originates from the nonlinear WENO weights over the range of grids considered, rather than from the path-conservative treatment. The left half extends the $\gamma = 1$ case, for which the nonconservative product vanishes identically, to $N = 5120$. The observed rate peaks near $N = 1280$ and subsequently decreases toward its formal third-order value. The right half isolates the reconstruction from the EGPC system by applying the same reconstruction and numerical flux to scalar linear advection and comparing the semidiscrete operator with the exact cell average of $-\partial_x u$. With the optimal weights, the observed rate remains approximately 3.00 on every grid. With the nonlinear weights, it increases to 4.39 before returning to 3.00 by $N = 20480$, where the two errors agree to three significant figures. The grids used in Table 4 therefore lie within this pre-asymptotic regime.

Table 8: Observed order of the third-order discretization beyond the grids of Table 4.

| | EGPC, $\gamma = 1$ | | | | scalar, same reconstruction and flux | | | |
|---|---|---|---|---|---|---|---|---|
| | DOT | | RsPC | | nonlinear weights | | optimal weights | |
| $N$ | $L_1$ | order | $L_1$ | order | $L_1$ | order | $L_1$ | order |
| 160 | 1.05E−04 | 2.86 | 1.14E−04 | 2.83 | 1.53E−03 | 2.80 | 3.89E−05 | 2.99 |
| 320 | 9.29E−06 | 3.49 | 1.02E−05 | 3.48 | 1.04E−04 | 3.89 | 4.87E−06 | 3.00 |
| 640 | 6.96E−07 | 3.74 | 7.63E−07 | 3.74 | 5.85E−06 | 4.15 | 6.09E−07 | 3.00 |
| 1280 | 4.73E−08 | 3.88 | 5.36E−08 | 3.83 | 2.84E−07 | 4.36 | 7.61E−08 | 3.00 |
| 2560 | 3.28E−09 | 3.85 | 3.78E−09 | 3.82 | 1.35E−08 | 4.39 | 9.51E−09 | 3.00 |
| 5120 | 3.15E−10 | 3.38 | 3.44E−10 | 3.46 | 1.23E−09 | 3.45 | 1.19E−09 | 3.00 |
| 10240 | – | – | – | – | 1.49E−10 | 3.05 | 1.49E−10 | 3.00 |
| 20480 | – | – | – | – | 1.86E−11 | 3.00 | 1.86E−11 | 3.00 |

where the left columns show the EGPC results at $\gamma = 1$, for which the nonconservative product vanishes, with the $L_1$ error in velocity evaluated as in Table 4. The right columns show the same reconstruction and numerical flux applied to scalar linear advection, with the semidiscrete operator compared with the exact cell average of $-\partial_x u$ for the same profile; the final pair of columns uses the corresponding optimal weights. The optimal-weight reconstruction maintains third-order convergence throughout, whereas the nonlinear WENO reconstruction exhibits rates above three in the pre-asymptotic regime before returning to third order under further refinement.

# D. Supporting data for the transformations between averages and point values

This appendix provides additional numerical evidence for the average-to-point and point-to-average transformations discussed in Sect. 4.2, using the same smooth periodic test problems.

Table 9 examines the effect of omitting the cell-average-to-point transformation (35) in the one-dimensional convergence test at $\gamma = 1.4$. For third-order reconstruction, the resulting $O(\Delta x^2)$ contribution remains negligible over the grids considered. For fifth-order reconstruction, however, it becomes dominant from $N = 320$, reducing the observed convergence rate to approximately two, whereas the transformed scheme retains its design order until round-off becomes significant.

Table 10 verifies the multidimensional formulation of Sect. 3.4 through self-convergence tests. For solutions varying in both directions, all four schemes exhibit convergence rates approaching five on the finest meshes. When the solution is uniform in the transverse direction, the transverse corrections vanish and the underlying one-dimensional accuracy is recovered. The results indicate that the fourth-order transverse transformations do not limit the observed convergence rates over the mesh resolutions considered.

Table 11 examines the point-to-average transformation (66) using a divergence-free velocity field with uniform pressure, for which the exact pressure tendency vanishes. Applying the transformation to the complete directional operator preserves high-order convergence, whereas applying it only to the interface contribution leaves an $O(\Delta x^2)$ error from the cell-interior term, reducing the asymptotic convergence rate to second order.

Table 9: Effect of the cell-average-to-point transformation (35) on the convergence of the DOT scheme.

| | Third-order reconstruction | | | | Fifth-order reconstruction | | | |
|---|---|---|---|---|---|---|---|---|
| | with (35) | | without | | with (35) | | without | |
| $N$ | $L_1$ | rate | $L_1$ | rate | $L_1$ | rate | $L_1$ | rate |
| 10 | 4.08E−02 | – | 4.08E−02 | – | 1.91E−02 | – | 1.91E−02 | – |
| 20 | 1.26E−02 | 1.70 | 1.26E−02 | 1.70 | 1.58E−03 | 3.59 | 1.58E−03 | 3.59 |
| 40 | 3.11E−03 | 2.02 | 3.11E−03 | 2.02 | 1.00E−04 | 3.97 | 1.00E−04 | 3.98 |
| 80 | 7.55E−04 | 2.04 | 7.56E−04 | 2.04 | 4.00E−06 | 4.65 | 3.99E−06 | 4.65 |
| 160 | 1.06E−04 | 2.84 | 1.06E−04 | 2.84 | 1.32E−07 | 4.92 | 1.42E−07 | 4.82 |
| 320 | 9.44E−06 | 3.48 | 9.44E−06 | 3.48 | 3.93E−09 | 5.07 | 1.07E−08 | 3.72 |
| 640 | 7.07E−07 | 3.74 | 7.08E−07 | 3.74 | 1.09E−10 | 5.17 | 2.69E−09 | 1.99 |
| 1280 | 4.83E−08 | 3.87 | 4.84E−08 | 3.87 | 6.38E−12 | 4.10 | 6.79E−10 | 1.99 |

where $\gamma = 1.4$, and the test conditions and $L_1$ velocity error are those of Table 4. Omitting the transformation introduces an $O(\Delta x^2)$ contribution that remains negligible for third-order reconstruction over the grids considered but reduces the fifth-order scheme to second-order accuracy from $N = 320$.

Table 10: Verification of the multidimensional formulation of Sect. 3.4 using fifth-order WENO reconstruction.

| | DOT | | RsPC-LLF | | RsPC-GLF | | LFnC | |
|---|---|---|---|---|---|---|---|---|
| grids | $L_1$ | order | $L_1$ | order | $L_1$ | order | $L_1$ | order |
| (a) data varying in both directions | | | | | | | | |
| 20→40 | 4.82E−04 | – | 5.58E−04 | – | 6.31E−04 | – | 6.29E−04 | – |
| 40→80 | 2.60E−05 | 4.21 | 3.03E−05 | 4.20 | 3.57E−05 | 4.14 | 3.56E−05 | 4.14 |
| 80→160 | 8.92E−07 | 4.87 | 1.11E−06 | 4.77 | 1.34E−06 | 4.74 | 1.32E−06 | 4.75 |
| 160→320 | 3.24E−08 | 4.78 | 3.72E−08 | 4.90 | 4.30E−08 | 4.96 | 4.45E−08 | 4.89 |
| (b) data uniform in the transverse direction | | | | | | | | |
| 20→40 | 7.07E−04 | – | 7.37E−04 | – | 7.63E−04 | – | 7.58E−04 | – |
| 40→80 | 3.45E−05 | 4.36 | 3.90E−05 | 4.24 | 4.22E−05 | 4.18 | 4.28E−05 | 4.15 |
| 80→160 | 1.30E−06 | 4.73 | 1.49E−06 | 4.71 | 1.60E−06 | 4.73 | 1.63E−06 | 4.71 |
| 160→320 | 3.97E−08 | 5.03 | 4.60E−08 | 5.02 | 4.93E−08 | 5.02 | 5.20E−08 | 4.97 |

where $\delta = 1$, $\gamma = 1.4$, and $\mathrm{Ma} = 0.5$ on the periodic unit square. The observed order is obtained by self-convergence in the discrete $L_1$ velocity norm, with finer-grid solutions averaged onto coarser grids. The transverse transformations (65) and (66) are active in part (a) and vanish in part (b). Both cases approach fifth-order convergence on the finest meshes, indicating no observed loss of accuracy from the transverse corrections over the resolutions considered.

Table 11: Effect of applying the transverse point-to-average transformation (66) to the complete directional operator or the interface contribution alone.

| | DOT | | RsPC-LLF | | RsPC-GLF | | LFnC | |
|---|---|---|---|---|---|---|---|---|
| grid | $L_1(\partial_t p)$ | order | $L_1(\partial_t p)$ | order | $L_1(\partial_t p)$ | order | $L_1(\partial_t p)$ | order |
| (a) transformation applied to the complete directional operator | | | | | | | | |
| $20^2$ | 1.85E−01 | – | 1.85E−01 | – | 1.85E−01 | – | 2.01E−01 | – |
| $40^2$ | 3.02E−03 | 5.94 | 2.78E−03 | 6.06 | 2.78E−03 | 6.06 | 4.27E−03 | 5.55 |
| $80^2$ | 6.29E−05 | 5.59 | 3.36E−05 | 6.37 | 3.36E−05 | 6.37 | 1.52E−04 | 4.81 |
| $160^2$ | 1.68E−06 | 5.22 | 1.06E−06 | 4.99 | 1.06E−06 | 4.99 | 7.89E−06 | 4.27 |
| $320^2$ | 6.29E−08 | 4.74 | 5.41E−08 | 4.29 | 5.41E−08 | 4.29 | 4.67E−07 | 4.08 |
| (b) transformation applied to the interface contribution alone | | | | | | | | |
| $20^2$ | 2.89E−01 | – | 1.93E−01 | – | 1.93E−01 | – | 2.08E−01 | – |
| $40^2$ | 4.11E−02 | 2.82 | 5.08E−03 | 5.25 | 5.08E−03 | 5.25 | 6.72E−03 | 4.95 |
| $80^2$ | 1.06E−02 | 1.96 | 7.86E−04 | 2.69 | 7.86E−04 | 2.69 | 9.07E−04 | 2.89 |
| $160^2$ | 2.65E−03 | 2.00 | 1.95E−04 | 2.01 | 1.95E−04 | 2.01 | 2.03E−04 | 2.16 |
| $320^2$ | 6.63E−04 | 2.00 | 4.90E−05 | 1.99 | 4.90E−05 | 1.99 | 4.95E−05 | 2.04 |

where the parameters are those of Table 10, and the error is measured using the $L_1$ norm of Tables 4 and 5. The uniform pressure and divergence-free velocity field, defined by $u = \partial_y \psi$, $v = -\partial_x \psi$, and $\psi = \sin(2\pi x)\cos(4\pi y)/(4\pi)$, yield an exact zero pressure tendency. Applying the transformation to the complete operator preserves high-order accuracy, whereas applying it only to the interface contribution reduces convergence to second order. The two Rusanov variants coincide because the pressure jump vanishes, eliminating the numerical-viscosity contribution to the pressure equation.